\documentclass{aa} 
\newif\ifmarked
\markedfalse
\ifmarked\else\renewcommand{\bf}{}\fi

\usepackage{txfonts}
\usepackage{graphicx}
\usepackage{multirow}
\usepackage{booktabs}  
\usepackage{stfloats}
\usepackage{listings}
\usepackage{xcolor}
\usepackage{hyperref}
\usepackage{colortbl}
\begin{document} 
   \title{\texttt{froth}: Superbubble identification with graph neural networks}
   \subtitle{}
   \author{Shuyu Tan\inst{1}\fnmsep\corrauth{lw185@uni-heidelberg.de}\fnmsep\thanks{Fellow of the International Max Planck Research School for Astronomy and Cosmic Physics at the University of Heidelberg (IMPRS-HD).}
   \and
   Ralf S. Klessen \inst{1, 2} 
   \and
   Simon C. O. Glover \inst{1}
   \and
   Philipp Girichidis \inst{1}
   \and
   Noé Brucy \inst{3}}
   
   \institute{Universit\"{a}t Heidelberg, Zentrum f\"{u}r Astronomie, Institut f\"{u}r Theoretische Astrophysik, Albert-Ueberle-Str.\ 2, 69120 Heidelberg, Germany 
   \and 
   Universit\"{a}t Heidelberg, Interdisziplin\"{a}res Zentrum f\"{u}r Wissenschaftliches Rechnen, Im Neuenheimer Feld 225, 69120 Heidelberg, Germany
   \and 
   ENS de Lyon, Université Lyon 1, CNRS, CRAL, UMR 5574, Lyon, France
   }
   \date{Received XX XX, XXXX; accepted XX XX, XXXX}

\abstract{Feedback-driven bubbles produced by stellar winds and supernovae are ubiquitous in galaxies and constitute a key channel for energy transfer from stars to the ISM; in clustered environments, their interactions produce superbubbles. However, systematic identification and characterisation of these structures in both simulations and observations remain limited. We present \texttt{froth}, a deep-learning-based framework for identifying feedback-driven bubbles using physics-informed definitions of bubble interiors and shells. We train the model on high-resolution \textsc{Arepo} Galaxy simulations and apply the framework to both simulated data and \emph{JWST}/MIRI F770W images. We demonstrate that \texttt{froth} is sensitive to structures across a wide range of physical scales, identifies bubble interiors and shells at the gas-cell or pixel level in diverse ISM environments, recovers an injected cavity of known extent, can be applied across simulation resolutions with minimal parameter adjustment, and {\bf extracts} rich structures from observational images, all without retraining. Our framework enables automated identification across domains and is computationally efficient for large-scale applications, opening the way for systematic studies of feedback-driven bubbles. We make \texttt{froth} available as an open-source Python library with trained models and an easy-to-use API \href{https://github.com/sytan177/froth}{
  \raisebox{-0.1em}{\includegraphics[height=1em]{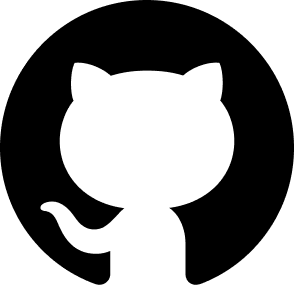}}}.}
   \maketitle
   \nolinenumbers
%
\section{Introduction}
Feedback from massive stars, driven by stellar winds and supernovae, inflates hot, low-density bubbles in the interstellar medium (ISM) \citep[e.g][]{mccray1979violent, 1980ApJ...238L..27B, 1987ApJ...317..190M}. These bubbles serve as the primary mechanism through which stellar feedback regulates and redistributes star formation across space and time within galaxies \citep[e.g.][]{federrath2015inefficient, 2016SAAS...43...85K, hayward2016stellar, fielding2017impact}. Beyond their dynamical role, bubbles  serve as observational tracers of stellar feedback. Their extended lifetimes preserve signatures of transient feedback processes, enabling quantitative measurements of stellar feedback much like particles leave tracks in a cloud chamber. Massive stars typically form in clusters, where overlapping supernova events generate superbubbles spanning scales from hundreds of parsecs to kiloparsecs \citep{mac1988superbubbles, tenorio1988large, de2001three}. Their large sizes make them observable even in relatively distant galaxies \citep[e.g.][]{sakamoto2006molecular, tsai2009molecular, camps2017physical}. Such structures pervade star-forming galaxies and are characterised by hot X-ray-emitting interiors surrounded by dense, radiatively cooled shells \citep{chu1990x, 1991ApJ...373..497W, 1988RvMP...60....1O, RevModPhys.67.661}. These shells are readily observable through dust emission, including dust maps and polycyclic aromatic hydrocarbon (PAH) features, as highlighted by recent observations from \emph{JWST} \citep{2023ApJ...944L..24W, bazzi2026phangs}. Numerical simulations likewise produce bubble populations, providing a means by which their properties can be quantified and directly compared with observations \citep[e.g.][]{girichidis2016silcc, 2017ApJ...846..133K, 2023MNRAS.523.5995M, li2024evolution, 2025A&A...698A..84M, 2026OJAp....959505G}.

The identification of bubbles is therefore crucial. In the classical view, bubbles are isolated, evolving in a homogeneous medium and consisting of a hot, evacuated interior with characteristic density and temperature: typically $\rho \sim 10^{-26} \mathrm{g\ cm^{-3}}$ or lower and $T \sim 10^6\ \mathrm{K}$ or higher \citep{townsley2006chandra}, enclosed by a denser, swept-up shell. This idealised picture assumes approximately isotropic expansion throughout their evolution. Identification in both observations and simulations has often relied on morphological criteria, such as arc-like or spherical/elliptical shapes combined with density thresholding \citep[e.g.,][]{collischon2021tracking, li2024evolution, wallin2025new, taghribi2025more}, or on the velocity structures of expanding shells \citep{van2019casi}. 

However, this description fails in realistic galactic environments. Extragalactic observations show that large-scale galactic structures such as filaments and spiral arms, together with galactic shear, warp or elongate bubbles \citep{2023ApJ...944L..24W}. Simultaneously, turbulence and interactions with the clumpy ISM induce mixing and disrupt the thermodynamic and kinematic structure of both bubble interior and shell \citep{fielding2018clustered,romano2025sissi}. Collisions between neighbouring bubbles further complicate their evolution. Collectively, these environmental effects constrain the reliability of morphology-, density\mbox{-,} and velocity-based identification methods. This limitation becomes more pronounced during the ``closing-up" phase of bubbles, typically the longest evolutionary stage. Here, the interior and shell regions evolve non-uniformly due to outward expansion and the forward shock. Additional factors, such as the large filling fraction of hot gas near the disk–halo interface~\citep[e.g.][]{2012ARA&A..50..491P, 2019ApJ...872...47M} and the presence of galactic wind launching sites~\citep[e.g.][]{2024ARA&A..62..529T, 2026MNRAS.548ag539H}, further increase the environmental complexity. As a result, the observed density and velocity fields can deviate significantly from the idealised classical picture, obscuring the signatures targeted by traditional detection methods.

The capacity of deep neural networks to model non-linear, high-dimensional data has enabled breakthroughs in object detection \citep[e.g.][]{andreon2000wide, zhang2020deepcr} and classification tasks across observations and simulations \citep[e.g.][]{2017ApJS..230...20A, connor2018applying, moller2020supernnova, 2023MNRAS.519.4765M}. Their effectiveness in complex feature recognition makes them well-suited for bubble identification. \citet{van2019casi} introduced \texttt{CASI}, a Residual U-Net trained to detect shell-like structures from gas density or CO intensity maps. More recently, \citet{2026ApJ..1004...47C} developed Astro-UNETR, a 3D transformer-based segmentation architecture with multimodal inputs, including gas temperature, density, and velocity, to segment superbubbles in magneto-hydrodynamic simulation cubes and track their temporal evolution using video object segmentation. 

{\bf However, these approaches address only part of the problem. \texttt{CASI}, trained on simulations of stellar-wind feedback in a molecular cloud, returns a pixel mask of feedback-dominated gas in 2D maps; its extension to position--position--velocity cubes has been applied to $^{13}$CO observations of Taurus \citep{2020ApJ...890...64X}, but neither version distinguishes bubble interiors from shells or separates individual bubbles. Astro-UNETR segments hot gas ($T\gtrsim10^{5.5}$~K) in simulation cubes without identifying shells, and isolates individual bubbles from a human-supervised initial segmentation, which limits its application to large samples; it has not been applied to coarser simulations or to observations. To our knowledge, no previous approach has identified both the interiors and shells of individual bubbles in simulations and observations.}

Here, we introduce \texttt{froth}, a physics-informed deep-learning-based framework for automated identification of bubbles in both 2D and 3D data from simulations and observations, which captures both the bubble interior and the surrounding shell. Throughout this work, we use the term ``bubble'' generically to refer to any resolved, hot, low-density structure carved out by stellar feedback, of which superbubbles driven by clustered supernovae are one class. This method is robust to variations in bubble morphology, degree of openness and evolutionary stage, while remaining computationally efficient for large datasets. It enables simultaneous extraction of all bubbles within a simulation snapshot and facilitates their temporal tracking across snapshots, underpinning analyses in subsequent papers in this series on bubbles in realistic local Galactic environments. This paper is structured as follows. An overview of the \texttt{froth} framework is given in Sec.~\ref{sec:framework}. Section \ref{sec:bubble_inner} describes the detection of bubble interiors in simulations, beginning with a region-growing method that produces labelled training data for the deep learning models. Section~\ref{sec:bubble_shell} details the extraction of the surrounding shell regions. Section~\ref{sec:2d_model} presents the extension to 2D images based on the 3D results. Section~\ref{sec:image} demonstrates the application to galaxy observations. We provide \texttt{froth} and its trained models as an open-source Python library with an easy-to-use API at \url{https://github.com/sytan177/froth}.


\section{The \texttt{froth} framework} 
\label{sec:framework}
\begin{figure*}[t] 
    \centering
    \includegraphics[width=0.88\textwidth]{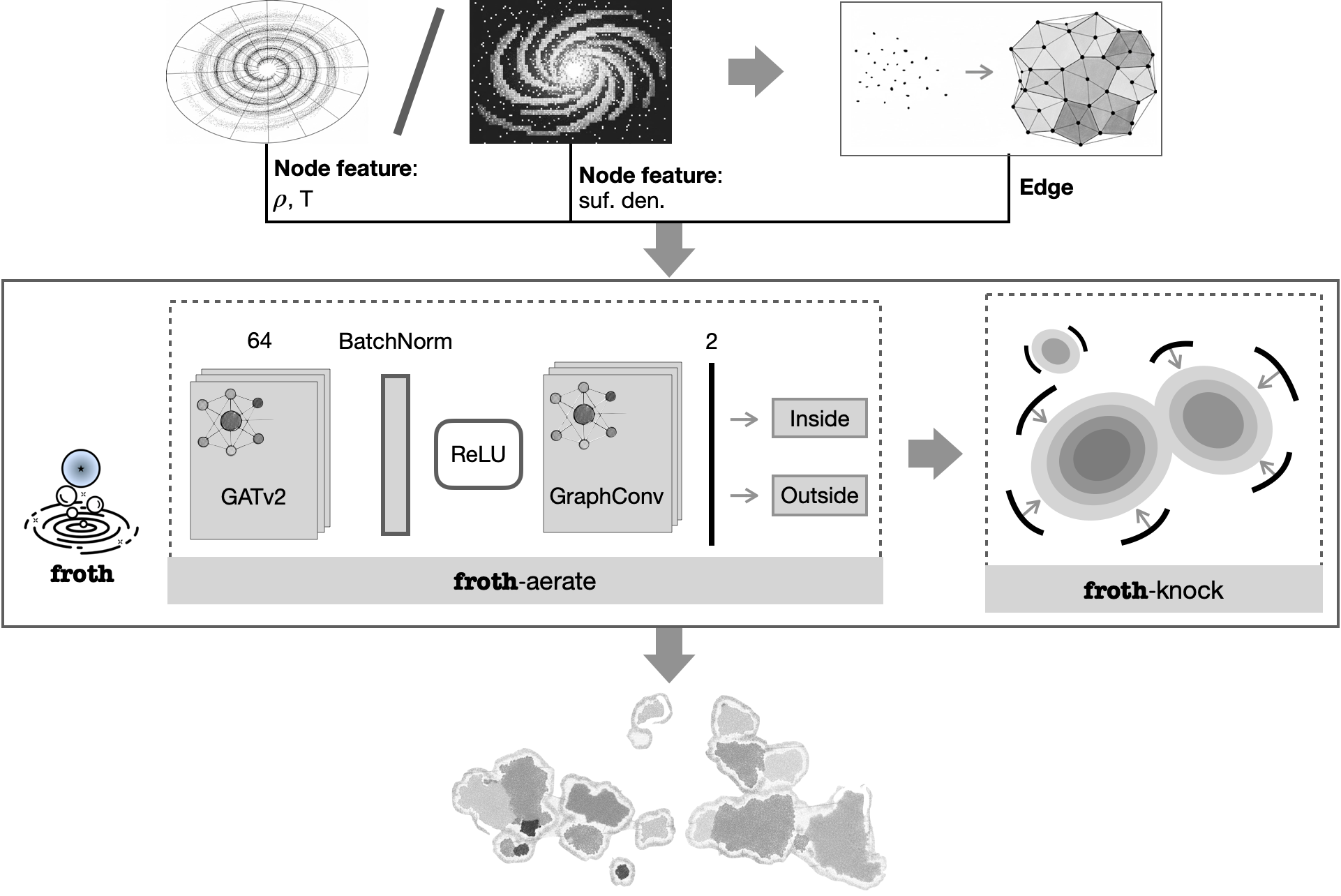}
    \caption{Schematic overview of the \texttt{froth} framework. From either simulation snapshots or galaxy images, a graph representation is first constructed, with edges defined by the Voronoi tessellation and node features forming the input. The \texttt{froth}-aerate component performs node classification using graph neural networks (GNNs) to identify whether a gas cell or image pixel belongs to a bubble structure, as illustrated by the architecture shown. The subsequent \texttt{froth}-knock component segments the identified bubble interiors and assigns shells to individual bubbles. The final output is a labelled mask with the same shape as the input, in which the value at each index denotes the assigned bubble group (cells for simulations and pixels for images). Input data format, Voronoi diagram illustrations, and graph icon generated with Nano Banana \citep{comanici2025gemini}.}
    \label{fig:procedure}
\end{figure*}

We formulate a sequential framework composed of two components: \texttt{froth}-aerate and \texttt{froth}-knock, as outlined in Fig.~\ref{fig:procedure}. The first, \texttt{froth}-aerate, is a graph neural network that identifies bubble interiors by classifying gas particles, cells, or pixels from simulations or observations as either bubble interiors or non-interior regions, i.e.\ shells and the ambient ISM, based on their physical properties. The second component, \texttt{froth}-knock, resolves individual bubble structures and extracts their corresponding shell regions. The distinction between these tasks arises from their inherent differences in structural characteristics. Bubble interiors exhibit homophily, where neighbouring elements share similar properties, making them naturally effective for graph neural networks. Shells, by contrast, are heterophilic and require physics-motivated detection based on spatial gradient. To accommodate these, \texttt{froth}-aerate identifies bubble interiors using graph neural networks, while \texttt{froth}-knock delineates and extracts surrounding shells via physical gradient-based criteria.

\subsection{The identification of bubble interiors} 
\label{sec:bubble_inner}
We introduce the method for identifying bubble interiors in simulation data, as bubbles are intrinsically 3D structures; the extension to 2D observational images via projection of the 3D results is presented in Section~\ref{sec:2d_model}. Rather than relying on fixed thresholds or assumed morphology, we base our method on the similarity of the physical properties of the gas. Bubble interiors generally exhibit much lower densities and higher temperatures than the surrounding shells, with a steep transition in the density gradient at the inner–shell boundary. As bubbles expand and evolve, their interiors change smoothly, with density and temperature gradients that remain moderate, preserving overall similarity in physical conditions. This motivates region growing: a widely used and efficient algorithm for segmenting homogeneous regions \citep{adams1994seeded}. It identifies bubble interior regions directly from simulations without manual effort. Although effective, the algorithm can become computationally expensive for large datasets and is less robust in realistic ISM environments with varying contrast. We first describe the region-growing method, then present its implementation in \texttt{froth}, which employs graph neural networks trained on the resulting regions.

\subsubsection{Automatic labelling via region-growing} 
\label{sub:region_growing}
We use the seeded region growing algorithm for bubble interior extraction, originally developed for image segmentation \citep{adams1994seeded}. The algorithm begins with provided seed points and then identifies connected regions where neighbouring elements satisfy a homogeneity criterion. This approach aligns well with our problem: bubble interiors are defined as homogeneous regions of low gas density and high temperature. 

To apply the method to simulation data, the gas density is normalised by a mass-weighted mean profile to account for vertical stratification. Seed points are identified as local density minima and subsequently filtered using temperature as a secondary criterion. This choice is motivated by the presence of internal temperature fluctuations within bubbles, arising from, for example, supernova sites, as well as shock fronts that create hot gas boundaries around filaments in high-resolution ISM simulations \citep{pillsworth2024necessary}. These produce local temperature maxima that are either sensitive to internal structures or do not correspond to bubble interiors; density thus provides the more reliable diagnostic. We retain only minima below a density threshold and above a temperature threshold, both specified in Section~\ref{sec:training}. To reduce sensitivity to small-scale fluctuations, seed points are identified in binned three-dimensional density and temperature fields rather than individual gas cells, with each bin containing approximately five cells. This preserves spatial resolution while suppressing noise.

Neighbouring cells are defined according to the native discretisation of the code: grid connectivity for structured and adaptive mesh codes, Voronoi tessellation for moving-mesh methods, and kernel or nearest-neighbour metrics for particle-based methods \citep{2000ApJS..131..273F, 2010MNRAS.401..791S, 2015MNRAS.450...53H}. From each seed, cells are added to the growing region if their density and temperature remain within a fractional tolerance of the seed values (see Section~\ref{sec:training}). To maintain coherent bubble growth, we further require that incorporated cells must remain connected to multiple previously seeded cells. Growth terminates when a cell's property differs from its neighbours by more than a contrast threshold (see Section~\ref{sec:training}), preventing merging between distinct bubbles or into the surrounding ISM.

This algorithm excels at identifying homogeneous regions with high precision. Its performance, however, depends sensitively on the adopted homogeneity criterion: strict thresholds exclude physically relevant internal fluctuations, while more permissive choices cause regions to overgrow beyond the true bubble extents. In addition, the computational cost scales poorly with resolution, since each candidate cell must be compared against existing region members, {\bf whose number grows with the cell count}. These limitations motivate the use of neural-network-based approaches for improved robustness and scalability.

\subsubsection{Bubble interior detection with GNNs}
\label{sec:model_arch}
To align with region-growing, which leverages the spatial adjacency structure of the simulation, we represent the input to neural networks as a graph where each gas cell is a node and edges encode Voronoi adjacency---this naturally captures how properties vary across adjacent cells. Formally, the graph $\mathcal{G}=(\mathcal{V}, \mathcal{E}, \boldsymbol{X}, \boldsymbol{Y})$ has nodes $\mathcal{V}$ (gas cells), edges $\mathcal{E}$ (Voronoi adjacency), node feature $\boldsymbol{X} \in \mathbb{R}^{|\mathcal{V}| \times d}$ (density and temperature), and labels $\boldsymbol{Y} \in \mathbb{R}^{|\mathcal{V}| \times C}$ indicating whether cells belong to bubble interiors or the surrounding gas. The resulting graph is unweighted and undirected, i.e.\ with all connections having equal weight and adjacency being symmetric. To learn from this structured input, we employ graph neural networks (GNNs; \citealt{gori2005new, scarselli2008graph}) to capture both intrinsic gas cell properties and their relative variations with neighbouring cells. GNNs iteratively aggregate information from neighbouring nodes through stacked layers {\bf to learn representations of the local structure around each node.} For \texttt{froth}-aerate, we adopt a hybrid architecture that integrates a GATv2Conv layer \citep{brody2021attentive} and a GraphConv layer \citep{morris2019weisfeiler} for node classification, implemented in PyTorch Geometric \citep{2019arXiv190302428F}. A schematic of the architecture is shown in Fig.~\ref{fig:procedure}. The results of our region-growing analysis are used for training. Labels, $\ell_{v_{i}, y} \in \{0, 1\}$, assign 1 to gas cells inside bubbles and 0 to the ambient ISM. To account for boundary gas cells, we incorporate a thin padding layer surrounding the region to preserve neighbourhood information; nodes within this layer are excluded from both loss computation and evaluation. We applied logarithmic normalisation and robust scaling to reduce the dynamic range before training. The GATv2Conv layer maps the input features to a 64-dimensional hidden representation through multiple attention heads, each of which learns coefficients to weight neighbouring cells independently, with dropout for regularisation. Self-loops are omitted, so the attention mechanism operates exclusively on neighbouring cells. Batch normalisation and ReLU activation are then applied. The subsequent GraphConv layer combines each cell’s representation with those of its neighbours, introducing the cell’s own features at this stage. This architecture allows the model to characterise each cell relative to an attention-weighted representation of its surroundings, enhancing its sensitivity to sharp contrasts at bubble boundaries.

\subsubsection{Simulation dataset}
\label{sec:dataset}
For training, we use a snapshot from a pilot zoom-in simulation of Milky-Way–like galaxies from the MW3000HD run of the Rhea simulation suite \citep{goller2025introducing}, run with the moving-mesh code \textsc{Arepo} \citep{2010MNRAS.401..791S, pakmor2016improving}. The simulation is purely hydrodynamic and captures detailed ISM physics, star formation, and supernova feedback from massive stars, producing bubble structures in the ISM. This pilot zoom focuses on a ring region around the Solar radius and is designed to assess the feasibility of high-resolution modelling of the interstellar medium near the Solar neighbourhood; see also \citet{2025A&A...700A.124K} and \citet{2026A&A...711A.103T}. The zoomed region spans Galactocentric radii 8–10~kpc and vertical distances of $\pm 1$~kpc from the Galactic plane, with an imposed maximum cell volume of $10^{4}$~pc$^{3}$ (a spherical-equivalent radius of 13~pc) and mass resolution inherited from the parent simulation (3000~$\mathrm{M}_\odot$) (see Appendix~\ref{appendix:resolution} for simulation details). We further impose a maximum volume ratio of 8 between neighbouring cells to control mesh regularity. A catalogue of bubbles from an enhanced version will be presented by Tan et al. (in prep.).

We extracted a 1/16 sector of the zoom-in region from the snapshot at $t = 2636$~Myr, when the global star formation rate is comparable to the observed values \citep{goller2025introducing}. The sector extends from an inter-arm region into a spiral arm, sampling mainly the arm's leading side, at Galactocentric azimuths $\phi \in [0.21, 0.335]\pi$. It was chosen to provide a representative mix of bubble interiors, gas compressed by converging flows in the arm and ambient ISM, and to avoid large cavities or extended bubbles with significant internal property variations. Such compressed gas is bounded by thin, dense and hot layers that resemble bubble boundaries, so including it allows the model to tell them apart. The resulting dataset contains {\bf $\sim 1.3\times 10^{6}$} gas cells spanning a total volume of $\sim 14$~kpc$^{3}$. The corresponding Voronoi tessellation yields {\bf $9.6\times 10^{6}$} pairs of neighbouring cells. The 1/16 sector constitutes a trade-off between computational efficiency and completeness. We extract gas density and temperature as node features for model training.

\subsubsection{Training procedure}
\label{sec:training}
Bubble interiors are first labelled with a region-growing algorithm. To account for the vertical stratification of the disc, we first normalise the gas density by its mass-weighted mean at the same height. Seed points are defined as local gas density minima where density falls below the 10th percentile and temperature exceeds the 90th percentile among gas cells in the zoom-in region. This selection was verified through visual inspection. For each seed, we add neighbouring gas cells that share a Voronoi facet with the seed if their densities and temperatures are within a fraction threshold of the seed values. We tested threshold values from 10\% to 40\% and selected 30\%: $\rho/\rho_{\mathrm{seed}} < 1.3\wedge T/T_{\mathrm{seed}} > 0.7$. Smaller thresholds tend to produce overly constrained regions, while larger thresholds can lead to overgrowth, particularly when bubble boundaries are diffuse. To address diffuse boundaries, we impose a connectivity criterion: candidate neighbours must share a Voronoi facet with at least two existing bubble cells. Additionally, candidates with $\rho/\rho_{\mathrm{seed}} > 10 \vee T/T_{\mathrm{seed}} < 0.1$ is immediately discarded to prevent growth across sharp boundaries. 

The bubble interiors identified using this region-growing method are shown in Fig.~\ref{fig:ori_rg_gnn_inner} alongside the gas density and temperature maps. The algorithm reliably partitions regions with relatively uniform features, making it reliable for detecting bubble interiors in stratified environments. Nevertheless, it does not perfectly capture the full extent of the bubble’s low-density interior, resulting in a large number of missed bubble cells, or Type~II errors, that cannot be fully avoided or mitigated. 

For training, the dataset, consisting of gas cell features from the simulation and their corresponding labels obtained via the region growing method, {\bf was split by cell into training (70\%), validation (15\%), and test (15\%) subsets. As is standard for node classification on a single graph, the full graph was used for message passing, while only training labels entered the loss.} Feature dynamic ranges were reduced via a natural logarithm transform and normalised using \texttt{RobustScaler} from \texttt{scikit-learn} \citep{pedregosa2011scikit}. The GATv2Conv layer uses 8 attention heads with dropout 0.2, selected via hyperparameter tuning on the {\bf validation} set (see Appendix~\ref{appendix:hyperparameter}). Models were trained for 300 epochs using the Adam optimiser with a learning rate of $0.005$ and a weight decay of $0.01$. 

To mitigate the uncertainties from region-grown labels arising from diffuse bubble boundaries and incomplete detection of bubble centres due to the local-minima criterion, we adopt the non-negative positive–unlabelled (nnPU) risk estimator of \citet{2017arXiv170300593K}, {\bf in which the labelled interior cells in the training set form the positive set $\mathcal{P}$, and all training cells, labelled or not, form the unlabelled set $\mathcal{U}$. The network assigns each cell $i$ a score $s_i$, the log-odds that it belongs to a bubble interior. Using the logistic loss, the estimated risk is}
\begin{equation}
  \hat{R} = \pi\,\hat{R}_{\rm P}^{+} + \max\!\left(0,\; \hat{R}_{\rm U}^{-} - \pi\,\hat{R}_{\rm P}^{-}\right),
\end{equation}
with
\begin{equation}
  \hat{R}_{\rm P}^{\pm} = \frac{1}{n_{\rm P}} \sum_{i \in \mathcal{P}} \ln\!\left(1 + e^{\mp s_i}\right), \qquad
  \hat{R}_{\rm U}^{-} = \frac{1}{n_{\rm U}} \sum_{i \in \mathcal{U}} \ln\!\left(1 + e^{s_i}\right),
\end{equation}
{\bf where the superscripts $+$ and $-$ denote the loss of treating a cell as interior and as non-interior, respectively, $n_{\rm P}$ and $n_{\rm U}$ are the numbers of cells in each set, and $\pi$ is the class prior, the fraction of bubble-interior cells in $\mathcal{U}$.} The plain positive--unlabelled estimator can return an invalid negative risk, and the network learns to exploit this, pushing the positives towards ever more extreme scores instead of learning to classify. The non-negative form clamps the estimate at zero and removes that incentive. The region-growing method labels 18.7\% of cells, which sets a lower bound on $\pi$. We adopt $\pi = 0.3$, the smallest prior that fully recovers the labelled interiors (Table~\ref{tab:pi_metrics}), which allows a further 14\% of the remaining cells to belong to bubbles the method missed; {\bf $\pi$ thus sets how far the predictions extend beyond the labelled interiors, rather than representing the true fraction of interior cells (Appendix~\ref{appendix:hyperparameter}).} During training, early stopping was applied based on the nnPU validation loss. We performed five independent runs to assess robustness and estimate uncertainty in model performance, resulting in a final test loss of $0.013 \pm 0.004$ (Table~\ref{tab:model_metrics}).

\subsubsection{Validation}
\label{sec:validation}
\begin{figure*}[t] 
    \centering
    \includegraphics[width=\textwidth]{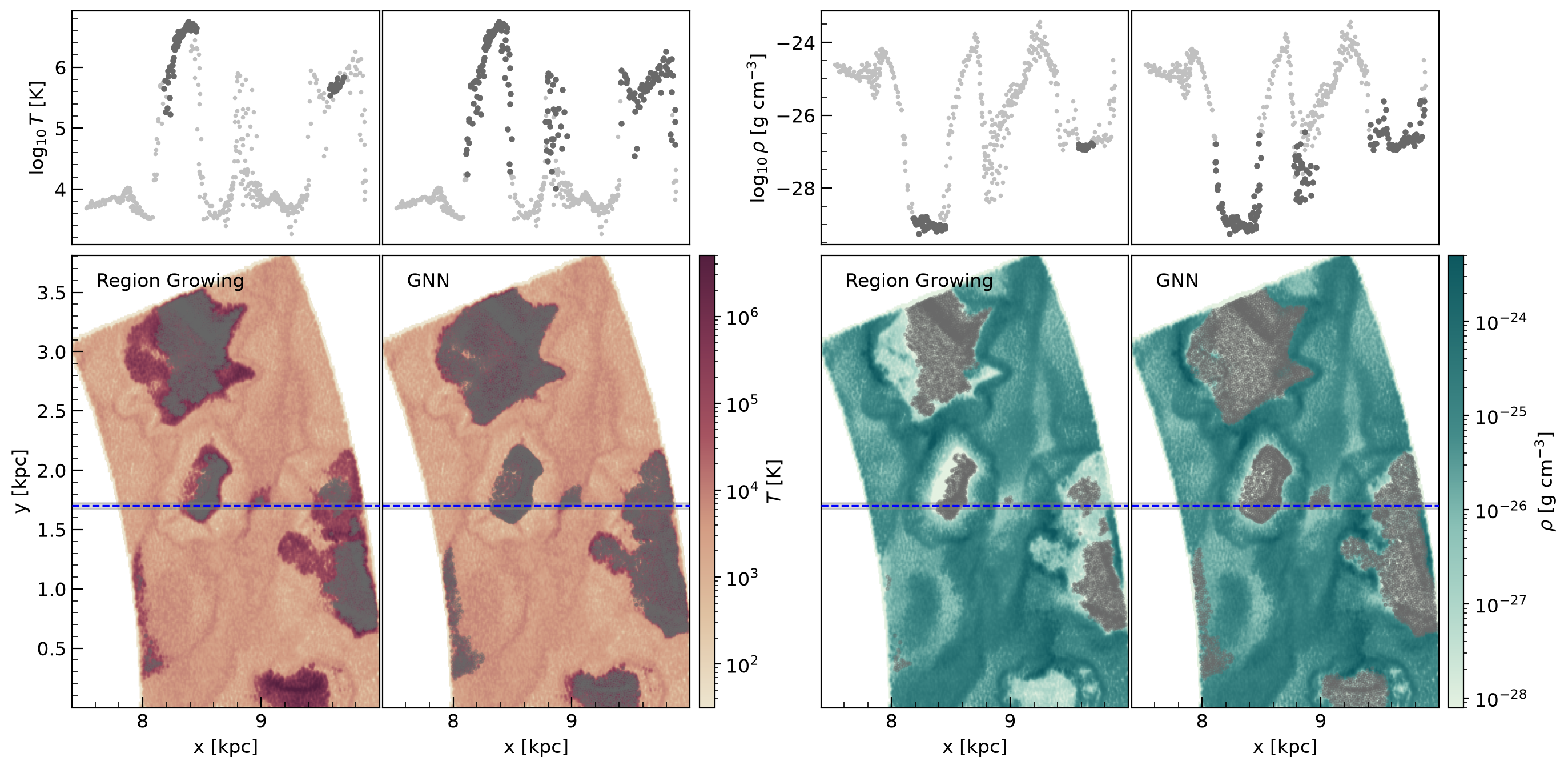}
    \caption{A comparison of bubble interior identifications obtained using the region-growing algorithm and a GNN trained on its results. The bottom panels show gas cells classified as bubble interiors, with grey crosses marking gas-cell centres, overlaid on temperature and density maps. The region is drawn from the training snapshot but sampled at a different location within the Galactocentric azimuthal range $\phi \in [0, 0.125]\pi$ and heights $z \in [0.10, 0.15]$~kpc. We select a region above the midplane to highlight the GNN's performance in more turbulent environments. The top panels present density and temperature profiles along the $x$-direction within a restricted $y$-range. Insets show slices at $y = 1.7$~kpc ($\pm 25$~pc, shaded), where identified interiors (dark grey) contrast with the surrounding ISM (light grey), illustrating their characteristic temperature and density structure. While the region-growing method isolates regions with relatively uniform properties, it struggles in turbulent bubbles with strong density fluctuations; in contrast, the GNN more robustly captures these complex interiors.}
    \label{fig:ori_rg_gnn_inner}
\end{figure*}

Since the galaxy simulation does not provide a ground truth against which either the region-growing method or the trained model can be evaluated, and neither method has been independently validated, differences between their results cannot, by themselves, establish which method, if either, is in error. We expect two distinct sources of disagreement. The first involves bubbles whose centres are not identified by the density and temperature criteria, such as the one at the bottom of the panels in Fig.~\ref{fig:ori_rg_gnn_inner}. These missed detections are directly apparent in the figure and constitute unambiguous Type~II errors. The second concerns discrepancies in the extent assigned to the same bubble by the two methods.

We therefore construct an independent reference. A spherical Sedov--Taylor blast wave driven by a point explosion in a uniform medium has an interior whose extent is predicted by the analytic solution. As the solution is self-similar and scale-free, we set its physical normalisation by adopting an explosion energy of $10^{51}$~erg, typical of a single SN, and an ambient hydrogen number density of $n_{\rm amb} = 1\,\mathrm{cm^{-3}}$, with an adiabatic index of $\gamma = 5/3$ and a mean molecular weight of $\mu = 0.6$. We evolve the blast wave with \textsc{Arepo} in a 50~pc box, initially sampled by a glass-like distribution of $50^3$ mesh-generating points with a mean spacing of 1~pc. {\bf The explosion energy is injected as thermal energy into a single cell at the box centre. The simulation is purely hydrodynamic, with reflective boundary conditions and no self-gravity, radiative cooling or mesh refinement.}

Successive snapshots provide cavities with a range of interior conditions: as the blast expands, the interior temperature decreases and the contrast with the surrounding gas weakens, while the transition between the hot interior and the swept-up shell becomes progressively broader and more structured. To match the temperature ceiling imposed in the training simulation, we cap cells hotter than $10^7$~K, rescaling their density to preserve the thermal pressure. To limit the artificial structure this introduces, we restrict the comparison to snapshots in which fewer than 10\% of the cells above $10^{5.5}$~K are affected. We apply both the region-growing procedure and the trained model to two snapshots and compare the radius each recovers with that of the injected cavity. 

{\bf We define the reference interior as all cells with $\rho < \rho_{\rm amb}$, that is, gas less dense than the ambient medium. Since the flow is adiabatic, all shocked gas, including the shell, is hot, so density alone separates the interior from the shell. The definition is deliberately inclusive: it also captures gas already being compressed towards the shell and so sets an upper bound on the interior extent, beyond which no method should recover cells. We compare our model with region growing using the thresholds $\rho/\rho_{\rm seed} < 1.25$ and {\bf $T/T_{\rm seed} > 0.75$}, set by the same procedure used for the training simulation: smaller values give an overly restrictive region, while larger ones grow past the shell boundary, particularly in the later snapshot where the contrast is weaker. The procedure is seeded from the central cell by construction; the criteria used for the galaxy simulation do not identify this centre at all, an instance of the first class of error described above. For both methods, we compute volume-weighted recall and precision against the reference interior, namely the fraction of the interior volume recovered and the fraction of the recovered volume lying within the interior.}

{\bf The interior recovered by each method is shown on the radial profiles in Fig.~\ref{fig:injection}. In the earlier snapshot, the two methods recover similar fractions of the interior, with recalls of 0.605 for region growing and $0.685 \pm 0.050$ for the model, and both remain entirely within the reference boundary (precision of unity). In the later snapshot, the model recovers about half of the interior ($0.508 \pm 0.032$), while region growing recovers only a quarter (0.260), again with neither extending beyond the boundary. In terms of gas density, the model boundary lies at $\rho/\rho_{\rm amb} \approx 0.58$ and 0.31 in the two snapshots, compared with 0.45 and 0.09 for region growing. This indicates that the model extends further into the transitional gas towards the shell, whereas region growing, particularly in the later snapshot, identifies only the most evacuated core. Region growing therefore underestimates the extent of bubbles with a gradual transition to the shell: the detection is not missed, but incomplete.}

Since the goal is to identify gas cells belonging to bubble interiors and the original labels include some mislabelling mainly due to Type~II errors, we prioritise recall and accuracy as our primary metrics. Recall measures how many of the originally labelled bubble interior cells are correctly detected by the model, whilst accuracy indicates the overall agreement with the original labels. We also report precision, defined as the fraction of predicted bubble interiors that are originally labelled. Because the region-grown labels are affected by a large number of Type~II errors, model precision is expected to be biased low when the model recovers true bubble interiors that are missing from the labels. We therefore focus on the fractional uncertainty in precision as a proxy for prediction stability. Low uncertainty indicates consistent model behaviour despite label noise. We evaluate predictions using four categories: true positives (TPs), false positives (FPs), false negatives (FNs), and true negatives (TNs), from which we derive recall, accuracy and precision. The classification performance on the test set is presented in Table~\ref{tab:model_metrics}.

The uncertainty in model precision is small ($\pm 0.002$) which indicates that the results are stable across training runs. We now test whether the model reliably identifies bubbles outside the training dataset. Figure~\ref{fig:bubble_shell} shows the model predictions applied to a different region of the snapshot. Through a visual inspection, bubble interiors are well captured, filling the void regions, while the boundaries closely follow the surrounding high-density shells. Small fluctuations within the bubble regions are also detected, which were usually missed in the original labels. This pattern is consistent with the high recall and lower precision reported in Table~\ref{tab:model_metrics}. Almost all true bubble interior cells are correctly identified, and some background cells that were mislabelled in the original dataset are correctly detected as bubble interior, which contributes to the lower precision. Tests across different sector sizes and spatial sampling confirm that model predictions are invariant to cell spatial distribution and morphology, since cell positions serve only for Voronoi construction and are not node features. Thus, \texttt{froth}-aerate is agnostic to the underlying spatial geometry.

\subsubsection{Model comparison: what the graph adds}
To understand what the network gains from its graph structure, we compare a series of model variants, each intended to isolate a particular source of information. We begin with a multilayer perceptron (MLP) that uses only each cell’s physical properties, providing a baseline for assessing the contribution of neighbourhood information. We then consider four single-layer graph models that differ in whether they incorporate the cell’s own features alongside those of its neighbours and in how neighbourhood information is aggregated. A SAGEConv \citep{hamilton2017inductive} layer without its root weight and a GATv2Conv layer without a residual connection both see only the neighbourhood, the first averaging over it and the second weighting it by learned attention. By contrast, GraphConv and GATv2Conv with a residual connection add the cell’s own properties back, again with a mean and with attention respectively. Finally, we examine the four two-layer configurations combining GraphConv and GATv2Conv. The homogeneous pairs extend the receptive field to two hops with the aggregation unchanged; the mixed pairs also vary the mechanism between hops, and so test whether the ordering matters.

The performance of each variant is given in Table~\ref{tab:model_metrics}. All models, including the MLP, reach a recall above 0.99 {\bf on the test set}, so each recovers almost all of the region-grown labels. They differ instead in the extra cells they label as positive, which lowers their accuracy and precision. Since those cells lie outside the labelled set, we compare the models with one another instead. For each we extract the connected components of their positive cells {\bf across the full training volume} for a single training seed and discard those with fewer than five cells. The MLP returns the most components (22), followed by GATv2Conv with a residual connection (18), while GraphConv, SAGEConv and GATv2Conv return 13 to 15.

\begin{table*}[htbp]
    \centering
    \setlength{\tabcolsep}{7pt}
    \renewcommand{\arraystretch}{1.3}
    \begin{tabular}{l c c c c c c c}
    \toprule
    \multirow{2}{*}{Model} & \multicolumn{4}{c}{\textbf{Test set}} & \multirow{2}{*}{Components} & \multicolumn{2}{c}{\textbf{Sedov test}} \\
    \cmidrule(lr){2-5}\cmidrule(lr){7-8}
     & Loss & Recall & Accuracy & Precision & & Recall & Precision \\
    \midrule
        MLP                     & $0.018\pm0.002$ & $0.994$ & $0.835\pm0.001$ & $0.531\pm0.001$ & $21\pm1$ & 0 & - \\ 
        SAGE (no root)         & $0.013\pm0.002$ & $0.996$ & $0.829\pm0.004$ & $0.521\pm0.005$ & $14\pm1$ & 0 & - \\
        GAT\,$+$\,Res.          & $0.009\pm0.002$ & $0.998$ & $0.823\pm0.003$ & $0.513\pm0.004$ & $15\pm2$ & 0 & - \\ 
        GC                      & $0.012\pm0.002$ & $0.997$ & $0.829\pm0.002$ & $0.522\pm0.003$ & $13\pm1$ & $0.038 \pm 0.047$ & 1.000 \\ 
        GAT                     & $0.018\pm0.001$ & $0.996$ & $0.842\pm0.001$ & $0.541\pm0.002$ & $12\pm1$ & $0.090 \pm 0.111$ & 1.000 \\
        \midrule
        GC\,$\rightarrow$\,GC   & $0.007\pm0.001$ & $0.998$ & $0.821\pm0.002$ & $0.510\pm0.003$ & $14\pm2$ &$0.085 \pm 0.171$ & 1.000 \\ 
        GC\,$\rightarrow$\,GAT  & $0.021\pm0.003$ & $0.995$ & $0.842\pm0.003$ & $0.541\pm0.005$ & $9\pm2$  & $0.111 \pm 0.137$ & 1.000 \\ 
        \rowcolor{gray!15}
        GAT\,$\rightarrow$\,GC  & $0.013\pm0.004$ & $0.997$ & $0.820\pm0.001$ & $0.509\pm0.002$ & $10\pm1$ & $0.508 \pm 0.032$ &  1.000  \\ 
        GAT\,$\rightarrow$\,GAT & $0.028\pm0.007$ & $0.992$ & $0.845\pm0.004$ & $0.547\pm0.007$ & $8\pm1$  & $0.342 \pm 0.074$ &  1.000 \\ 
        \bottomrule
    \end{tabular}
    \caption{{\bf Comparison of models, averaged over five independent runs (mean $\pm$ standard deviation; standard deviations below $10^{-4}$ are omitted). The test-set columns list the loss and the per-cell classification metrics for the bubble interior: recall $=\mathrm{TP}/(\mathrm{TP}+\mathrm{FN})$, accuracy $=(\mathrm{TP}+\mathrm{TN})/N$ and precision $=\mathrm{TP}/(\mathrm{TP}+\mathrm{FP})$, for a support of 35081 bubble cells identified by region-growing (label 1). Components gives the number of connected components formed by the positive cells across the full training volume. The Sedov-test columns list the volume-weighted recall and precision against the reference interior at $t = 4.1\times10^{4}$~yr; precision is undefined (--) for models that select no cells. The single-layer models are GraphConv (GC), GATv2Conv (GAT), GAT with a residual connection, SAGEConv without its root weight, and an MLP with no graph; the two-layer models stack GC and GAT, with $\rightarrow$ indicating the order of the layers. All models are trained with the same hyperparameters as the adopted model (Table~\ref{tab:hyperparameter_3d}).}}
    \label{tab:model_metrics}
\end{table*}

\begin{figure}
    \centering
    \includegraphics[width=\linewidth, trim={5 5 5 5}, clip]{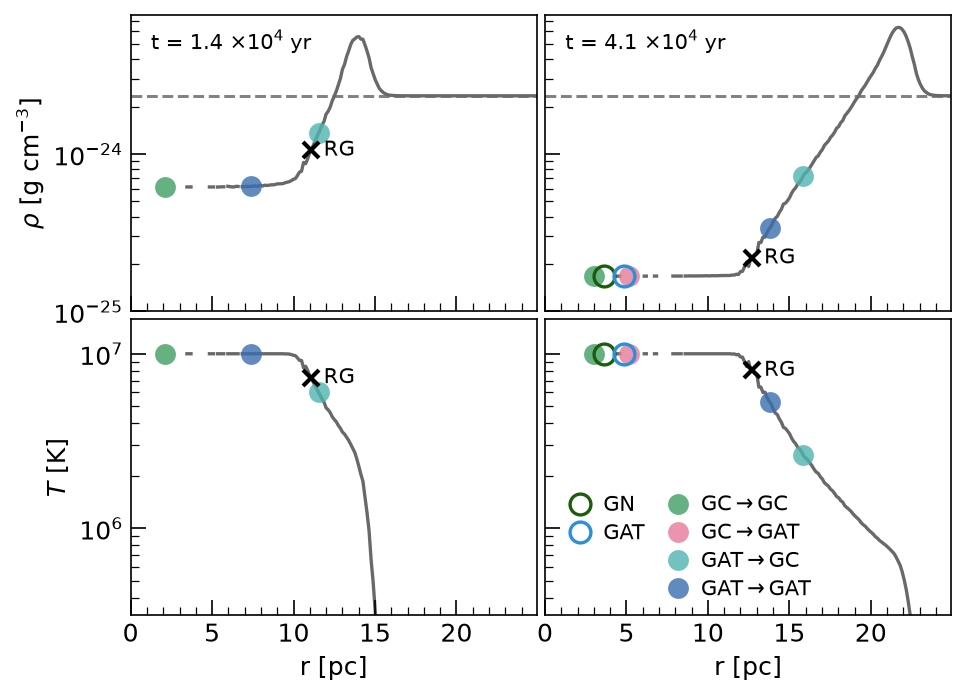}
    \caption{{\bf Radial profiles of gas density (top) and temperature (bottom) for the Sedov test in an earlier (left) and a later (right) snapshot, with the times indicated in the top panels. Profiles are volume-weighted, with dashed segments marking radial bins that contain no cell centres, and temperatures are capped at $10^{7}$~K to match the training simulation. The dashed line marks the ambient density, which bounds the reference interior. The black cross indicates the extent recovered by the region-growing method, with its radius taken as that of a sphere enclosing the same volume as the selected cells. The circles mark the same radius for each architecture, averaged over five seeds; architectures that select no cells are omitted. }}
    \label{fig:injection}
\end{figure}

Matching components across models by overlap separates them into two families: GraphConv, SAGEConv without its root weight, and GATv2Conv form one, while the MLP and GATv2Conv with a residual connection form the other. Within the first family, 9 to 10 of each model’s 13 to 15 components correspond one-to-one to a component of the other two; the MLP and the residual GATv2Conv share 14 of their 22 and 18 respectively. Across the two families, 9 to 12 components identified by models in the second have no counterpart in the first. Only one component is unique to the MLP: a group of six cells in a narrow, low-density lane with no coherent cavity around it, as might be expected of a model without spatial context.

Where both families identify the same region, they partition it differently, and the differences are systematic. Five MLP components fall within a single GraphConv component, with no apparent density contrast at their boundaries, suggesting that they represent fluctuations within a single structure. Conversely, four GraphConv components fall within a single MLP component, indicating that the MLP merges distinct, smaller structures. Relative to the MLP, four to five components in each model of the first family extend beyond the boundaries of an MLP component, with no corresponding cases in the reverse direction. These results suggest that neighbourhood aggregation both reduces fragmentation within structures and recovers them to larger extents.

{\bf To further assess the models, we apply each of them to the Sedov test; the recovered interiors are shown in Fig.~\ref{fig:injection}, and their recall and precision are listed in Table~\ref{tab:model_metrics}.} No model recovers volume outside the reference interior, so precision is unity wherever cells are selected, and the models differ only in recall. None of the single-layer models recovers any cells in the earlier snapshot. In the later snapshot, only GraphConv and GATv2Conv identify cells, {\bf with recalls of $0.038\pm 0.047$ and $0.090\pm 0.111$, respectively,} concentrated in the most rarefied gas near the centre; both vary strongly between seeds. {\bf The Sedov interior is hot but much denser than the bubble interiors in the training volume, so models that see at most their immediate neighbours, and therefore rely largely on absolute values rather than contrast with the wider surroundings, struggle to identify it.}

The performance of the two-layer models depends on both the choice and the ordering of the layers. GraphConv$\rightarrow$GraphConv selects only the most rarefied gas in both snapshots, and GraphConv$\rightarrow$GATv2Conv recovers no cells in the earlier snapshot and remains confined to the central region in the later one; {\bf their recalls in the later snapshot, $0.085\pm0.171$ and $0.111\pm0.137$,} again vary strongly between seeds. The two models with GATv2Conv first recover substantially larger regions with little scatter: in the later snapshot, recalls are $0.342\pm0.074$ for GATv2Conv$\rightarrow$GATv2Conv and $0.508\pm0.032$ for GATv2Conv$\rightarrow$GraphConv, the latter being the largest and most stable recovery. Placing the attention layer first therefore matters. With neither a self-loop nor a residual connection, the first GATv2Conv layer sees only the neighbouring cells, and the target cell's own properties enter only through the subsequent layer. Each cell is thus first characterised by its neighbourhood rather than its own physical properties. The stronger recovery achieved by this ordering suggests that neighbourhood context helps the network identify cavities whose interior conditions differ from those in the training volume.

\subsection{Identification of bubble shells} \label{sec:bubble_shell}
We then define \texttt{froth}-knock to identify shell regions surrounding the bubble interiors delineated by \texttt{froth}-aerate. This component performs two tasks: first, it segments the previously identified bubble interiors to distinguish individual bubbles; second, it assigns nearby dense gas cells to each bubble to form its shell through a label propagation method based on the local density gradient and connectivity.

\subsubsection{Bubble segmentation}
\label{sec:seg}
Although the GNN models classify cells across the full dataset as either bubble interiors or non-interiors, they do not separate individual bubble structures. Identifying individual bubbles is essential for measuring bubble properties and for studying their evolution and interaction with the surrounding ISM. When bubbles are spatially isolated, they can be identified using connected components of a graph, where each component consists of spatially adjacent cells linked through graph edges. In realistic galactic environments, however, bubbles often remain connected to neighbouring structures through narrow tunnels, causing purely connectivity-based extraction to merge physically distinct regions. The \texttt{froth}-knock component therefore applies additional segmentation operations to separate such structures, provided the resulting regions remain structurally distinct.

We identify and segment individual bubble structures using a graph-based algorithm applied to gas cells classified as bubble interiors by \texttt{froth}-aerate. The segmentation procedure relies on two assumptions: (i) inter-cell separations are approximately uniform, which follows directly from the requirement that bubbles be spatially resolved and (ii) bubble morphologies are predominantly compact rather than filamentary. An undirected graph is constructed in which nodes represent gas cells classified as being inside bubbles, and edges connect adjacent cells. The corresponding adjacency matrix is stored in compressed sparse row format using \texttt{csr\_matrix} in \texttt{scipy}. Segmentation is performed via an iterative $k$-core decomposition. At each iteration $i$, we: 
\begin{enumerate}
    \item[(1)] identify all connected components $\{C_i^j\}$ in the current graph, where $j$ indexes the components at that iteration;
    \item[(2)] remove nodes whose connectivity to neighbouring nodes is lower than in the previous iteration\footnote{The initial set of reduced-connectivity cells is determined relative to the full simulation volume.}; and
    \item[(3)] record parent--child relationships between components across successive iterations.
\end{enumerate}
A component $C_i^j$ is linked to a component $C_{i+1}^k$ if they share at least one node after the removal step, thereby forming a lineage tree that tracks the evolutionary history of structures throughout the decomposition.

From the full lineage tree, we identify \emph{primordial} components as those that, at some stage in the decomposition, enter a one-to-one evolutionary lineage that is preserved across all subsequent iterations (i.e.\ from that point onward, each parent component produces exactly one child component at each step). This criterion selects structures that survive at least one iteration and correspond to robust, coherent bubble cores. Bubble reconstruction is then performed by iteratively reversing the decomposition. At each reverse iteration, nodes removed at the corresponding forward step that remain unassigned are evaluated for connectivity to all components identified at the current or later reconstruction stages. Each such node is assigned to the component with which it shares the largest number of connections. This backward reconstruction allows primordial components to accrete their natural boundaries, while simultaneously enabling structures identified at later stages of the decomposition to grow independently. The resulting segmentation preserves structural hierarchy and yields physically coherent bubble identification.

This method efficiently segments beaded or lobate structures. In practice, for reliable bubble property studies, individual bubbles must remain sufficiently decoupled from neighbouring structures to minimise bias from interactions or exchange. Thus, components whose overlap with neighbouring regions exceeds a chosen threshold (discussed in Sec.~\ref{sec:resolution}) are iteratively merged to reduce over-fragmentation and noise. The overlap is measured after expanding each region by one-cell layer, and merging continues until no further components meet the threshold. An illustrative diagram of the bubble segmentation process using a contact threshold of 0.2 is shown in Fig.~\ref{fig:segmentation}.

\subsubsection{Shell assignment}
\label{sec:shell}
\begin{figure}
    \centering
    \includegraphics[width=\linewidth, trim={0.1 0 0.1 0 cm}, clip]{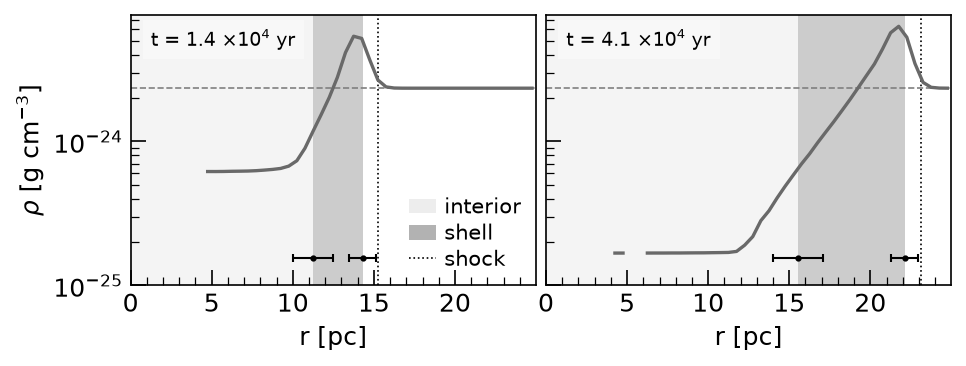}
    \caption{{\bf Shell assignment in the Sedov test, shown on the spherically averaged density profiles for the same two snapshots as in Fig.~\ref{fig:injection}. Light grey marks the interior identified by the model and dark grey the assigned shell, both at their boundary radii averaged over radial directions; error bars give the $1\sigma$ scatter of these radii across directions. The horizontal dashed line marks the ambient density, which defines the reference interior, and the vertical dotted line marks the shock, the outer edge of the shocked gas ($\rho > 1.05\,\rho_{\rm amb}$). The shocked gas thus spans from where the profile crosses the ambient density to the shock; the 5 per cent offset from $\rho_{\rm amb}$ is not visible at this scale.}}    
    \label{fig:sedov_shells}
\end{figure}

\begin{figure*}
    \centering
    \includegraphics[height=0.38\linewidth, trim={1 0.01 0.2 0.01cm}, clip]{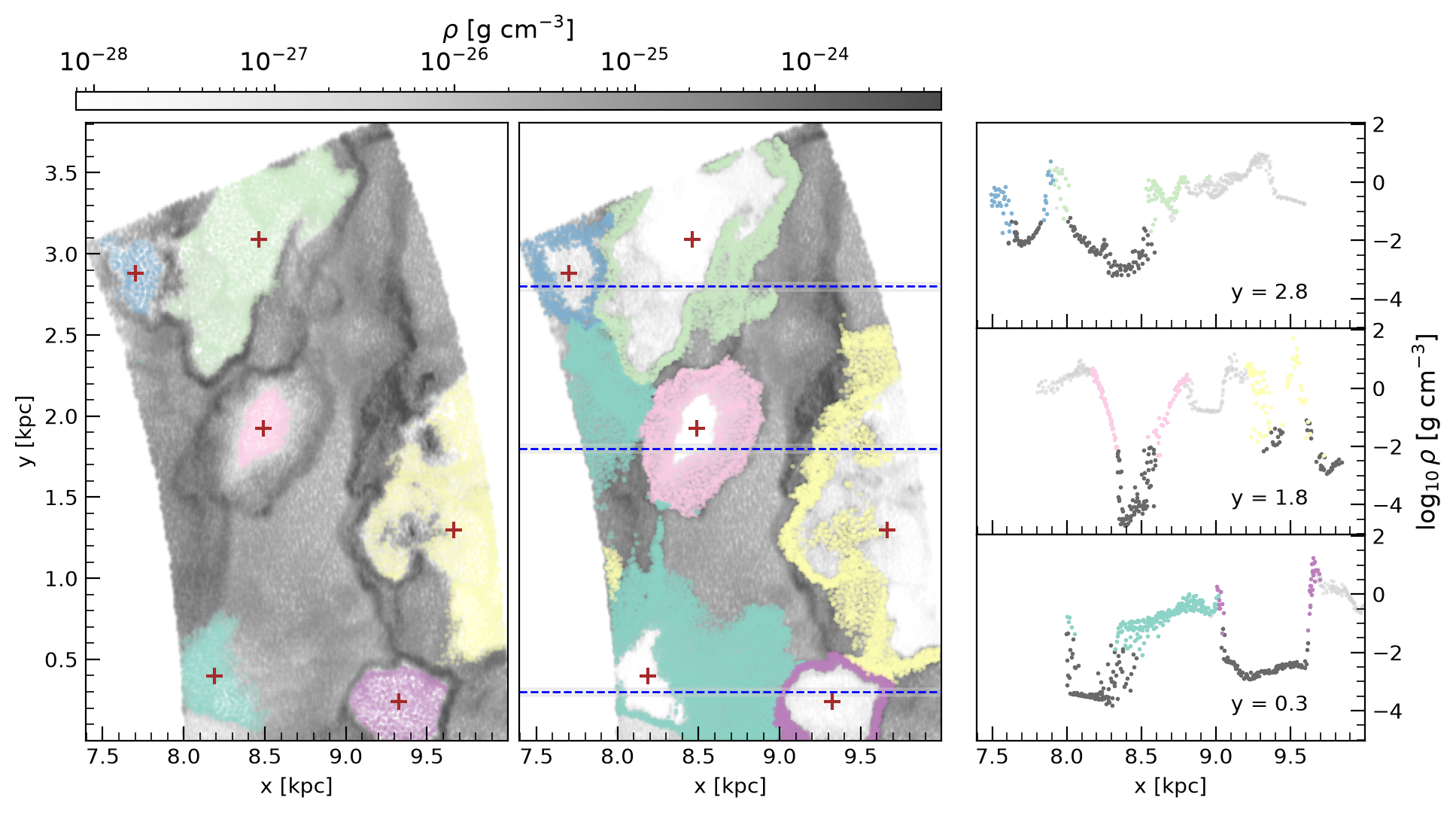}
    \includegraphics[height=0.29\linewidth, trim={270 0 350 295}, clip]{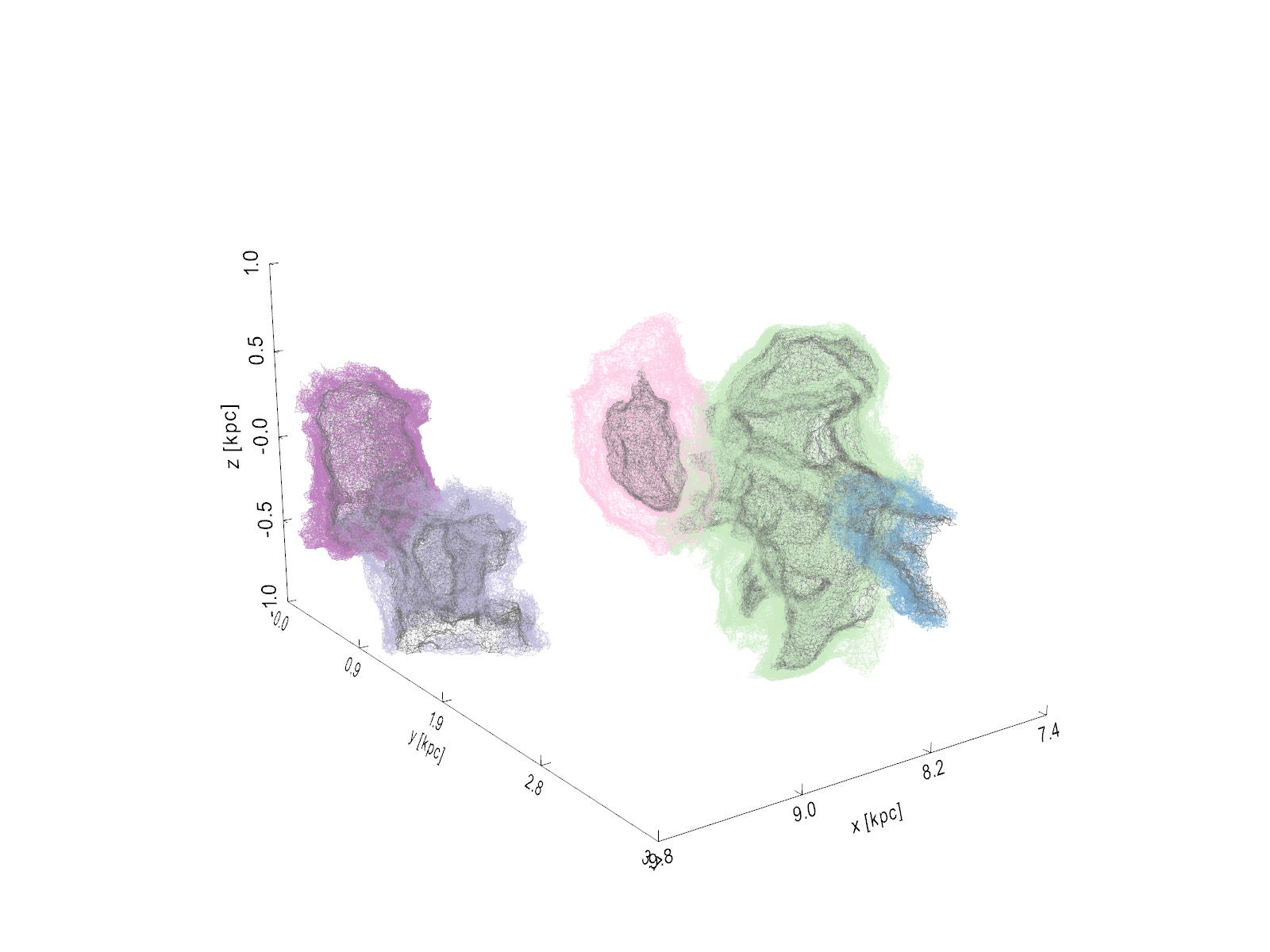}
    \caption{Bubble segmentation and shell assignment for a region with the same Galactocentric azimuthal range as Fig.~\ref{fig:ori_rg_gnn_inner}, but spanning $z \in [-0.125, -0.075]$~kpc, using \texttt{froth}-knock. The different $z$-range is chosen to highlight shell extraction in a distinct ISM environment. The left panel shows individual bubbles identified via iterative $k$-core decomposition, overlaid on the gas density map and coloured by bubble; gas cells belonging to each bubble are marked by coloured dots indicating their centres. Brown crosses marks bubble centres in the slice. The centre left panel shows the corresponding shell assignments. The centre right panel displays gas density profiles along the $x$-axis at $y = 0.3$, 1.8, and 2.8~kpc, with interior (grey) and shell (coloured) regions distinguished. The right panel renders the 3D surface meshes of the identified bubbles, showing their interiors and shells. The two extended bubbles (teal and yellow) are omitted for clarity. Note that the purple bubble in the slice sits atop a lavender bubble that lies below the slice plane.}
    \label{fig:bubble_shell} 
\end{figure*}

To set the stage for our shell assignment, we first define bubble shells in a simulation context. A shell forms when post-shock gas at the forward shock of an expanding supernova remnant (SNR) first becomes strongly radiative. By the end of Sedov–Taylor (ST) phase, cooling is strongest just behind the shock, where the density is the highest, producing a cool dense shell bounding the SNR of $1-10$~pc within $10^{3}-10^{5}$~years \citep[e.g.][]{weaver1977interstellar, 2015ApJ...802...99K, 2017ApJ...846..133K, 2017MNRAS.470.4453R, 2019MNRAS.483.2547R}. As it evolves, the shell enters a dissipation phase at around 1~Myr, characterised by decelerating expansion, decreasing density contrast, and broadening of the initially thin structure. Galaxy simulations, including ours, usually cannot capture the formation of the thin shell. Where the ST radius is unresolved, we inject the terminal momentum of the SNR locally, ensuring momentum conservation while the shell itself remains unresolved. Nevertheless, gas surrounding the SN can still be compressed, forming kinematic overdensities that trace the dissipating shell. We quantify these swept-up regions by identifying gas cells ahead of the density peak, {\bf proceeding} outwards from the SN site, which allows a consistent characterisation of feedback-driven structures even in the absence of a resolved shock. We note that an identified shell may combine overdensities swept up by unresolved SNe with the shells of SNe whose ST phase is resolved, such that its measured properties partly reflect the simulation resolution. Moreover, density-based identification alone cannot distinguish swept-up gas from pre-existing clumps, clouds, or filaments.

Once the bubble interiors are segmented, shell cells are assigned via density-ordered label propagation. For each candidate cell, its \textit{permitted} neighbours are defined as Voronoi neighbours with densities less than or equal to that of the candidate. A candidate is assigned directly to a bubble's shell if at least one permitted neighbour belongs to the bubble interior. Candidates not directly adjacent to the interior, but neighbouring already-assigned shell cells, require stricter criteria to prevent over-extension into the ambient medium. These are assigned only if: (i) all Voronoi neighbours belong to the same bubble, ensuring unambiguous membership; or (ii) at least a minimum number (detailed in Sec.~\ref{sec:resolution}) of Voronoi neighbours have densities less than or equal to the candidate and are already part of the bubble (interior or shell). This connectivity threshold ensures that the shell grows only along coherent density gradients. The propagation continues iteratively until no new assignments occur, at which point the bubble is fully extracted.

{\bf To assess how much of the swept-up gas is captured by this assignment, we apply it to the Sedov snapshots of Sec.~\ref{sec:validation}, for which the swept-up gas can be identified independently. The resulting shells are shown in Fig.~\ref{fig:sedov_shells}. We take the shocked gas, cells with $\rho > 1.05\,\rho_{\rm amb}$, as the reference. In both snapshots, the shell's outer boundary lies, on average over radial directions, within $1\sigma$ of the peak radius in the spherically averaged density profile, consistent with our definition. Thus, the shell contains all shocked gas up to the density peak. In the earlier snapshot, the reference shocked gas has a mass of 424\,M$_\odot$, while the assigned shell has a mass of 346\,M$_\odot$. Of the latter, 52\,M$_\odot$ consists of gas with $\rho < \rho_{\rm amb}$, which belongs to the reference interior but is not classified as interior by the model. The remaining 294\,M$_\odot$ therefore accounts for 0.69 of the reference shocked-gas mass. This fraction increases to 0.74 in the later snapshot. The unassigned shocked gas lies between the density peak and the shock front. In the analytic solution, these coincide, so this intermediate layer arises solely from the numerical broadening of the shock over approximately one to two cells. Its fractional contribution decreases as the shell expands. The same applies to the galaxy simulation: the assigned shell mass may underestimate the total swept-up mass, with the relative underestimate increasing as the shell size decreases relative to the cell size.}

Bubble segmentation and shell assignments from \texttt{froth}-knock for the same simulation azimuthal region as Fig.~\ref{fig:ori_rg_gnn_inner}, along with density profiles along $x$ at three $y$-cuts, are shown in Fig.~\ref{fig:bubble_shell}. The density profiles illustrate the method’s performance in different environments. In a relatively uniform medium (red, in bottom panel), the shell is captured at the density peak corresponding to the swept-up material ahead of the shock front. The light-green bubble corresponds to a large underdense region with a diffuse boundary; its shell, defined to extend to the density peak, blends with the ambient ISM due to weak density contrast rather than algorithmic limitations. In an inhomogeneous ISM (middle panel), where the shock front is less well-defined due to nearby dense structures, the method identifies the shell up to the point where the ambient density levels off, avoiding inclusion of neighbouring uniform regions. Near bubble boundaries (top panel), \texttt{froth}-knock reliably distinguishes individual shells even in complex regions. {\bf We note that, as the training simulation is purely hydrodynamic, its shells may be more sharply defined than in magnetised gas, where the shell gas is distributed more smoothly \citep{2018MNRAS.480.3511G}, while the main bubbles and the resulting surface-density structure remain largely unchanged.} These results demonstrate the robustness of \texttt{froth} across diverse environments. The right panel provides a 3D rendering of all extracted bubbles, giving an overview of the framework’s ability to identify superbubbles in galaxy simulations at the cell level, independent of their morphology.

\subsection{Parameters across resolutions}
\label{sec:resolution}
For the training simulation, we adopt the following parameters. We exclude Voronoi neighbour pairs separated by more than 50~pc, as these arise from irregular simulation geometry \footnote{{\bf The cut removes spurious Voronoi connections arising from the irregular, non-convex geometry of the zoom-in volume and is unnecessary for regular, box-shaped domains.}}. For \texttt{froth}-knock, individual bubbles are identified via k-core decomposition with five iterations. Tests over a range of values indicate that 5–10 iterations provide an effective balance between segmentation quality and runtime, as the iterations are inherently sequential and cannot be parallelised. During the regrowth stage, a candidate cell is added to a group if it intersects at least one cell already assigned to that group. If it intersects cells belonging to multiple groups, it is assigned to the group with which it intersects the most cells, provided that this number is at least two. The merging threshold is treated as a tunable parameter that depends on the scientific objective: higher values (e.g., 0.5) preserve morphological substructure, whereas lower values (e.g., 0.2) are better suited for integrated energetic measurements. 

Shell construction proceeds outward from the interior boundary. A candidate cell is assigned to the shell if it intersects at least one cell already associated with the bubble interior, or two already associated with the shell of the same bubble, and the procedure is repeated ten times. We consider six layers of candidate cells around each identified bubble, chosen by expanding from 1 to 15 layers and examining how the recovered shell content changes: it flattens beyond six {\bf (Appendix~\ref{app:shell_res})}. This is also consistent with \textsc{Arepo} resolving shocks over 3--4 gas-cell layers \citep{2015MNRAS.446.3992S}, the additional layers providing a buffer for the connectivity criteria. These parameters are implemented as default settings in \texttt{froth}.

Resolution affects the galactic bubble population in two ways. The first is through the formation of bubbles. When the Sedov–Taylor phase is resolved, the thermal energy of an individual supernova is retained, allowing a hot interior to form immediately. Small bubbles can therefore emerge from the earliest explosions, including in dense gas. When this phase is unresolved, the injected thermal energy is radiated away before it can drive significant expansion, and feedback is instead injected as momentum. A hot interior then develops only after repeated explosions have evacuated the surrounding gas, meaning that the earliest hot bubbles form later and are larger. Consequently, lower-resolution simulations contain fewer small hot bubbles, particularly in dense regions. The second effect concerns how individual bubbles are spatially sampled: a large bubble is represented by many cells at high resolution but by only a few, larger cells at low resolution. However, neither effect changes the local signature used to identify a bubble interior. The model in \texttt{froth}-aerate uses only temperature and density as node features, without information about cell size or the number of cells spanning a bubble, and classifies each cell according to its state relative to its neighbours. Provided that a hot cavity is resolved, its local signature remains comparable across resolutions, and we expect the method to transfer without retraining.

\begin{figure}
    \centering
    \includegraphics[width=\linewidth, trim=6 0 6 0, clip]{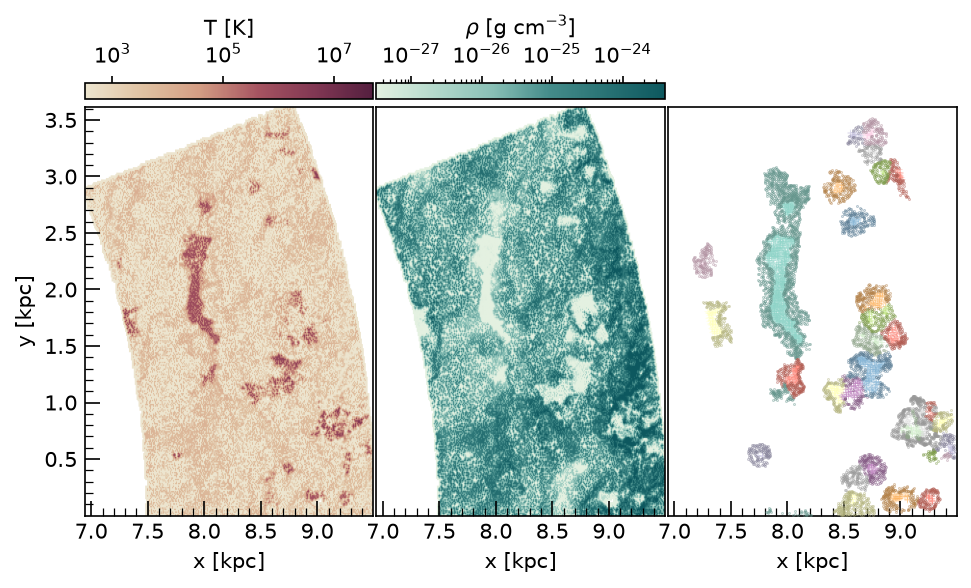}
    \caption{Resolution test of \texttt{froth}. Bubble identification with \texttt{froth} on a higher spatial resolution zoom-in simulation from Tan et al. (in prep.), with a maximum cell size of {6}~pc. The region corresponds to midplane gas within a vertical thickness of 5~pc and over the same azimuthal range as in Fig.~\ref{fig:ori_rg_gnn_inner}. From left to right: maps of gas density, gas temperature, and bubble identification, where bubbles are coloured distinctly and shells appear in darker tones.}
    \label{fig:test_high_resolution} 
\end{figure}

To assess bubble identification robustness across resolutions and the impact on parameter choices, we applied \texttt{froth} to simulations at both higher and lower spatial resolution than the training dataset. We focus on maximum cell size (spatial resolution) rather than mass resolution, since bubble interiors are low-density structures where spatial discretisation dominates. The higher spatial resolution simulation is an enhanced Galaxy zoom-in from Tan et al. (in prep.) with the same Galactic setup as the training simulation but a maximum cell volume of $10^{3}$~pc$^{3}$ (a spherical-equivalent radius of 6~pc) and a target mass resolution of 200~$M_{\odot}$. At this resolution, increased small-scale structure in density and temperature renders the fixed-threshold region-growing method unreliable. The \texttt{froth}-aerate model, however, can be applied directly to predict bubble masks of low-density, high-temperature regions. Because the interiors are sampled by more cells, increasing the number of neighbours per cell and hence the connectivity, we adopt stricter criteria to preserve the integrity of the recovered structures. During regrowth, a candidate cell is assigned to a group if it intersects a single group with more than two neighbouring cells or, in the case of multiple group intersections, if it has more than three neighbouring cells belonging to the target group. An example identification is shown in Fig.~\ref{fig:test_high_resolution}. 

\begin{figure}
    \centering
    \includegraphics[width=\linewidth, trim=6 0 6 0, clip]{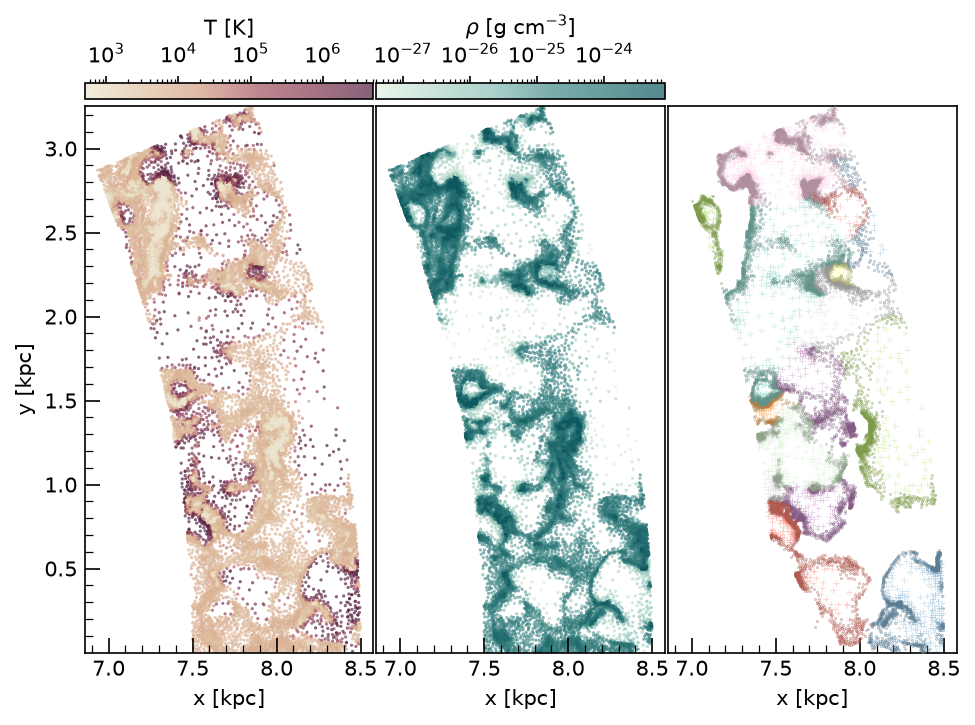}
    \caption{Constructed in the same manner as Fig.~\ref{fig:test_high_resolution} for the lower spatial resolution simulation from \citet{2026A&A...711A.103T}, with a maximum cell size of {30}~pc, but with gas properties shown as colour-coded scatter plots.}
    \label{fig:test_low_resolution} 
\end{figure}

We further evaluated \texttt{froth} on a lower spatial resolution Galaxy zoom-in from \citet{2026A&A...711A.103T}, with an imposed maximum cell volume of $10^{5}$~pc$^{3}$ (a spherical-equivalent radius of 30~pc) and a target mass resolution of 100~$M_{\odot}$. {\bf At this resolution,} bubbles a few hundred parsecs across are represented by only a few tens of gas cells, with their interiors sampled by a handful of large cells. {\bf Because of the larger cell spacing, we increase the neighbour distance cut to 250~pc to retain genuine neighbours.} The hot gas phase is also less well resolved, and {\bf the interior cells vary substantially in size, becoming smaller towards the bubble edge. As a result, a candidate cell adjacent to larger assigned cells may share fewer faces with them}. We therefore adopt a more lenient criterion: a candidate cell is assigned to the interior if it intersects any cell already assigned. The resulting identification is shown in Fig.~\ref{fig:test_low_resolution}. 

For the shells, we re-evaluate the maximum number of candidate layers in both the higher- and lower-spatial-resolution simulations, following the same procedure as for the training simulation; in all cases, the shell content converges by six layers. {\bf The shell cells in all three simulations have masses well below the target mass resolution; they are comparable in size to the interior cells except at lower spatial resolution, where they are smaller and share fewer faces with the assigned region. A stricter connectivity requirement would therefore reject genuine shell cells there, while the convergence shows that the default causes no runaway growth elsewhere, so we retain the default values for all shell parameters (Appendix~\ref{app:shell_res}).}

Adapting the criteria to a new simulation is computationally inexpensive: \texttt{froth} accepts user-specified gas properties, while \texttt{froth}-plots provides the diagnostics to inspect the result, allowing a representative region to be tested without loading a full snapshot or performing a parameter scan. Together, {\bf these tests show that \texttt{froth} is applicable across resolutions with parameter adjustment, recovering coherent bubble structures over two orders of magnitude in cell volume, with typical cell sizes from 6 to 30~pc.} The limited parameter adjustment required reflects differences in resolution and thermodynamic sampling, and underscores the flexibility and broad applicability of the method. Usage and runtime are provided in Appendix~\ref{app:usage}.


\subsection{Extension to projected maps}
\label{sec:2d_model}
The \texttt{froth} framework is inherently dimension-agnostic as it relies solely on Voronoi tessellations constructed from physical positions rather than on the coordinate values, and therefore extends naturally from 3D simulations to 2D projected data or galaxy images. In 2D, neighbouring cells are determined simply from pixel adjacency. To extend \texttt{froth} to high-resolution galaxy observations, we trained a GNN model in \texttt{froth}-aerate using gas surface density, as the only input feature, reflecting observational availability. Ideally, we would use intensities from synthetic observations; however, their generation is beyond the scope of this work. To bring our method to bear on observational data, we assume, following previous studies \citep[e.g.][]{2023ApJ...944L...8S}, a linear proportionality between PAH intensity and gas surface density. Since the network input is log-transformed and robust-scaled for each image prior to inference, the normalisation of this relation is immaterial, allowing us to apply the model trained on gas surface density to the observed PAH intensity.

For training, we construct a face-on surface density map, $\Sigma$, for the zoom-in region {\bf of the same snapshot (Sec.~\ref{sec:dataset})} by summing the gas mass along the Galactic $z$-direction within $|z| < 1$~kpc of the disc mid-plane and dividing by the pixel area. The pixel scale is chosen to match the image to be analysed; here we adopt 10~pc, corresponding to the observations of Sec.~\ref{sec:image}. The map is then convolved with the point spread function (PSF) of the relevant telescope filter. To aid generalisation to real observations, we augment the training set in two independent ways, {\bf each with probability 0.5}. The first adds noise to the convolved map, targeting a signal-to-noise ratio drawn uniformly between half and twice that of the corresponding real image. The second adds 400--600 point sources, each already shaped by the instrumental PSF, at random positions, with fluxes drawn uniformly from $[0.1,\,10] \times \Delta\Sigma$, where $\Delta\Sigma$ is the difference between the 99th percentile and the median of the non-zero pixel values of $\Sigma$. {\bf We refer to each resulting realisation, which serves as the model input, as $\Sigma_{\rm obs}$, and generate a pool of 500 in advance.}

A single line of sight typically contains a mixture of bubble and non-bubble gas, which limits unambiguous localisation in projection. To quantify the imprint of feedback-driven bubbles, we generate a bubble-free reference surface-density map that approximates the map the galaxy would have produced had the bubbles never formed, by replacing the gas within bubble interiors and shells, identified in 3D with \texttt{froth}, with ambient material drawn from the surrounding region 50--200~pc beyond each bubble {\bf (see Appendix~\ref{app:cf_map})}. This allows us to define a continuous, per-pixel measure of the normalised surface-density deficit,
\begin{equation}
  f_{i,\rm 2D} = \frac{\Sigma_{\rm{ref}, i} - \Sigma_{i}}{\Sigma_{\rm{ref}, i} + \Sigma_{i}} ,
\end{equation}
where $\Sigma_{i}$ and $\Sigma_{\rm{ref}, i}$ are the surface density at pixel $i$ in the original and reference maps, respectively. We normalise rather than adopt $\Sigma_{\mathrm{ref}} - \Sigma$, which depends on the local gas surface density and so conflates the fraction of gas mass removed with the total mass of the region. By construction, $f_{i,\rm 2D} \in [-1, 1]$: zero where feedback has left no imprint, approaching unity where little emission remains, and negative in swept-up shells. {\bf We note that $f_{\rm 2D}$ is a reconstructed reference rather than an independently known truth: it inherits both the uncertainties of the 3D identification and the assumptions of the replacement.}

Gas unaffected by the bubble contributes equally to $\Sigma$ and $\Sigma_{\rm ref}$, so its presence dilutes the normalised deficit: a given bubble therefore yields a smaller $f_{\rm 2D}$ wherever this unaffected gas is more massive. We therefore modify the segmentation step implemented in \texttt{froth}-knock for the 2D case, using a rank-based sweep rather than the thresholded mask used in 3D. Pixels are ordered by $f_{\rm 2D}$ and added one at a time; each pixel either seeds a new component or joins an existing one through its labelled neighbours, with neighbours defined by 4-connectivity. This is more restrictive than the 8-neighbour (full) connectivity used to construct the graph input to the network, and is chosen here to prevent distinct components from merging spuriously. Whenever a pixel touches more than one component, it is assigned to the component with which it shares the largest overlap; for each pair of adjacent components we then compute the fraction of shared boundary pixels relative to each component's total boundary, exactly as for the 3D gas cells. When this shared boundary fraction exceeds a chosen threshold, the two components are merged and the result recorded as a new component, preserving a record of which structures combined and at what level. Since a new component is seeded at every local maximum of $f_{\rm 2D}$, we discard maxima whose prominence falls below the amplitude of small-scale fluctuations in the map, measured as the median absolute deviation of the residual after smoothing to the beam scale.

Once every pixel has been added, the resulting hierarchy of components is resolved from the bottom up, {\bf after discarding components smaller than the beam. Each remaining component is assigned a score, defined as the product of its area in pixels, $N_{\rm pix}$, and its persistence, $P$,
\begin{equation}
    S = N_{\rm pix}\,P, \qquad P = \frac{r_{\rm birth} - r_{\rm death}}{N_{\rm scan} - 1},
\end{equation}
where $r_{\rm birth}$ is the rank of the pixel at which the component is born, $r_{\rm death}$ is the rank at which it merges into a larger component, and $N_{\rm scan}$ is the total number of pixels in the image. Persistence therefore represents the fraction of the pixel scan over which a component exists independently and depends solely on the pixel ordering. Deficit values thus enter the procedure only through the prominence threshold, which, together with the merge fraction and the minimum component size, forms one of three remaining parameters of the method.} The score of each component is compared with the sum of the scores of its nested components, and the component or set of nested components with the larger total score is retained, yielding a non-overlapping catalogue of individual bubbles. Note that this scoring predictably favours larger components; we retain the full component tree as one of the outputs, preserving all candidate components for users to select from using their own criteria.

The 2D model shares the same architecture as the 3D case as detailed in Sec.~\ref{sec:model_arch} but with reduced dimensionality: a hidden layer of 32 and four attention heads for the GATv2Conv layer, reflecting the reduced number of input node features. {\bf We also investigated whether a broader spatial context improves the detection performance by replacing GraphConv with APPNP to extend the receptive field; this modification yields no improvement (Appendix~\ref{app:2d_model}).} Since identifying individual bubbles depends only on the ordering of $f_{\rm 2D}$, rather than its absolute value, we train the network to reproduce that ordering using a pairwise ranking loss. For a pixel pair $(i,j)$, $\Delta f = f_i - f_j$ is the difference in the true deficit and $\Delta p = p_i - p_j$ the corresponding difference in the prediction:
\begin{equation}
\begin{split}
\mathcal{L} &= \frac{\sum w_{ij}\,\mathrm{softplus}(-\Delta p\,\mathrm{sgn}\,\Delta f)}{\sum w_{ij}} + \lambda\,\mathrm{MSE}, \\
w_{ij} &= \min(|\Delta f|,\ \sigma_f)
\end{split}
\end{equation}
{\bf At each epoch, a realisation of $\Sigma_{\rm obs}$ is drawn at random from the pool, and a fresh set of pairs, totalling twice the number of pixels in the image, is sampled uniformly from it.} The weights are capped at $\sigma_f$, the standard deviation of the true normalised deficit across the image, so that extreme-contrast pairs cannot dominate. The mean-squared-error term, computed between the predicted and true deficits over {\bf the training} pixels and weighted by $\lambda = 0.1$, is included only to fix the scale of the output. We monitor convergence with the fraction of correctly ordered pairs in a fixed validation set, drawn once at the start of training from a separate noisy, source-injected realisation of {\bf the training snapshot}. {\bf Half of these pairs are drawn from across the image and half are separated by at most 20 pixels (200~pc) in each direction, so that the metric probes both the global ordering and the local contrast that defines bubble boundaries. Pairs whose $f_{\rm 2D}$ values differ by less than $0.1\,\sigma_f$ are excluded.} The final validation ranking accuracy is {\bf 0.829}, compared with {\bf 0.803} for ordering by $-\Sigma_{\rm obs}$ alone, and is reproducible across runs to within 0.0003. The hyperparameters, {\bf selected using this metric,} are listed in Table~\ref{tab:hyperparameter_2d}.

\begin{figure}
    \includegraphics[width=\linewidth, trim=5 5 5 5, clip]{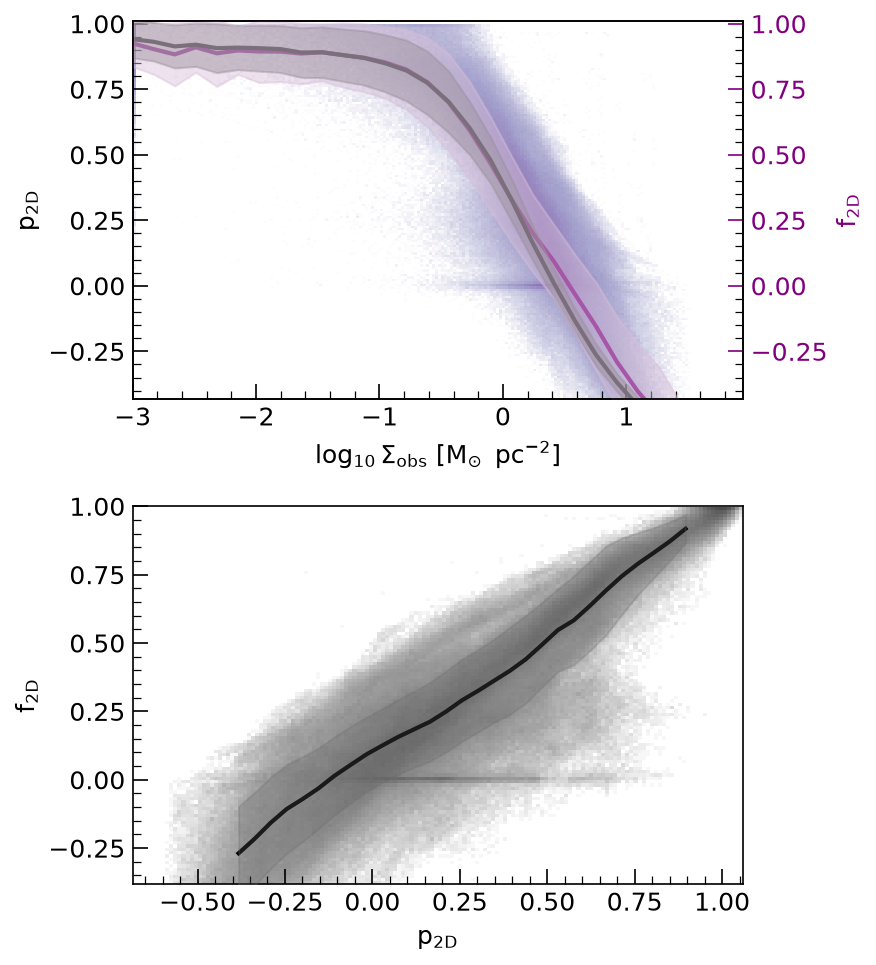}
    \caption{{\bf Performance of the 2D model on one test realisation. The upper panel shows the mean normalised surface-density deficit, $\langle f_{\rm 2D} \rangle$ (purple; right axis), and the mean model prediction, $\langle p_{\rm 2D} \rangle$ (black; left axis), as functions of $\Sigma_{\rm obs}$; the values of $p_{\rm 2D}$ are rescaled onto the range of $f_{\rm 2D}$ using their 3rd and 97th percentiles. The lower panel displays $\langle f_{\rm 2D}\rangle$ against $p_{\rm 2D}$; the mean relation is close to linear across the range. In both panels, shaded regions indicate $1\sigma$ deviations around the mean, and the background shows the 2D distribution, with darker colours indicating higher bin counts.}}    
    \label{fig:2d_model} 
\end{figure}

{\bf We test the trained model on five realisations of $\Sigma_{\rm obs}$, constructed in the same way as for training but from a snapshot taken 20~Myr later ($t = 2655$~Myr). Figure~\ref{fig:2d_model} shows the results}. The upper panel displays the model output, $p_{\rm 2D}$, and the normalised surface-density deficit, $f_{\rm 2D}$, as a function of the observed surface density for pixels in {\bf one realisation}. In general, $f_{\rm 2D}$ exhibits substantial scatter at fixed $\Sigma_{\rm obs}$, indicating that $\Sigma_{\rm obs}$ alone cannot reliably distinguish between bubble and non-bubble pixels. The mean prediction follows the mean normalised deficit over the same range, recovering its dependence on $\Sigma_{\rm obs}$. The lower panel compares the two directly: after rescaling $p_{\rm 2D}$ to the 3rd--97th percentile range of $f_{\rm 2D}$, the mean relation is close to {\bf linear}, with a scatter of {\bf $0.150 \pm 0.001$ across the five realisations ($0.44\,\sigma_f$, where $\sigma_f$ is the standard deviation of $f_{\rm 2D}$).}

We apply the same extraction procedure to $f_{\rm 2D}$, $p_{\rm 2D}$ and $-\Sigma_{\rm obs}${\bf, discarding peaks whose prominence falls below a noise threshold. The $f_{\rm 2D}$ catalogue, corresponding to a perfectly known deficit, serves as the reference, whereas the $-\Sigma_{\rm obs}$ catalogue provides the baseline in the absence of the model. Comparing both with the $p_{\rm 2D}$ catalogue allows us to quantify the contribution of the model.} For $\Sigma_{\rm obs}$, the noise level is known by construction, so we express the map in signal-to-noise units and set the threshold to two. The $f_{\rm 2D}$ and $p_{\rm 2D}$ maps carry no such noise, we set their threshold to the amplitude of their small-scale fluctuations, quantified by the median absolute deviation of the residual map after subtraction of a beam-matched Gaussian-smoothed version of the original map. In both cases, the thresholds are designed to suppress fluctuations without removing genuine structure. During the construction of the hierarchy, we exclude components smaller than two pixels; the final, non-overlapping set further excludes components smaller than four pixels. Throughout, we adopt an opening fraction threshold of 0.25, such that a component is retained as independent only if no more than a quarter of its boundary is shared with other components.

\begin{figure}
    \centering
    \includegraphics[width=\linewidth, trim={0 0 0 0}, clip]{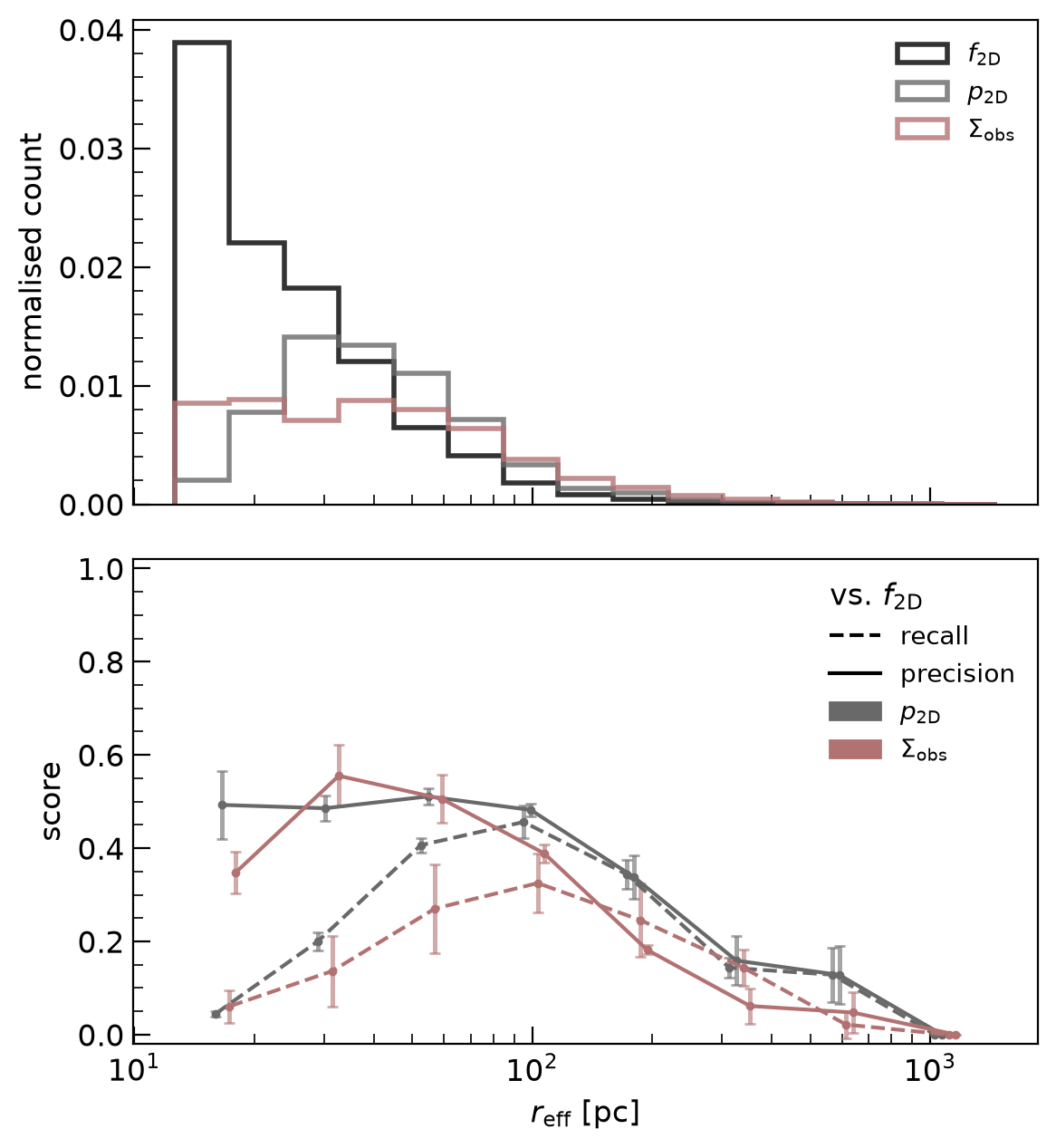}
    \caption{Comparison of the bubbles detected from $f_{\rm 2D}$, $p_{\rm 2D}$ and $\Sigma_{\rm obs}$. The upper panel shows their size distributions {\bf for one test realisation}, all truncated at the four-pixel extraction limit, $r_{\rm eff} \approx 12$~pc. The lower panel shows the strict recall and precision of the objects identified in $p_{\rm 2D}$ and in $\Sigma_{\rm obs}$, relative to the reference objects identified in $f_{\rm 2D}$, as functions of size{\bf, averaged over the five realisations, with error bars showing the standard deviation; points are offset slightly in size for clarity. Recall, the fraction of reference objects recovered, is binned by the size of the reference objects; precision, the fraction of detections matched to a reference object, is binned by the size of the detections. Matches are defined in Sec.~\ref{sec:2d_model}.}}
    \label{fig:comp_model_den}
\end{figure}

{\bf The extraction yields 1746 components from $f_{\rm 2D}$ and, averaged over the five realisations, $862 \pm 58$ and $780 \pm 306$ from $p_{\rm 2D}$ and $\Sigma_{\rm obs}$, respectively. The $\Sigma_{\rm obs}$ catalogue is strongly sensitive to the noise level: from the least to the most noisy realisation, the number of components falls from 1258 to 491, whereas that from $p_{\rm 2D}$ varies only between 783 and 923. As the $\Sigma_{\rm obs}$ threshold is fixed at twice the noise level, more dips exceed it as the noise decreases, whereas the threshold for $p_{\rm 2D}$ is set by the fluctuations of the model output, which change little with the noise.} Since \texttt{froth} identifies bubbles as connected pixels without imposing a geometric model, we define an effective radius by equating the measured area to that of a circle;
\begin{equation}
    r_{\rm eff} \equiv \sqrt{\frac{A_{\rm total}}{\pi}},
\end{equation}
where $A_{\rm total} = \sum_{i \in \Omega} A_{\rm pix}$ is the total area of the bubble, $\Omega$ denotes the set of pixels comprising the bubble, and $A_{\rm pix}$ is the physical area per pixel. The upper panel of Fig.~\ref{fig:comp_model_den} shows the size distributions from one realisation; the others are similar. The $f_{\rm 2D}$ sample contains an excess of small objects, which is absent from both $p_{\rm 2D}$ and $\Sigma_{\rm obs}${, although $\Sigma_{\rm obs}$ recovers more small objects at lower noise levels.} .\footnote{The sensitivity persists with the fluctuation-based threshold used for $p_{\rm 2D}$, which yields between 2271 and 4316 components.}

We match the objects identified in $p_{\rm 2D}$ and $\Sigma_{\rm obs}$ to those extracted from $f_{\rm 2D}$. Two objects are linked if their intersection over union (IoU) is at least 0.3 or if at least half of the smaller object lies within the larger one. Under strict matching, only one-to-one links count as matches, whereas loose matching accepts any link. The lower panel of Fig.~\ref{fig:comp_model_den} shows the strict recall, the fraction of reference objects recovered, and the strict precision, the fraction of detections associated with a reference object, as functions of size, {\bf averaged over the five realisations.} {\bf Both recalls remain below 0.5 across all size bins; the model achieves higher recall and precision in most bins, with $\Sigma_{\rm obs}$ marginally ahead only near 17~pc in recall and near 30~pc in precision. Over all sizes, the strict recall is $0.224 \pm 0.016$ for the model and $0.162 \pm 0.069$ for $\Sigma_{\rm obs}$, and the strict precision $0.454 \pm 0.018$ and $0.359 \pm 0.021$, respectively. The model thus recovers a larger fraction of the reference objects under strict matching, at higher precision and with smaller variation between realisations. This comparison is robust to the choice of extraction parameters (Appendix~\ref{app:2d_dependence}).}

These low strict scores raise the question of whether the reference structures, particularly the smaller ones, are missed entirely or recovered as part of larger detections. {\bf Loose matching, which measures overlap with reference structures rather than the accurate recovery of individual bubbles or their sizes, gives a recall of $0.629 \pm 0.013$ for the model and $0.608 \pm 0.017$ for $\Sigma_{\rm obs}$, at comparable precision ($0.902 \pm 0.018$ versus $0.896 \pm 0.040$).} In both cases, merging dominates over splitting: {\bf for the model, $37 \pm 3$\% of reference objects are subsumed into detections that encompass several, compared with $42 \pm 7$\% for $\Sigma_{\rm obs}$, whereas only about 3\% are split across more than one in either case. Small, low-contrast bubbles embedded in dense environments are the least completely recovered (Appendix~\ref{app:2d_dependence}).}

{\bf The higher strict recall and precision of the model indicate that it exploits spatial structure that the surface density alone does not provide.} The relative reliability of $\Sigma_{\rm obs}$ and the model-based predictions nevertheless depends on whether bubbles are identified primarily as underdense regions or as regions of relatively uniform density enclosed by prominent shells, and on how these features are affected by projection. {\bf As both $\Sigma_{\rm obs}$ and $p_{\rm 2D}$ are least complete for small, low-contrast bubbles embedded in dense gas, the limitation lies in the projected data rather than in the choice of field used for identification: these non-detections have little or no deficit in surface density, most likely owing to line-of-sight confusion and limited resolution.} In PAH emission, the destruction of PAHs in bubble interiors and the stronger illumination of the shells would likely enhance the contrast relative to that in surface density; we leave the modelling of this with dust radiative transfer to future work.

\section{Application to \emph{JWST} observations of NGC~628}
\label{sec:image}
NGC~628 is a nearly face-on spiral galaxy hosting a large population of interstellar bubbles, with more than 100 H~{\sc i} holes identified in the THINGS survey \citep{2011AJ....141...23B, 2008AJ....136.2563W}, spanning sizes from 0.2 to 2~kpc. Recently, \citet{2023ApJ...944L..24W} combined \emph{JWST} imaging with existing multi-wavelength data, showing that its bubble structures are most clearly visible in \emph{JWST}/MIRI F770W imaging, and produced a corresponding visual bubble catalogue. This provides an ideal case study for comparing bubble detection methods. As a demonstration of applicability to real observational data, we apply \texttt{froth}, with the trained 2D model in \texttt{froth}-aerate, to \emph{JWST}/MIRI F770W imaging of NGC~628. This observation is part of the PHANGS--\emph{JWST} Cycle 1 treasury program (Project ID 02107; see \citealt{2023ApJ...944L..17L} for details of the observations and \citealt{Williams2024} for a description of the data reduction pipeline). In the following, we use the observed intensity directly as model input (Sec.~\ref{sec:2d_model}), match the identified bubbles object by object with the catalogue of \citet{2023ApJ...944L..24W}, and compare their size distributions.

The MIRI F770W band {\bf primarily} traces emission from polycyclic aromatic hydrocarbons (PAHs) \citep{tielens2008interstellar}, which form in association with evolved stars or directly within molecular clouds and emit through re-radiation of absorbed stellar UV and optical photons \citep[e.g.][]{cherchneff1992polycyclic, mcguire2021detection}. As a result, star-forming regions exhibit enhanced PAH emission driven by a stronger local interstellar radiation field (ISRF) and increased PAH production. PAH emission depends on the grain size distribution and ionisation state, both governed by local conditions \citep{draine2021excitation, narayanan2023framework}, and is further altered by destruction processes such as thermal sputtering, {\bf UV photodissociation} and supernova shocks 
\citep{hunt2010spitzer, nozawa2015evolution}. These effects introduce a non-linear and spatially varying relation between PAH emission and gas {surface} density. Bright regions associated with star formation and spiral arms can dominate the signal and alter the contrast of nearby bubble structures, and may therefore affect model performance on PAH-based observations. A quantitative assessment would require simulations incorporating dust evolution and radiative transfer to generate synthetic PAH emission, which is not attempted here. Accordingly, the surface density-based identification adopted in this work, and any quantities derived from it, are subject to uncertainties arising from the conversion between PAH emission and gas surface density.

\begin{figure*}
    \centering
    \includegraphics[width=\linewidth]{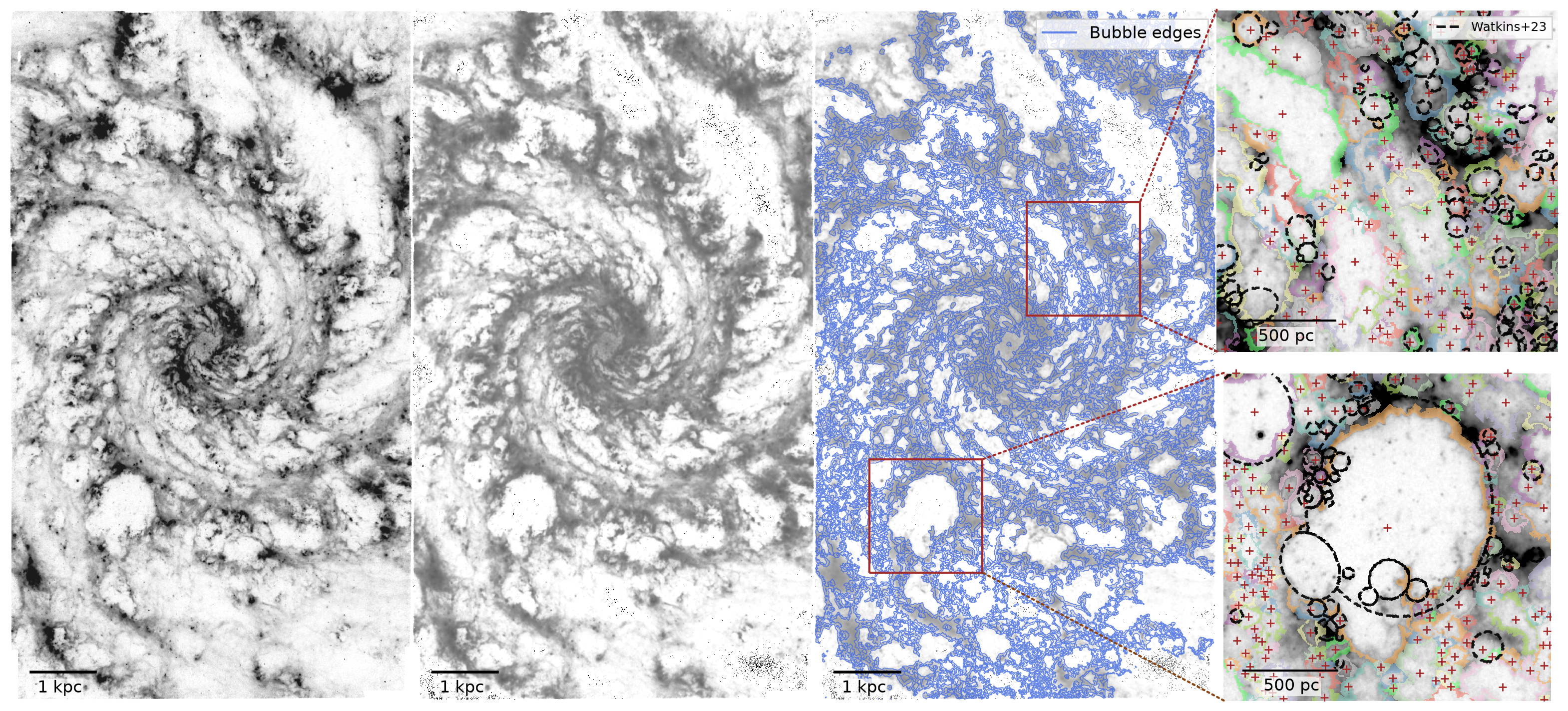}
    \caption{Bubbles identified in NGC~628 from \emph{JWST}/MIRI F770W imaging \citep{2023ApJ...944L..17L}. From left to right, the first three panels show: the arcsinh-stretched F770W image; the model prediction; and the resulting bubble identification map (opening fraction threshold 0.25, shells grown over 10 pixel layers), with the edges of individual bubble interiors outlined. The two right-hand panels zoom in on representative regions, with individual shells colour-filled, centres marked by crosses, and bubbles catalogued by \citet{2023ApJ...944L..24W} overlaid as black dashed ellipses. The upper zoom highlights an arm and inter-arm region, where elongated bubbles in the inter-arm area are oriented roughly along the spiral arm, while smaller, clustered bubbles are concentrated near the arm and larger ones tend to align perpendicular to it. The lower zoom shows the Phantom Void region, illustrating the robustness of the detection method in complex, multi-scale environments.}
    \label{fig:obs_example_jwst} 
\end{figure*}

\begin{figure}
    \centering
    \includegraphics[width=\linewidth]{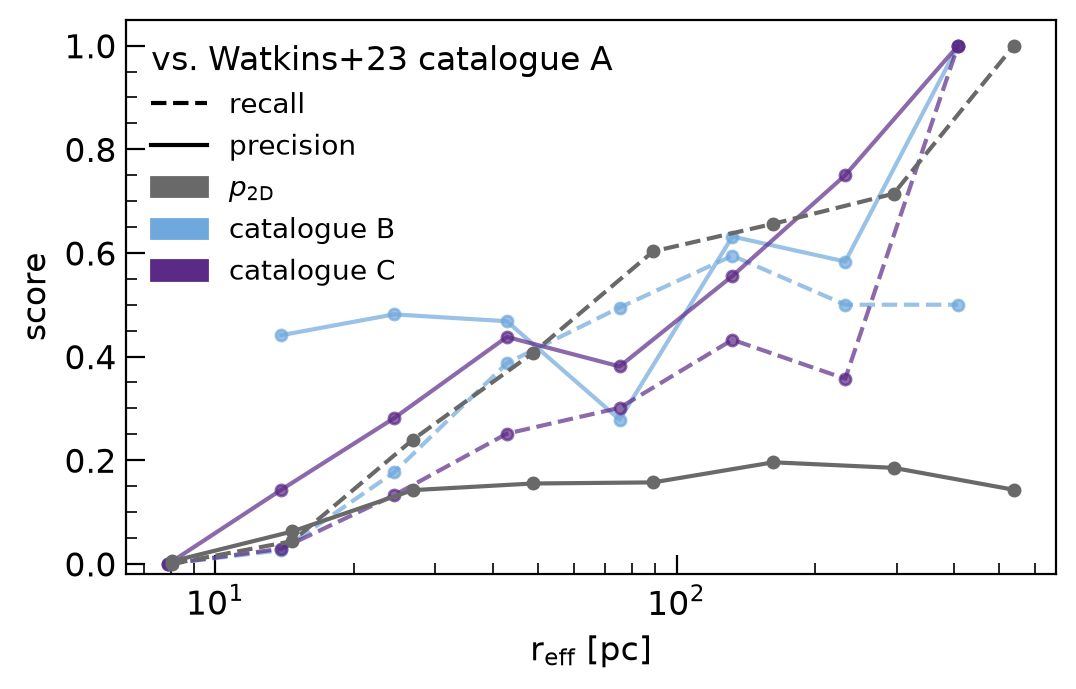}
    \caption{{\bf Strict} recall and precision, as functions of bubble size, of the bubbles detected in the model prediction, $p_{\rm 2D}$, {\bf relative to catalogue A, the main manual catalogue of \citet{2023ApJ...944L..24W}, shown together with those of their catalogues B and C relative to A.} Recall is the fraction of catalogue-A bubbles recovered, binned by their size; precision is the fraction of detected bubbles matched to a catalogue-A bubble, binned by detected size. {\bf Matches are defined as in Sec.~\ref{sec:2d_model}.}}
    \label{fig:rp_Watkins}
\end{figure}

The \texttt{froth} framework is then applied to the observational image to show the method in practice. Bright pixels within bubble interiors, arising from internal substructure or foreground/background stars, can introduce holes in the identified regions, these are closed using morphological dilation to reduce structural noise. The resulting bubble identifications are shown in Fig.~\ref{fig:obs_example_jwst}. The GNN model identifies regions of consistently low intensity within denser structures. The \texttt{froth}-knock component then segments and extracts the associated shells using the same density-gradient approach as in the 3D case. 

We compare \texttt{froth} with the catalogue of \citet{2023ApJ...944L..24W}, which relies on visual identification of complete or partially circular shell structures. The model identifies {\bf 3625} bubbles, against 1694 in the catalogue. {\bf The recall is 0.300 for strict and 0.563 for loose matches, and the precision is 0.135 and 0.200, respectively.\footnote{The bubbles of \citet{2023ApJ...944L..24W} are represented as ellipses, which we rasterise onto the same pixel grid, whereas \texttt{froth} detections retain their original pixel masks.} The difference between the strict and loose recall arises primarily from merging: 25\% of the catalogue bubbles are merged with neighbouring bubbles into a single \texttt{froth} detection, and 2\% are split into several. For context, catalogues B and C of \citet{2023ApJ...944L..24W} reach a strict recall of 0.226 and 0.158 and a strict precision of 0.456 and 0.339, respectively, relative to their main catalogue, so the strict recall of the model exceeds the agreement between the manual catalogues themselves.}

Figure~\ref{fig:rp_Watkins} shows the dependence of the strict recall and precision on bubble size. The recall of the model exceeds 0.5 for bubbles larger than 100~pc and is lower for smaller ones; {\bf even between the manual catalogues, small bubbles are the least consistently matched, and the recall of the model is comparable to or higher than theirs at all sizes.} The precision of the model remains low across the size range, reflecting its larger number of detections. A more detailed comparison in the Phantom Void region (lower right panel of Fig.~\ref{fig:obs_example_jwst}) shows that \texttt{froth} identifies smaller bubbles surrounding the void, as well as clustered structures in regions associated with stellar feedback, consistent with \citet{2023ApJ...944L..24W}. It also identifies bubbles in the adjacent region, where the visual catalogue contains none.

Missed objects arise primarily for bubbles embedded within shells or strongly overlapping with larger structures. These features are not consistently recovered across the three independent catalogues of \citet{2023ApJ...944L..24W}, indicating ambiguity in their definition, as they do not correspond to clearly separable underdense regions in the data. This behaviour is consistent with the design of \texttt{froth}-knock, whose segmentation step enforces a non-overlapping decomposition. As a result, blended or nested features are represented as single structures. This reduces the subjectivity associated with the manual identification, particularly in regions dominated by nested cases. At the same time, \texttt{froth} identifies additional underdense regions not included in the manual catalogue. Overall, these results indicate that the method provides an objective and reproducible framework for bubble identification in complex galactic environments as seen in high-resolution imaging data.

\begin{figure}
    \centering
    \includegraphics[width=\linewidth]{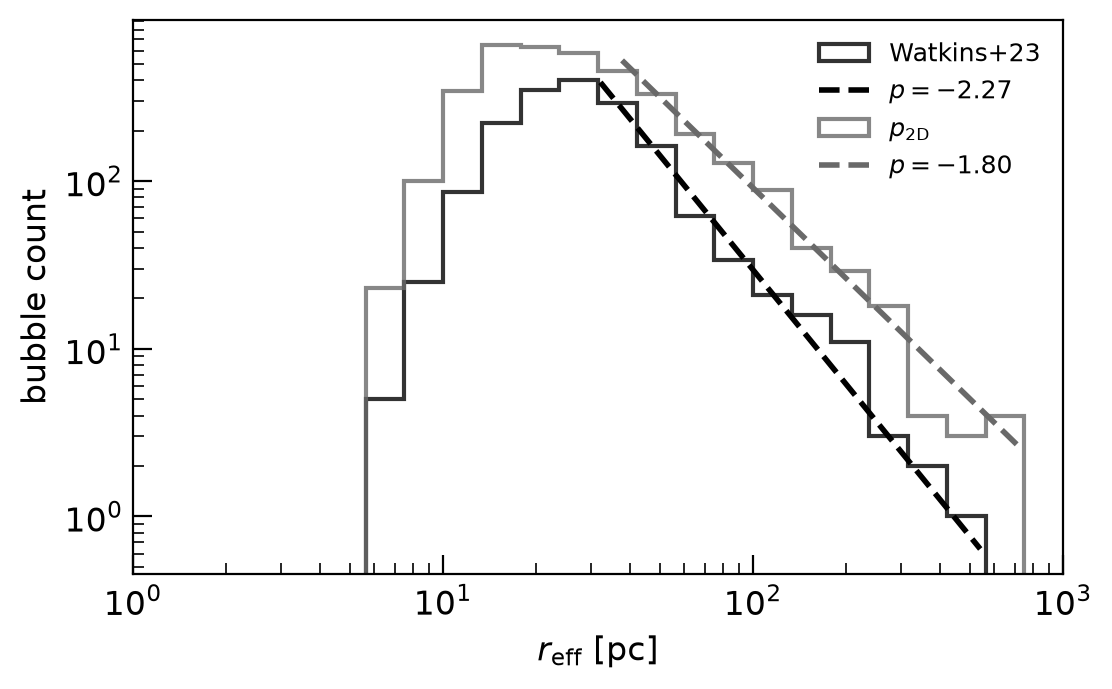}
    \caption{Distribution of bubble effective radii from \citet{2023ApJ...944L..24W} (black) and from \texttt{froth} applied to NGC~628 (grey). The dashed lines show power-law fits above $r_{\rm min}$, with the exponent obtained by MLE and $r_{\rm min}$ by minimising the KS distance, using the \texttt{powerlaw} package \citep{alstott2014powerlaw}. Uncertainties are the 16th--84th percentiles from 10000 bootstrap resamples. A likelihood-ratio test does not favour a power law over a log-normal for either distribution, so the slopes serve only to characterise the tails.}
    \label{fig:size_dist} 
\end{figure}

 We obtain the size distribution shown in Fig.~\ref{fig:size_dist} after excluding bubbles that intersect the image boundaries. The median effective radius is {\bf 24}~pc, with 16th and 84th percentiles of {\bf 14} and {\bf 52}~pc, comparable to the values of 27, 17 and 45~pc of \citet{2023ApJ...944L..24W}, although our distribution is broader. Unlike \citet{2023ApJ...944L..24W}, our identification does not use multi-band information, so the two samples are not selected in the same way. 
To characterise the tail of the distribution, {\bf $N(R) \propto R^{p}$, where $N(R)$ is the number of bubbles per logarithmic size interval, as in Fig.~\ref{fig:size_dist},} we determine the lower cut-off $r_{\rm min}$ by minimising the Kolmogorov--Smirnov (KS) distance and the exponent {\bf $\alpha$ of ${\rm d}N/{\rm d}R \propto R^{-\alpha}$} by maximum-likelihood estimation (MLE), using the \texttt{powerlaw} package \citep{alstott2014powerlaw}{\bf, so that $p = 1 - \alpha$}.
{\bf We obtain $p = -1.80^{+0.07}_{-0.09}$ with $r_{\rm min} = 38^{+5}_{-2}$~pc, where the uncertainties are the 16th--84th percentiles from $10\,000$ bootstrap resamples. Applying the same procedure to the full catalogue of \citet{2023ApJ...944L..24W} gives $p = -2.27 \pm 0.12$ with $r_{\rm min} = 32 \pm 2$~pc}. The shallower slope reflects the larger fraction of extended objects in our sample, which may partly reflect the recovery of overlapping bubbles as single detections (Fig.~\ref{fig:obs_example_jwst}). A likelihood-ratio test does not favour a power law over a log-normal for either distribution: {\bf the normalised log-likelihood ratio $\mathcal{R}$, which is negative when the log-normal fits better, is $-1.55$ for the catalogue of \citet{2023ApJ...944L..24W} and $-1.71$ for $p_{\rm 2D}$, with two-sided significances $P = 0.12$ and $0.09$ \citep{alstott2014powerlaw}}, so the slopes serve only to characterise the tails. A power law is, however, significantly preferred over an exponential for both {\bf ($P < 0.001$)}.

\section{Summary}
We present \texttt{froth}, a framework for bubble identification based on a physics-informed definition of feedback-driven bubbles, for use in both galaxy simulations and observations, provided that the structures are sufficiently resolved. Feedback-driven bubbles are defined as regions in which stellar feedback evacuates hot, rarefied gas with approximately uniform thermodynamic properties, while sweeping up surrounding material into dense shells with sharp density contrasts at their boundaries. This physical picture motivates a two-component approach: a graph neural network (GNN) identifies bubble interiors, whilst a density-gradient-based method extracts shells. Together, these components enable the simultaneous and consistent identification of both interiors and shells within a single framework.

For 3D simulations, \texttt{froth}-aerate employs a GNN to identify bubble interiors as regions of low gas density and high temperature. The model is trained on a high-resolution Galaxy zoom-in simulation. \texttt{froth}-knock then assigns morphologically distinct structures as individual bubbles and extracts their associated shells. {\bf We find that the \texttt{froth} framework generalises to complex ISM environments and can be applied across simulations of varying resolution with minimal parameter adjustment.} This enables quantitative measurements of bubble sizes, morphologies, and associated physical properties; a detailed analysis of these will be presented in Tan et al. (in prep.). The framework is flexible and, with modest modifications to the training strategy, can be extended to identify bubbles defined by alternative criteria, such as low density alone or preferentially hotter gas to target X-ray-bright structures. All models are made available in a public repository.

The framework extends naturally to 2D data through the \texttt{froth}-aerate model, which is trained on simulated gas surface-density maps to estimate the normalised surface-density deficit associated with bubbles. Bubble interiors are then identified by scanning pixels in order of decreasing deficit, extracting morphologically distinct structures at each step, and resolving overlaps by area and persistence. Applied directly to high-resolution galaxy observations, the framework delineates bubble interiors and their associated shells {\bf at the pixel level}, which {\bf has not been demonstrated with existing geometry-based or manual methods. Since the model is trained on simulated surface density and no ground truth is available for observational tracers, the identified structures should be regarded as bubble candidates. Nonetheless,} the framework enables systematic, reproducible, and scalable investigations of bubbles and their environmental dependence using imaging data.

\texttt{froth} operates on neighbour relations between resolution elements and is therefore potentially applicable across different discretisation schemes. The current implementation includes CPU-based construction of Voronoi tessellations for \textsc{Arepo} simulations, while also supporting externally generated tessellations when alternative constructions are preferred or already available. The same approach could be adapted to the native neighbourhood structures of other simulation methods, including grid-based AMR codes and SPH methods that use nearest neighbour or kernel-based estimates. Beyond feedback-driven bubbles, we speculate that the framework may also be extended to identify other underdense structures, such as cosmic voids and their bounding filaments.


\begin{acknowledgements}
{\bf We thank the anonymous referee for their careful reading of the manuscript and their insightful and constructive comments, which have helped us improve the clarity and quality of the paper.} The authors gratefully acknowledge the scientific support and HPC resources provided by the Erlangen National High Performance Computing Center (NHR@FAU) of the Friedrich-Alexander-Universität Erlangen-Nürnberg (FAU) under the NHR project a104bc. NHR funding is provided by federal and Bavarian state authorities. NHR@FAU hardware is partially funded by the German Research Foundation (DFG) – 440719683. S.T. is a fellow of the International Max Planck Research School for Astronomy and Cosmic Physics at the University of Heidelberg and gratefully acknowledges financial support from IMPRS-HD. N.B. acknowledges support from the ANR BRIDGES grant (ANR-23-CE31-0005). The team also acknowledges financial support from the ERC via Synergy Grant ``ECOGAL'' (project ID 855130) and from the German Excellence Strategy via the Heidelberg Cluster ``STRUCTURES'' (EXC 2181 - 390900948). In addition, we are grateful for funding from the German Ministry for Economy and Energy (BMWE) in project ``MAINN'' (funding ID 50OO2206), and from DFG and ANR for project ``STARCLUSTERS'' (funding ID KL 1358/22-1). Bubble-surface visualisations were produced using \texttt{PyVista} \citep{sullivan2019pyvista}. Several figures use colour palettes from the \texttt{palettable} package \citep{davis2022palettable}.

\end{acknowledgements}

\bibliographystyle{aa}
\bibliography{reference}

@ARTICLE{2015ApJ...802...99K,
       author = {{Kim}, Chang-Goo and {Ostriker}, Eve C.},
        title = "{Momentum Injection by Supernovae in the Interstellar Medium}",
      journal = {\apj},
         year = 2015,
        month = apr,
       volume = {802},
       number = {2},
          eid = {99},
        pages = {99},
          doi = {10.1088/0004-637X/802/2/99},
archivePrefix = {arXiv},
       eprint = {1410.1537},
 primaryClass = {astro-ph.GA},
       adsurl = {https://ui.adsabs.harvard.edu/abs/2015ApJ...802...99K}
}

@article{romano2025sissi,
  title={SISSI: Supernovae in a stratified, shearing interstellar medium-I. The geometry of supernova remnants},
  author={Romano, Leonard EC and Behrendt, Manuel and Burkert, Andreas},
  journal={\aap},
  volume={702},
  pages={A12},
  year={2025},
  publisher={EDP Sciences}
}

@article{zhang2020deepcr,
  title={deepcr: Cosmic ray rejection with deep learning},
  author={Zhang, Keming and Bloom, Joshua S},
  journal={\apj},
  volume={889},
  number={1},
  pages={24},
  year={2020},
  publisher={IOP Publishing}
}

@ARTICLE{2017ApJS..230...20A,
       author = {{Aniyan}, A.~K. and {Thorat}, K.},
        title = "{Classifying Radio Galaxies with the Convolutional Neural Network}",
      journal = {\apjs},
         year = 2017,
        month = jun,
       volume = {230},
       number = {2},
          eid = {20},
        pages = {20},
          doi = {10.3847/1538-4365/aa7333},
archivePrefix = {arXiv},
       eprint = {1705.03413},
 primaryClass = {astro-ph.IM},
       adsurl = {https://ui.adsabs.harvard.edu/abs/2017ApJS..230...20A}
}

@ARTICLE{2023MNRAS.519.4765M,
       author = {{Ma}, Xiaohua and {Li}, Xiangru and {Luo}, Ali and {Zhang}, Jinqu and {Li}, Hui},
        title = "{Galaxy image classification using hierarchical data learning with weighted sampling and label smoothing}",
      journal = {\mnras},
         year = 2023,
        month = mar,
       volume = {519},
       number = {3},
        pages = {4765-4779},
          doi = {10.1093/mnras/stac3770},
archivePrefix = {arXiv},
       eprint = {2212.10081},
 primaryClass = {astro-ph.IM},
       adsurl = {https://ui.adsabs.harvard.edu/abs/2023MNRAS.519.4765M}
}

@article{andreon2000wide,
  title={Wide field imaging -- I. Applications of neural networks to object detection and star/galaxy classification},
  author={Andreon, Stefano and Gargiulo, Giorgio and Longo, Giuseppe and Tagliaferri, Roberto and Capuano, Nicola},
  journal={\mnras},
  volume={319},
  number={3},
  pages={700--716},
  year={2000},
  publisher={Blackwell Science Ltd Oxford, UK}
}

@article{connor2018applying,
  title={Applying deep learning to fast radio burst classification},
  author={Connor, Liam and van Leeuwen, Joeri},
  journal={\aj},
  volume={156},
  number={6},
  pages={256},
  year={2018},
  publisher={IOP Publishing}
}

@article{moller2020supernnova,
  title={SuperNNova: an open-source framework for Bayesian, neural network-based supernova classification},
  author={M{\"o}ller, Anais and de Boissi{\`e}re, Thibault},
  journal={\mnras},
  volume={491},
  number={3},
  pages={4277--4293},
  year={2020},
  publisher={Oxford University Press}
}

@inproceedings{hamilton2017inductive,
  author    = {William L. Hamilton and Zhitao Ying and Jure Leskovec},
  title     = {Inductive Representation Learning on Large Graphs},
  booktitle = {Advances in Neural Information Processing Systems 30},
  pages     = {1024--1034},
  year      = {2017}
}

@inproceedings{brody2021attentive,
  author    = {Shaked Brody and Uri Alon and Eran Yahav},
  title     = {How Attentive are Graph Attention Networks?},
  booktitle = {International Conference on Learning Representations},
  year      = {2022},
  url       = {https://openreview.net/forum?id=F72ximsx7C1}
}

@ARTICLE{2019arXiv190302428F,
       author = {{Fey}, Matthias and {Lenssen}, Jan Eric},
        title = "{Fast Graph Representation Learning with PyTorch Geometric}",
      journal = {arXiv e-prints},
         year = 2019,
        month = mar,
          eid = {arXiv:1903.02428},
        pages = {arXiv:1903.02428},
          doi = {10.48550/arXiv.1903.02428},
archivePrefix = {arXiv},
       eprint = {1903.02428},
 primaryClass = {cs.LG},
       adsurl = {https://ui.adsabs.harvard.edu/abs/2019arXiv190302428F}
}

@inproceedings{gori2005new,
  title={A new model for learning in graph domains},
  author={Gori, Marco and Monfardini, Gabriele and Scarselli, Franco},
  booktitle={Proceedings of the 2005 IEEE International Joint Conference on Neural Networks},
  volume={2},
  pages={729--734},
  year={2005},
  organization={IEEE}
}

@article{scarselli2008graph,
  title={The graph neural network model},
  author={Scarselli, Franco and Gori, Marco and Tsoi, Ah Chung and Hagenbuchner, Markus and Monfardini, Gabriele},
  journal={IEEE Transactions on Neural Networks},
  volume={20},
  number={1},
  pages={61--80},
  year={2008},
  publisher={IEEE}
}

@article{taghribi2025more,
  title={More than a void? The detection and characterization of cavities in a simulated galaxy's interstellar medium},
  author={Taghribi, Abolfazl and Canducci, Marco and Mastropietro, Michele and De Rijcke, Sven and Peletier, Reynier Frans and Tino, Peter and Bunte, Kerstin},
  journal={Astronomy and Computing},
  volume={51},
  pages={100923},
  year={2025},
  publisher={Elsevier}
}

@article{collischon2021tracking,
  title={Tracking down the origin of superbubbles and supergiant shells in the Magellanic Clouds with Minkowski tensor analysis},
  author={Collischon, Caroline and Sasaki, Manami and Mecke, Klaus and Points, Sean D and Klatt, Michael A},
  journal={\aap},
  volume={653},
  pages={A16},
  year={2021},
  publisher={EDP Sciences}
}

@article{wallin2025new,
  title={A new superbubble finding algorithm: description and testing},
  author={Wallin, Brock and Wibking, Benjamin D and Voit, G Mark},
  journal={\mnras},
  volume={538},
  number={4},
  pages={2427--2444},
  year={2025},
  publisher={Oxford University Press}
}

@ARTICLE{2020ApJ...890...64X,
       author = {{Xu}, Duo and {Offner}, Stella S.~R. and {Gutermuth}, Robert and {Oort}, Colin Van},
        title = "{Application of Convolutional Neural Networks to Identify Stellar Feedback Bubbles in CO Emission}",
      journal = {\apj},
         year = 2020,
        month = feb,
       volume = {890},
       number = {1},
          eid = {64},
        pages = {64},
          doi = {10.3847/1538-4357/ab6607},
archivePrefix = {arXiv},
       eprint = {2001.04506},
 primaryClass = {astro-ph.GA},
       adsurl = {https://scixplorer.org/abs/2020ApJ...890...64X}
}

@article{fielding2018clustered,
  title={Clustered supernovae drive powerful galactic winds after superbubble breakout},
  author={Fielding, Drummond and Quataert, Eliot and Martizzi, Davide},
  journal={\mnras},
  volume={481},
  number={3},
  pages={3325--3347},
  year={2018},
  publisher={Oxford University Press}
}

@article{van2019casi,
  title={Casi: A convolutional neural network approach for shell identification},
  author={Van Oort, Colin M and Xu, Duo and Offner, Stella SR and Gutermuth, Robert A},
  journal={\apj},
  volume={880},
  number={2},
  pages={83},
  year={2019},
  publisher={IOP Publishing}
}

@article{li2024evolution,
  title={Evolution and distribution of superbubbles in simulated Milky Way-like galaxies},
  author={Li, Chengzhe and Li, Hui and Cui, Wei and Marinacci, Federico and Sales, Laura V and Vogelsberger, Mark and Torrey, Paul},
  journal={\mnras},
  volume={529},
  number={4},
  pages={4073--4086},
  year={2024},
  publisher={Oxford University Press}
}

@article{goller2025introducing,
  title={Introducing the Rhea simulations of Milky Way-like galaxies-I. Effect of gravitational potential on morphology and star formation},
  author={G{\"o}ller, Junia and Girichidis, Philipp and Brucy, No{\'e} and Hunter, Glen and Kjellgren, Karin and Tress, Robin and Klessen, Ralf S and Glover, Simon CO and Hennebelle, Patrick and Molinari, Sergio and others},
  journal={\aap},
  volume={704},
  pages={A331},
  year={2025},
  publisher={EDP Sciences}
}

@inproceedings{morris2019weisfeiler,
  title={Weisfeiler and leman go neural: Higher-order graph neural networks},
  author={Morris, Christopher and Ritzert, Martin and Fey, Matthias and Hamilton, William L and Lenssen, Jan Eric and Rattan, Gaurav and Grohe, Martin},
  booktitle={Proceedings of the AAAI conference on artificial intelligence},
  year={2019},
  volume={33},
  pages={4602--4609}
}

@article{weaver1977interstellar,
  title={Interstellar bubbles. II-Structure and evolution},
  author={Weaver, Robert and McCray, Richard and Castor, John and Shapiro, Paul and Moore, Robert},
  journal={\apj},
  volume={218},
  pages={377--395},
  year={1977}
}

@ARTICLE{Williams2024,
       author = {{Williams}, Thomas G. and {Lee}, Janice C. and {Larson}, Kirsten L. and {Leroy}, Adam K. and {Sandstrom}, Karin and {Schinnerer}, Eva and {Thilker}, David A. and {Belfiore}, Francesco and {Egorov}, Oleg V. and {Rosolowsky}, Erik and {Sutter}, Jessica and {DePasquale}, Joseph and {Pagan}, Alyssa and {Berger}, Travis A. and {Anand}, Gagandeep S. and {Barnes}, Ashley T. and {Bigiel}, Frank and {Boquien}, M{\'e}d{\'e}ric and {Cao}, Yixian and {Chastenet}, J{\'e}r{\'e}my and {Chevance}, M{\'e}lanie and {Chown}, Ryan and {Dale}, Daniel A. and {Deger}, Sinan and {Eibensteiner}, Cosima and {Emsellem}, Eric and {Faesi}, Christopher M. and {Glover}, Simon C.~O. and {Grasha}, Kathryn and {Hannon}, Stephen and {Hassani}, Hamid and {Henshaw}, Jonathan D. and {Jim{\'e}nez-Donaire}, Mar{\'\i}a J. and {Kim}, Jaeyeon and {Klessen}, Ralf S. and {Koch}, Eric W. and {Li}, Jing and {Liu}, Daizhong and {Meidt}, Sharon E. and {M{\'e}ndez-Delgado}, J. Eduardo and {Murphy}, Eric J. and {Neumann}, Justus and {Neumann}, Lukas and {Neumayer}, Nadine and {Oakes}, Elias K. and {Pathak}, Debosmita and {Pety}, J{\'e}r{\^o}me and {Pinna}, Francesca and {Querejeta}, Miguel and {Ramambason}, Lise and {Romanelli}, Andrea and {Sormani}, Mattia C. and {Stuber}, Sophia K. and {Sun}, Jiayi and {Teng}, Yu-Hsuan and {Usero}, Antonio and {Watkins}, Elizabeth J. and {Weinbeck}, Tony D.},
        title = "{PHANGS-JWST: Data-processing Pipeline and First Full Public Data Release}",
      journal = {\apjs},
         year = 2024,
        month = jul,
       volume = {273},
       number = {1},
          eid = {13},
        pages = {13},
          doi = {10.3847/1538-4365/ad4be5},
archivePrefix = {arXiv},
       eprint = {2401.15142},
 primaryClass = {astro-ph.GA},
       adsurl = {https://ui.adsabs.harvard.edu/abs/2024ApJS..273...13W}
}

@article{adams1994seeded,
  title={Seeded region growing},
  author={Adams, Rolf and Bischof, Leanne},
  journal={IEEE Transactions on Pattern Analysis and Machine Intelligence},
  volume={16},
  number={6},
  pages={641--647},
  year={1994},
  publisher={IEEE}
}

@article{pillsworth2024necessary,
  title={Necessary conditions for the formation of filaments and star clusters in the cold neutral medium},
  author={Pillsworth, Rachel and Pudritz, Ralph E},
  journal={\mnras},
  volume={528},
  number={1},
  pages={209--233},
  year={2024},
  publisher={Oxford University Press}
}

@article{pakmor2016improving,
  title={Improving the convergence properties of the moving-mesh code AREPO},
  author={Pakmor, R{\"u}diger and Springel, Volker and Bauer, Andreas and Mocz, Philip and Munoz, Diego J and Ohlmann, Sebastian T and Schaal, Kevin and Zhu, Chenchong},
  journal={\mnras},
  volume={455},
  number={1},
  pages={1134--1143},
  year={2016},
  publisher={Oxford University Press}
}

@article{pedregosa2011scikit,
  title={Scikit-learn: Machine learning in Python},
  author={Pedregosa, Fabian and Varoquaux, Ga{\"e}l and Gramfort, Alexandre and Michel, Vincent and Thirion, Bertrand and Grisel, Olivier and Blondel, Mathieu and Prettenhofer, Peter and Weiss, Ron and Dubourg, Vincent and others},
  journal={Journal of machine Learning research},
  volume={12},
  pages={2825--2830},
  year={2011},
  publisher={JMLR. org}
}

@ARTICLE{2017ApJ...846..133K,
       author = {{Kim}, Chang-Goo and {Ostriker}, Eve C.},
        title = "{Three-phase Interstellar Medium in Galaxies Resolving Evolution with Star Formation and Supernova Feedback (TIGRESS): Algorithms, Fiducial Model, and Convergence}",
      journal = {\apj},
         year = 2017,
        month = sep,
       volume = {846},
       number = {2},
          eid = {133},
        pages = {133},
          doi = {10.3847/1538-4357/aa8599},
archivePrefix = {arXiv},
       eprint = {1612.03918},
 primaryClass = {astro-ph.GA},
       adsurl = {https://ui.adsabs.harvard.edu/abs/2017ApJ...846..133K}
}

@article{tielens2008interstellar,
  title={Interstellar polycyclic aromatic hydrocarbon molecules},
  author={Tielens, Alexander GGM},
  journal={\araa},
  volume={46},
  number={1},
  pages={289--337},
  year={2008},
  publisher={Annual Reviews}
}

@article{cherchneff1992polycyclic,
  title={Polycyclic aromatic hydrocarbon formation in carbon-rich stellar envelopes},
  author={Cherchneff, Isabelle and Barker, John R and Tielens, Alexander GGM},
  journal={\apj},
  volume={401},
  pages={269--287},
  year={1992}
}

@article{mcguire2021detection,
  title={Detection of two interstellar polycyclic aromatic hydrocarbons via spectral matched filtering},
  author={McGuire, Brett A and Loomis, Ryan A and Burkhardt, Andrew M and Lee, Kin Long Kelvin and Shingledecker, Christopher N and Charnley, Steven B and Cooke, Ilsa R and Cordiner, Martin A and Herbst, Eric and Kalenskii, Sergei and others},
  journal={Science},
  volume={371},
  number={6535},
  pages={1265--1269},
  year={2021},
  publisher={American Association for the Advancement of Science}
}

@article{narayanan2023framework,
  title={A Framework for Modeling Polycyclic Aromatic Hydrocarbon Emission in Galaxy Evolution Simulations},
  author={Narayanan, Desika and Smith, J-DT and Hensley, Brandon S and Li, Qi and Hu, Chia-Yu and Sandstrom, Karin and Torrey, Paul and Vogelsberger, Mark and Marinacci, Federico and Sales, Laura V},
  journal={\apj},
  volume={951},
  number={2},
  pages={100},
  year={2023},
  publisher={The American Astronomical Society}
}

@article{draine2021excitation,
  title={Excitation of polycyclic aromatic hydrocarbon emission: dependence on size distribution, ionization, and starlight spectrum and intensity},
  author={Draine, BT and Li, Aigen and Hensley, Brandon S and Hunt, Leslie Kipp and Sandstrom, K and Smith, J-DT},
  journal={\apj},
  volume={917},
  number={1},
  pages={3},
  year={2021},
  publisher={The American Astronomical Society}
}

@article{hunt2010spitzer,
  title={The Spitzer view of low-metallicity star formation. III. Fine-structure lines, aromatic features, and molecules},
  author={Hunt, Leslie K and Thuan, Trinh X and Izotov, Yuri I and Sauvage, Marc},
  journal={\apj},
  volume={712},
  number={1},
  pages={164--187},
  year={2010},
  publisher={The American Astronomical Society}
}

@article{nozawa2015evolution,
  title={Evolution of grain size distribution in high-redshift dusty quasars: integrating large amounts of dust and unusual extinction curves},
  author={Nozawa, Takaya and Asano, Ryosuke S and Hirashita, Hiroyuki and Takeuchi, Tsutomu T},
  journal={\mnras},
  volume={447},
  number={1},
  pages={L16--L20},
  year={2015},
  publisher={Oxford University Press}
}

@article{tenorio1988large,
  title={Large-scale expanding superstructures in galaxies},
  author={Tenorio-Tagle, Guillermo and Bodenheimer, Peter},
  journal={\araa},
  volume={26},
  pages={145--197},
  year={1988}
}

@article{de2001three,
  title={Three-dimensional evolution of worms and chimneys in the Galactic disc},
  author={De Avillez, Miguel A and Berry, David L},
  journal={\mnras},
  volume={328},
  number={3},
  pages={708--718},
  year={2001},
  publisher={Blackwell Science Ltd Oxford, UK}
}

@article{mac1988superbubbles,
  title={Superbubbles in disk galaxies},
  author={Mac Low, Mordecai-Mark and McCray, Richard},
  journal={\apj},
  volume={324},
  pages={776--785},
  year={1988}
}

@article{sakamoto2006molecular,
  title={Molecular superbubbles in the starburst galaxy NGC 253},
  author={Sakamoto, Kazushi and Ho, Paul TP and Iono, Daisuke and Keto, Eric R and Mao, Rui-Qing and Matsushita, Satoki and Peck, Alison B and Wiedner, Martina C and Wilner, David J and Zhao, Jun-Hui},
  journal={\apj},
  volume={636},
  number={2},
  pages={685--697},
  year={2006}
}

@article{camps2017physical,
  title={Physical properties of superbubbles in the Antennae galaxies},
  author={Camps-Fari{\~n}a, Artemi and Zaragoza-Cardiel, Javier and Beckman, John E and Font, Joan and Vel{\'a}zquez, Pablo F and Rodr{\'\i}guez-Gonz{\'a}lez, Ary and Rosado, Margarita},
  journal={\mnras},
  volume={468},
  number={4},
  pages={4134--4142},
  year={2017},
  publisher={Oxford University Press}
}

@article{tsai2009molecular,
  title={Molecular superbubbles and outflows from the starburst galaxy NGC 2146},
  author={Tsai, An-Li and Matsushita, Satoki and Nakanishi, Kouichiro and Kohno, Kotaro and Kawabe, Ryohei and Inui, Tatsuya and Matsumoto, Hironori and Tsuru, Takeshi G and Peck, Alison B and Tarchi, Andrea},
  journal={\pasj},
  volume={61},
  number={2},
  pages={237--250},
  year={2009},
  publisher={Astronomical Society of Japan}
}

@article{federrath2015inefficient,
  title={Inefficient star formation through turbulence, magnetic fields and feedback},
  author={Federrath, Christoph},
  journal={\mnras},
  volume={450},
  number={4},
  pages={4035--4042},
  year={2015},
  publisher={Oxford University Press}
}

@article{hayward2016stellar,
  author  = {Hayward, Christopher C. and Hopkins, Philip F.},
  title   = {How stellar feedback simultaneously regulates star formation and drives outflows},
  journal = {\mnras},
  volume  = {465},
  number  = {2},
  pages   = {1682--1698},
  year    = {2017},
  doi     = {10.1093/mnras/stw2888}
}

@article{fielding2017impact,
  title={The impact of star formation feedback on the circumgalactic medium},
  author={Fielding, Drummond and Quataert, Eliot and McCourt, Michael and Thompson, Todd A},
  journal={\mnras},
  volume={466},
  number={4},
  pages={3810--3826},
  year={2017},
  publisher={Oxford University Press}
}

@article{bazzi2026phangs,
  title={PHANGS-JWST: The largest extragalactic molecular cloud catalog traced by polycyclic aromatic hydrocarbon emission},
  author={Bazzi, Z and Colombo, D and Bigiel, F and Leroy, AK and Rosolowsky, E and Sandstrom, K and Duarte-Cabral, A and Vieira, H Faustino and Kobayashi, MIN and He, H and others},
  journal={\aap},
  volume={706},
  pages={A40},
  year={2026},
  publisher={EDP Sciences}
}

@article{girichidis2016silcc,
  title={The SILCC (SImulating the LifeCycle of molecular Clouds) project--II. Dynamical evolution of the supernova-driven ISM and the launching of outflows},
  author={Girichidis, Philipp and Walch, Stefanie and Naab, Thorsten and Gatto, Andrea and W{\"u}nsch, Richard and Glover, Simon CO and Klessen, Ralf S and Clark, Paul C and Peters, Thomas and Derigs, Dominik and others},
  journal={\mnras},
  volume={456},
  number={4},
  pages={3432--3455},
  year={2016},
  publisher={Oxford University Press}
}

@ARTICLE{2026ApJ..1004...47C,
       author = {{Chen}, Jing-Wen and {Hill}, Alex S. and {Ordog}, Anna and {Booth}, Rebecca A. and {Shehata}, Mohamed S.},
        title = "{Segmenting Superbubbles in a Simulated Multiphase Interstellar Medium Using Computer Vision}",
      journal = {\apj},
         year = 2026,
        month = jun,
       volume = {1004},
       number = {1},
          eid = {47},
        pages = {47},
          doi = {10.3847/1538-4357/ae5a26},
archivePrefix = {arXiv},
       eprint = {2603.27741},
 primaryClass = {astro-ph.GA},
       adsurl = {https://scixplorer.org/abs/2026ApJ..1004...47C}
}

@ARTICLE{1987ApJ...317..190M,
       author = {{McCray}, Richard and {Kafatos}, Minas},
        title = "{Supershells and Propagating Star Formation}",
      journal = {\apj},
         year = 1987,
        month = jun,
       volume = {317},
        pages = {190},
          doi = {10.1086/165267},
       adsurl = {https://ui.adsabs.harvard.edu/abs/1987ApJ...317..190M}
}

@ARTICLE{1980ApJ...238L..27B,
       author = {{Bruhweiler}, F.~C. and {Gull}, T.~R. and {Kafatos}, M. and {Sofia}, S.},
        title = "{Stellar winds, supernovae, and the origin of the H I supershells}",
      journal = {\apjl},
         year = 1980,
        month = may,
       volume = {238},
        pages = {L27-L30},
          doi = {10.1086/183250},
       adsurl = {https://ui.adsabs.harvard.edu/abs/1980ApJ...238L..27B}
}

@article{mccray1979violent,
  title={The violent interstellar medium},
  author={McCray, Richard and Snow Jr, Theodore P},
  journal={\araa},
  volume={17},
  pages={213--240},
  year={1979}
}

@ARTICLE{2016SAAS...43...85K,
       author = {{Klessen}, Ralf S. and {Glover}, Simon C.~O.},
        title = "{Physical Processes in the Interstellar Medium}",
      journal = {Saas-Fee Advanced Course},
         year = 2016,
        month = jan,
       volume = {43},
        pages = {85},
          doi = {10.1007/978-3-662-47890-5_2},
archivePrefix = {arXiv},
       eprint = {1412.5182},
 primaryClass = {astro-ph.GA},
       adsurl = {https://ui.adsabs.harvard.edu/abs/2016SAAS...43...85K}
}

@article{chu1990x,
  title={X-rays from superbubbles in the Large Magellanic Cloud},
  author={Chu, You-Hua and Mac Low, Mordecai-Mark},
  journal={\apj},
  volume={365},
  pages={510--521},
  year={1990}
}

@ARTICLE{1991ApJ...373..497W,
       author = {{Wang}, Q. and {Helfand}, D.~J.},
        title = "{The Detection of X-Ray Emission from the OB Associations of the Large Magellanic Cloud}",
      journal = {\apj},
         year = 1991,
        month = jun,
       volume = {373},
        pages = {497},
          doi = {10.1086/170069},
       adsurl = {https://ui.adsabs.harvard.edu/abs/1991ApJ...373..497W}
}

@article{townsley2006chandra,
  title={A Chandra ACIS study of 30 Doradus. I. Superbubbles and supernova remnants},
  author={Townsley, Leisa K and Broos, Patrick S and Feigelson, Eric D and Brandl, Bernhard R and Chu, You-Hua and Garmire, Gordon P and Pavlov, George G},
  journal={\aj},
  volume={131},
  number={4},
  pages={2140--2163},
  year={2006}
}

@ARTICLE{1988RvMP...60....1O,
       author = {{Ostriker}, Jeremiah P. and {McKee}, Christopher F.},
        title = "{Astrophysical blastwaves}",
      journal = {Reviews of Modern Physics},
         year = 1988,
        month = jan,
       volume = {60},
       number = {1},
        pages = {1-68},
          doi = {10.1103/RevModPhys.60.1},
       adsurl = {https://ui.adsabs.harvard.edu/abs/1988RvMP...60....1O}
}

@article{RevModPhys.67.661,
  title = {Shock-wave propagation in the nonuniform interstellar medium},
  author = {Bisnovatyi-Kogan, G. S. and Silich, S. A.},
  journal = {Reviews of Modern Physics},
  volume = {67},
  issue = {3},
  pages = {661--712},
  numpages = {0},
  year = {1995},
  month = {Jul},
  publisher = {American Physical Society},
  doi = {10.1103/RevModPhys.67.661},
  url = {https://link.aps.org/doi/10.1103/RevModPhys.67.661}
}

@ARTICLE{2023MNRAS.523.5995M,
       author = {{Maconi}, E. and {Soler}, J.~D. and {Reissl}, S. and {Girichidis}, P. and {Klessen}, R.~S. and {Hennebelle}, P. and {Molinari}, S. and {Testi}, L. and {Smith}, R.~J. and {Sormani}, M.~C. and {Teh}, J.~W. and {Traficante}, A.},
        title = "{Modelling Local Bubble analogs: synthetic dust polarization maps}",
      journal = {\mnras},
         year = 2023,
        month = aug,
       volume = {523},
       number = {4},
        pages = {5995-6010},
          doi = {10.1093/mnras/stad1854},
archivePrefix = {arXiv},
       eprint = {2212.06598},
 primaryClass = {astro-ph.GA},
       adsurl = {https://ui.adsabs.harvard.edu/abs/2023MNRAS.523.5995M}
}

@ARTICLE{2025A&A...698A..84M,
       author = {{Maconi}, E. and {Reissl}, S. and {Soler}, J.~D. and {Girichidis}, P. and {Klessen}, R.~S. and {Bracco}, A. and {Hutschenreuter}, S.},
        title = "{Modeling Local Bubble analogs: II. Synthetic Faraday rotation maps}",
      journal = {\aap},
         year = 2025,
        month = jun,
       volume = {698},
          eid = {A84},
        pages = {A84},
          doi = {10.1051/0004-6361/202451477},
archivePrefix = {arXiv},
       eprint = {2504.09701},
 primaryClass = {astro-ph.GA},
       adsurl = {https://ui.adsabs.harvard.edu/abs/2025A&A...698A..84M}
}

@ARTICLE{2026OJAp....959505G,
       author = {{Girichidis}, Philipp and {Rea}, Erika and {Klessen}, Ralf S. and {Yeung}, Michael C.~H. and {Maconi}, Efrem and {Sasaki}, Manami and {Freyberg}, Michael and {Soler}, Juan},
        title = "{Shaping the diffuse X-ray sky: Structure, Variability and Visibility}",
      journal = {The Open Journal of Astrophysics},
         year = 2026,
        month = mar,
       volume = {9},
        pages = {59505},
          doi = {10.33232/001c.159505},
archivePrefix = {arXiv},
       eprint = {2603.22392},
 primaryClass = {astro-ph.HE},
       adsurl = {https://ui.adsabs.harvard.edu/abs/2026OJAp....959505G}
}

@ARTICLE{2025A&A...700A.124K,
       author = {{Kjellgren}, Karin and {Girichidis}, Philipp and {G{\"o}ller}, Junia and {Brucy}, No{\'e} and {Klessen}, Ralf S. and {Tress}, Robin G. and {Soler}, Juan D. and {Pfrommer}, Christoph and {Werhahn}, Maria and {Glover}, Simon C.~O. and {Smith}, Rowan and {Testi}, Leonardo and {Molinari}, Sergio},
        title = "{The dynamical impact of cosmic rays in the Rhea magnetohydrodynamic simulations}",
      journal = {\aap},
         year = 2025,
        month = aug,
       volume = {700},
          eid = {A124},
        pages = {A124},
          doi = {10.1051/0004-6361/202553754},
archivePrefix = {arXiv},
       eprint = {2502.02635},
 primaryClass = {astro-ph.GA},
       adsurl = {https://ui.adsabs.harvard.edu/abs/2025A&A...700A.124K}
}

@ARTICLE{2017MNRAS.470.4453R,
       author = {{Rahner}, Daniel and {Pellegrini}, Eric W. and {Glover}, Simon C.~O. and {Klessen}, Ralf S.},
        title = "{Winds and radiation in unison: a new semi-analytic feedback model for cloud dissolution}",
      journal = {\mnras},
         year = 2017,
        month = oct,
       volume = {470},
       number = {4},
        pages = {4453-4472},
          doi = {10.1093/mnras/stx1532},
archivePrefix = {arXiv},
       eprint = {1704.04240},
 primaryClass = {astro-ph.GA},
       adsurl = {https://ui.adsabs.harvard.edu/abs/2017MNRAS.470.4453R}
}

@ARTICLE{2019MNRAS.483.2547R,
       author = {{Rahner}, Daniel and {Pellegrini}, Eric W. and {Glover}, Simon C.~O. and {Klessen}, Ralf S.},
        title = "{WARPFIELD 2.0: feedback-regulated minimum star formation efficiencies of giant molecular clouds}",
      journal = {\mnras},
         year = 2019,
        month = feb,
       volume = {483},
       number = {2},
        pages = {2547-2560},
          doi = {10.1093/mnras/sty3295},
archivePrefix = {arXiv},
       eprint = {1810.10526},
 primaryClass = {astro-ph.GA},
       adsurl = {https://ui.adsabs.harvard.edu/abs/2019MNRAS.483.2547R}
}

@ARTICLE{2015MNRAS.446.3992S,
       author = {{Schaal}, Kevin and {Springel}, Volker},
        title = "{Shock finding on a moving mesh - I. Shock statistics in non-radiative cosmological simulations}",
      journal = {\mnras},
         year = 2015,
        month = feb,
       volume = {446},
       number = {4},
        pages = {3992-4007},
          doi = {10.1093/mnras/stu2386},
archivePrefix = {arXiv},
       eprint = {1407.4117},
 primaryClass = {astro-ph.CO},
       adsurl = {https://ui.adsabs.harvard.edu/abs/2015MNRAS.446.3992S}
}

@article{comanici2025gemini,
  title={Gemini 2.5: Pushing the frontier with advanced reasoning, multimodality, long context, and next generation agentic capabilities},
  author={Comanici, Gheorghe and Bieber, Eric and Schaekermann, Mike and Pasupat, Ice and Sachdeva, Noveen and Dhillon, Inderjit and Blistein, Marcel and Ram, Ori and Zhang, Dan and Rosen, Evan and others},
  journal={arXiv preprint arXiv:2507.06261},
  year={2025}
}

@ARTICLE{2019ApJ...872...47M,
       author = {{Melso}, Nicole and {Bryan}, Greg L. and {Li}, Miao},
        title = "{Simulating Gas Inflow at the Disk-Halo Interface}",
      journal = {\apj},
         year = 2019,
        month = feb,
       volume = {872},
       number = {1},
          eid = {47},
        pages = {47},
          doi = {10.3847/1538-4357/aafaf5},
archivePrefix = {arXiv},
       eprint = {1901.05470},
 primaryClass = {astro-ph.GA},
       adsurl = {https://ui.adsabs.harvard.edu/abs/2019ApJ...872...47M}
}

@ARTICLE{2012ARA&A..50..491P,
       author = {{Putman}, M.~E. and {Peek}, J.~E.~G. and {Joung}, M.~R.},
        title = "{Gaseous Galaxy Halos}",
      journal = {\araa},
         year = 2012,
        month = sep,
       volume = {50},
        pages = {491-529},
          doi = {10.1146/annurev-astro-081811-125612},
archivePrefix = {arXiv},
       eprint = {1207.4837},
 primaryClass = {astro-ph.GA},
       adsurl = {https://ui.adsabs.harvard.edu/abs/2012ARA&A..50..491P}
}

@ARTICLE{2026MNRAS.548ag539H,
       author = {{Hidalgo-Pineda}, Fernando and {Gronke}, Max and {Grete}, Philipp},
        title = "{The launching of galactic winds from a multiphase ISM}",
      journal = {\mnras},
         year = 2026,
        month = may,
       volume = {548},
       number = {1},
          eid = {stag539},
        pages = {stag539},
          doi = {10.1093/mnras/stag539},
archivePrefix = {arXiv},
       eprint = {2510.14829},
 primaryClass = {astro-ph.GA},
       adsurl = {https://ui.adsabs.harvard.edu/abs/2026MNRAS.548ag539H}
}

@ARTICLE{2024ARA&A..62..529T,
       author = {{Thompson}, Todd A. and {Heckman}, Timothy M.},
        title = "{Theory and Observation of Winds from Star-Forming Galaxies}",
      journal = {\araa},
         year = 2024,
        month = sep,
       volume = {62},
       number = {1},
        pages = {529-591},
          doi = {10.1146/annurev-astro-041224-011924},
archivePrefix = {arXiv},
       eprint = {2406.08561},
 primaryClass = {astro-ph.GA},
       adsurl = {https://ui.adsabs.harvard.edu/abs/2024ARA&A..62..529T}
}

@ARTICLE{2015MNRAS.450...53H,
       author = {{Hopkins}, Philip F.},
        title = "{A new class of accurate, mesh-free hydrodynamic simulation methods}",
      journal = {\mnras},
         year = 2015,
        month = jun,
       volume = {450},
       number = {1},
        pages = {53-110},
          doi = {10.1093/mnras/stv195},
archivePrefix = {arXiv},
       eprint = {1409.7395},
 primaryClass = {astro-ph.CO},
       adsurl = {https://ui.adsabs.harvard.edu/abs/2015MNRAS.450...53H}
}

@ARTICLE{2010MNRAS.401..791S,
       author = {{Springel}, Volker},
        title = "{E pur si muove: Galilean-invariant cosmological hydrodynamical simulations on a moving mesh}",
      journal = {\mnras},
         year = 2010,
        month = jan,
       volume = {401},
       number = {2},
        pages = {791-851},
          doi = {10.1111/j.1365-2966.2009.15715.x},
archivePrefix = {arXiv},
       eprint = {0901.4107},
 primaryClass = {astro-ph.CO},
       adsurl = {https://ui.adsabs.harvard.edu/abs/2010MNRAS.401..791S}
}

@ARTICLE{2000ApJS..131..273F,
       author = {{Fryxell}, B. and {Olson}, K. and {Ricker}, P. and {Timmes}, F.~X. and {Zingale}, M. and {Lamb}, D.~Q. and {MacNeice}, P. and {Rosner}, R. and {Truran}, J.~W. and {Tufo}, H.},
        title = "{FLASH: An Adaptive Mesh Hydrodynamics Code for Modeling Astrophysical Thermonuclear Flashes}",
      journal = {\apjs},
         year = 2000,
        month = nov,
       volume = {131},
       number = {1},
        pages = {273-334},
          doi = {10.1086/317361},
       adsurl = {https://ui.adsabs.harvard.edu/abs/2000ApJS..131..273F}
}

@ARTICLE{2023ApJ...944L..24W,
       author = {{Watkins}, Elizabeth J. and {Barnes}, Ashley T. and {Henny}, Kiana and {Kim}, Hwihyun and {Kreckel}, Kathryn and {Meidt}, Sharon E. and {Klessen}, Ralf S. and {Glover}, Simon C.~O. and {Williams}, Thomas G. and {Keller}, Benjamin W. and {Leroy}, Adam K. and {Rosolowsky}, Erik and {Lee}, Janice C. and {Anand}, Gagandeep S. and {Belfiore}, Francesco and {Bigiel}, Frank and {Blanc}, Guillermo A. and {Boquien}, M{\'e}d{\'e}ric and {Cao}, Yixian and {Chandar}, Rupali and {Chen}, Ness Mayker and {Chevance}, M{\'e}lanie and {Congiu}, Enrico and {Dale}, Daniel A. and {Deger}, Sinan and {Egorov}, Oleg V. and {Emsellem}, Eric and {Faesi}, Christopher M. and {Grasha}, Kathryn and {Groves}, Brent and {Hassani}, Hamid and {Henshaw}, Jonathan D. and {Herrera}, Cinthya and {Hughes}, Annie and {Jeffreson}, Sarah and {Jim{\'e}nez-Donaire}, Mar{\'\i}a J. and {Koch}, Eric W. and {Kruijssen}, J.~M. Diederik and {Larson}, Kirsten L. and {Liu}, Daizhong and {Lopez}, Laura A. and {Pessa}, Ismael and {Pety}, J{\'e}r{\^o}me and {Querejeta}, Miguel and {Saito}, Toshiki and {Sandstrom}, Karin and {Scheuermann}, Fabian and {Schinnerer}, Eva and {Sormani}, Mattia C. and {Stuber}, Sophia K. and {Thilker}, David A. and {Usero}, Antonio and {Whitmore}, Bradley C.},
        title = "{PHANGS-JWST First Results: A Statistical View on Bubble Evolution in NGC 628}",
      journal = {\apjl},
         year = 2023,
        month = feb,
       volume = {944},
       number = {2},
          eid = {L24},
        pages = {L24},
          doi = {10.3847/2041-8213/aca6e4},
archivePrefix = {arXiv},
       eprint = {2212.00811},
 primaryClass = {astro-ph.GA},
       adsurl = {https://ui.adsabs.harvard.edu/abs/2023ApJ...944L..24W}
}

@ARTICLE{2011AJ....141...23B,
       author = {{Bagetakos}, I. and {Brinks}, E. and {Walter}, F. and {de Blok}, W.~J.~G. and {Usero}, A. and {Leroy}, A.~K. and {Rich}, J.~W. and {Kennicutt}, Jr., R.~C.},
        title = "{The Fine-scale Structure of the Neutral Interstellar Medium in Nearby Galaxies}",
      journal = {\aj},
         year = 2011,
        month = jan,
       volume = {141},
       number = {1},
          eid = {23},
        pages = {23},
          doi = {10.1088/0004-6256/141/1/23},
archivePrefix = {arXiv},
       eprint = {1008.1845},
 primaryClass = {astro-ph.CO},
       adsurl = {https://ui.adsabs.harvard.edu/abs/2011AJ....141...23B}
}

@ARTICLE{2008AJ....136.2563W,
       author = {{Walter}, Fabian and {Brinks}, Elias and {de Blok}, W.~J.~G. and {Bigiel}, Frank and {Kennicutt}, Jr., Robert C. and {Thornley}, Michele D. and {Leroy}, Adam},
        title = "{THINGS: The H I Nearby Galaxy Survey}",
      journal = {\aj},
         year = 2008,
        month = dec,
       volume = {136},
       number = {6},
        pages = {2563-2647},
          doi = {10.1088/0004-6256/136/6/2563},
archivePrefix = {arXiv},
       eprint = {0810.2125},
 primaryClass = {astro-ph},
       adsurl = {https://ui.adsabs.harvard.edu/abs/2008AJ....136.2563W}
}

@article{alstott2014powerlaw,
  title={powerlaw: a Python package for analysis of heavy-tailed distributions},
  author={Alstott, Jeff and Bullmore, Ed and Plenz, Dietmar},
  journal={PLoS ONE},
  volume={9},
  number={1},
  pages={e85777},
  year={2014},
  publisher={Public Library of Science San Francisco, USA}
}

@Article{2023ApJ...944L..17L,
  author        = {{Lee}, Janice C. and {Sandstrom}, Karin M. and {Leroy}, Adam K. and {Thilker}, David A. and {Schinnerer}, Eva and {Rosolowsky}, Erik and {Larson}, Kirsten L. and {Egorov}, Oleg V. and {Williams}, Thomas G. and {Schmidt}, Judy and {Emsellem}, Eric and {Anand}, Gagandeep S. and {Barnes}, Ashley T. and {Belfiore}, Francesco and {Be{\v{s}}li{\'c}}, Ivana and {Bigiel}, Frank and {Blanc}, Guillermo A. and {Bolatto}, Alberto D. and {Boquien}, M{\'e}d{\'e}ric and {den Brok}, Jakob and {Cao}, Yixian and {Chandar}, Rupali and {Chastenet}, J{\'e}r{\'e}my and {Chevance}, M{\'e}lanie and {Chiang}, I-Da and {Congiu}, Enrico and {Dale}, Daniel A. and {Deger}, Sinan and {Eibensteiner}, Cosima and {Faesi}, Christopher M. and {Glover}, Simon C.~O. and {Grasha}, Kathryn and {Groves}, Brent and {Hassani}, Hamid and {Henny}, Kiana F. and {Henshaw}, Jonathan D. and {Hoyer}, Nils and {Hughes}, Annie and {Jeffreson}, Sarah and {Jim{\'e}nez-Donaire}, Mar{\'\i}a J. and {Kim}, Jaeyeon and {Kim}, Hwihyun and {Klessen}, Ralf S. and {Koch}, Eric W. and {Kreckel}, Kathryn and {Kruijssen}, J.~M. Diederik and {Li}, Jing and {Liu}, Daizhong and {Lopez}, Laura A. and {Maschmann}, Daniel and {Chen}, Ness Mayker and {Meidt}, Sharon E. and {Murphy}, Eric J. and {Neumann}, Justus and {Neumayer}, Nadine and {Pan}, Hsi-An and {Pessa}, Ismael and {Pety}, J{\'e}r{\^o}me and {Querejeta}, Miguel and {Pinna}, Francesca and {Rodr{\'\i}guez}, M. Jimena and {Saito}, Toshiki and {S{\'a}nchez-Bl{\'a}zquez}, Patricia and {Santoro}, Francesco and {Sardone}, Amy and {Smith}, Rowan J. and {Sormani}, Mattia C. and {Scheuermann}, Fabian and {Stuber}, Sophia K. and {Sutter}, Jessica and {Sun}, Jiayi and {Teng}, Yu-Hsuan and {Tre{\ss}}, Robin G. and {Usero}, Antonio and {Watkins}, Elizabeth J. and {Whitmore}, Bradley C. and {Razza}, Alessandro},
  title         = {The PHANGS--JWST Treasury Survey: Star Formation, Feedback, and Dust Physics at High Angular Resolution in Nearby GalaxieS},
  doi           = {10.3847/2041-8213/acaaae},
  eid           = {L17},
  eprint        = {2212.02667},
  number        = {2},
  pages         = {L17},
  volume        = {944},
  adsurl        = {https://ui.adsabs.harvard.edu/abs/2023ApJ...944L..17L},
  archiveprefix = {arXiv},
  journal       = {\apjl},
  month         = feb,
  primaryclass  = {astro-ph.GA},
  publisher     = {IOP Publishing},
  year          = {2023},
}

@ARTICLE{2026A&A...711A.103T,
       author = {{Tress}, R.~G. and {Brucy}, N. and {Girichidis}, P. and {Glover}, S.~C.~O. and {G{\"o}ller}, J. and {Hirschmann}, M. and {Klessen}, R.~S. and {Peter}, T. and {Petersson}, J. and {Sormani}, M.~C. and et al.},
        title = "{Rhea-RT: Dynamical impact of Central Molecular Zone conditions on the properties of the interstellar medium and stellar feedback coupling}",
      journal = {\aap},
         year = 2026,
        month = jul,
       volume = {711},
          eid = {A103},
        pages = {A103},
          doi = {10.1051/0004-6361/202558503},
archivePrefix = {arXiv},
       eprint = {2512.09981},
 primaryClass = {astro-ph.GA},
       adsurl = {https://scixplorer.org/abs/2026A&A...711A.103T}
}

@inproceedings{2017arXiv170300593K,
  author    = {Ryuichi Kiryo and Gang Niu and Marthinus Christoffel du Plessis and Masashi Sugiyama},
  title     = {Positive-Unlabeled Learning with Non-Negative Risk Estimator},
  booktitle = {Advances in Neural Information Processing Systems 30},
  pages     = {1675--1685},
  year      = {2017}
}

@inproceedings{2018arXiv181005997G,
  author    = {Johannes Klicpera and Aleksandar Bojchevski and Stephan G{\"{u}}nnemann},
  title     = {Predict then Propagate: Graph Neural Networks meet Personalized PageRank},
  booktitle = {International Conference on Learning Representations},
  year      = {2019},
  url       = {https://openreview.net/forum?id=H1gL-2A9Ym}
}

@ARTICLE{2023ApJ...944L...8S,
       author = {{Sandstrom}, Karin M. and {Koch}, Eric W. and {Leroy}, Adam K. and {Rosolowsky}, Erik and {Emsellem}, Eric and {Smith}, Rowan J. and {Egorov}, Oleg V. and {Williams}, Thomas G. and {Larson}, Kirsten L. and {Lee}, Janice C. and {Schinnerer}, Eva and {Thilker}, David A. and {Barnes}, Ashley T. and {Belfiore}, Francesco and {Bigiel}, F. and {Blanc}, Guillermo A. and {Bolatto}, Alberto D. and {Boquien}, M{\'e}d{\'e}ric and {Cao}, Yixian and {Chastenet}, J{\'e}r{\'e}my and {Chevance}, M{\'e}lanie and {Chiang}, I-Da and {Dale}, Daniel A. and {Faesi}, Christopher M. and {Glover}, Simon C.~O. and {Grasha}, Kathryn and {Groves}, Brent and {Hassani}, Hamid and {Henshaw}, Jonathan D. and {Hughes}, Annie and {Kim}, Jaeyeon and {Klessen}, Ralf S. and {Kreckel}, Kathryn and {Kruijssen}, J.~M. Diederik and {Lopez}, Laura A. and {Liu}, Daizhong and {Meidt}, Sharon E. and {Murphy}, Eric J. and {Pan}, Hsi-An and {Querejeta}, Miguel and {Saito}, Toshiki and {Sardone}, Amy and {Sormani}, Mattia C. and {Sutter}, Jessica and {Usero}, Antonio and {Watkins}, Elizabeth J.},
        title = "{PHANGS-JWST First Results: Tracing the Diffuse Interstellar Medium with JWST Imaging of Polycyclic Aromatic Hydrocarbon Emission in Nearby Galaxies}",
      journal = {\apjl},
         year = 2023,
        month = feb,
       volume = {944},
       number = {2},
          eid = {L8},
        pages = {L8},
          doi = {10.3847/2041-8213/aca972},
archivePrefix = {arXiv},
       eprint = {2212.11177},
 primaryClass = {astro-ph.GA},
       adsurl = {https://ui.adsabs.harvard.edu/abs/2023ApJ...944L...8S}
}

@ARTICLE{2018MNRAS.480.3511G,
       author = {{Girichidis}, Philipp and {Seifried}, Daniel and {Naab}, Thorsten and {Peters}, Thomas and {Walch}, Stefanie and {W{\"u}nsch}, Richard and {Glover}, Simon C.~O. and {Klessen}, Ralf S.},
        title = "{The SILCC project - V. The impact of magnetic fields on the chemistry and the formation of molecular clouds}",
      journal = {\mnras},
         year = 2018,
        month = nov,
       volume = {480},
       number = {3},
        pages = {3511-3540},
          doi = {10.1093/mnras/sty2016},
archivePrefix = {arXiv},
       eprint = {1808.05222},
 primaryClass = {astro-ph.GA},
       adsurl = {https://scixplorer.org/abs/2018MNRAS.480.3511G}
}

@article{sullivan2019pyvista,
  title={PyVista: 3D plotting and mesh analysis through a streamlined interface for the Visualization Toolkit (VTK)},
  author={Sullivan, Cory and Kaszynski, Alexander},
  journal={Journal of Open Source Software},
  volume={4},
  number={37},
  pages={1450},
  year={2019},
  publisher={The Open Journal}
}

@article{davis2022palettable,
  title={palettable: Color palettes for Python},
  author={Davis, Matt and Sick, Jonathan and Eschbacher, Andy},
  journal={Astrophysics Source Code Library},
  pages={ascl--2202},
  year={2022}
}
\onecolumn
\appendix
\section{Resolution of the training simulation}
\label{appendix:resolution}
\begin{figure*}[ht]
     \centering
     \includegraphics[width=0.8\textwidth]{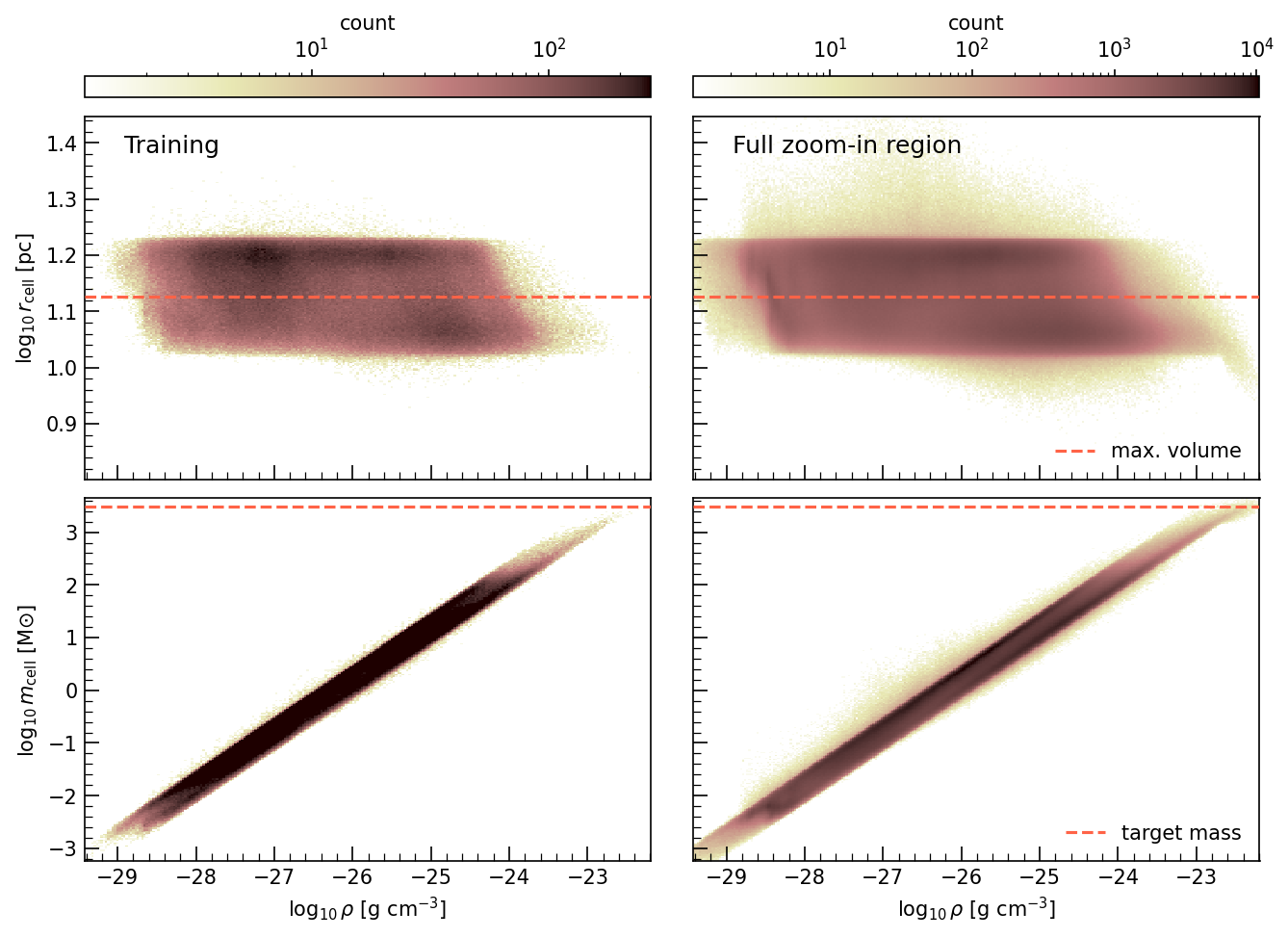}
     \caption{Resolution of the training simulation as a function of gas density. The top panels show the distribution of effective spherical cell radius, $r_{\rm cell}$, as a function of gas density for the training region (left) and the full zoom-in region (right). The dashed line indicates the imposed maximum cell volume. The bottom panels show gas cell masses as a function of gas density for the same regions. The dashed line indicates the imposed mass limit.}
     \label{fig:resolution}
 \end{figure*}

For training the GNNs, we select a sector at a Galactocentric azimuthal $\phi \in [0.21, 0.335]\pi$ from a \textsc{Arepo} Galaxy zoom-in simulation. The resolution was chosen to resolve detailed ISM structures. Within the zoom-in region, the maximum cell volume is $10^{4}$~pc$^{3}$, corresponding to an effective spherical radius of $r_{\rm cell} \simeq 13$~pc, with a target cell mass of 3000~$M_{\odot}$ and a maximum volume ratio of 8 between neighbouring cells. The spatial and mass resolution as a function of gas density is shown in Fig.~\ref{fig:resolution}, where we compare the training region to the full zoom-in volume. Cell sizes remain close to the imposed maximum volume over the full density range, spanning approximately seven orders of magnitude from rarefied ISM to dense structures, both in the training region and in the full zoom-in volume. The training dataset therefore samples both low- and high-density gases at comparable spatial resolution.

\section{Hyperparameter tuning}
\label{appendix:hyperparameter}
Tables~\ref{tab:hyperparameter_3d} and \ref{tab:hyperparameter_2d} list the search space and adopted values for the 3D and 2D \texttt{froth}-aerate models. {\bf Table~\ref{tab:pi_metrics} shows the dependence of the 3D model on the class prior $\pi$. For $\pi = 0.2$, the labelled interiors are not fully recovered (recall 0.812). From $\pi = 0.3$ to 0.5, the recall is essentially unchanged, while the precision falls from 0.51 to 0.33 and the number of components from 9 to 6, as the predicted regions grow and neighbouring bubbles merge. The Sedov test shows the same trade-off on an independent reference: for $\pi = 0.3$, the model recovers about half of the interior volume with no volume outside it, $\pi = 0.4$ recovers 91\% with 2\% outside, and $\pi = 0.5$ extends well beyond the interior (precision 0.34). We adopt the conservative value, $\pi = 0.3$, as spill-over beyond the interior would propagate into the bubble segmentation and shell assignment. The nnPU estimator also assumes that the labelled positives are a random sample of all positives, whereas region growing preferentially labels the hottest, most evacuated gas. The model thus learns the properties of this gas and tends to place conservative boundaries, consistent with the incomplete recovery of the Sedov interior at $\pi = 0.3$.}
\begin{table}[htbp]
    \centering
    \renewcommand{\arraystretch}{1.3} 
\begin{tabular}{@{\hskip 0.2cm}l@{\hskip 0.5cm}clc@{\hskip 0.2cm}c@{\hskip 0.2cm}}
\toprule
Hyperparameter & Applies to & Values searched & Validation loss & Selected \\
\midrule
Learning rate            & all      &$10^{-2}$, $5\times10^{-3}$, $10^{-3}$ & 0.025, 0.023, 0.027 & $5\times10^{-3}$ \\
Hidden dimension         & all      & 32, 64 & 0.028, 0.025 & 64 \\
GAT attention heads      & GAT      & 4, 8 & 0.029, 0.020 & 8 \\
\bottomrule
\end{tabular}
    \caption{Hyperparameter search space and adopted values for the 3D \texttt{froth}-aerate model. Parameters not listed are kept at their defaults. The learning rate was selected using the single-layer models (MLP, GC and GAT), with the metric reported for GAT. The weight decay is fixed at $10^{-2}$; with weaker decay, the negative-class risk estimate becomes negative more frequently, and the clamped validation loss then reduces to the positive term alone, so it cannot be used for selection. The hidden dimension and the number of attention heads were selected using the adopted GAT\,$\rightarrow$\,GC model. The adopted values are applied to all architectures in Table~\ref{tab:model_metrics}.}
    \label{tab:hyperparameter_3d}
\end{table}

\begin{table}[htbp]
    \centering
    \setlength{\tabcolsep}{7pt}
    \renewcommand{\arraystretch}{1.3}
    \begin{tabular}{l c c c c c c}
        \toprule
        \multirow{2}{*}{$\pi$} & \multicolumn{3}{c}{\textbf{Test set}} & \multirow{2}{*}{Components} & \multicolumn{2}{c}{\textbf{Sedov test}} \\
        \cmidrule(lr){2-4}\cmidrule(lr){6-7}
         & Recall & Accuracy & Precision &  & Recall & Precision  \\
        \midrule
        0.2 & $0.812$ & $0.903$ & $0.710$ & $19$ & 0 & - \\
        \rowcolor{gray!15}
        0.3 & $0.997$ & $0.822$ & $0.512$ & $9$  & 0.492 & 1.000 \\
        0.4 & $1.000$ & $0.710$ & $0.391$ & $8$  & 0.906 & 0.978 \\
        0.5 & $1.000$ & $0.619$ & $0.328$ & $6$  & 1.000 & 0.336 \\
        \bottomrule
    \end{tabular}
    \caption{Metrics of the adopted model trained with different class priors $\pi$, with columns as in Table~\ref{tab:model_metrics}. Test losses are omitted because the nnPU loss depends on $\pi$ and is not comparable across priors.}    
    \label{tab:pi_metrics}
\end{table}

\begin{table}[htbp]
    \centering
    \renewcommand{\arraystretch}{1.3} 
\begin{tabular}{@{\hskip 0.2cm}l@{\hskip 0.5cm}clc@{\hskip 0.2cm}c@{\hskip 0.2cm}}
\toprule
Hyperparameter & Applies to & Values searched & Ranking acc. & Selected \\
\midrule
Learning rate & all & $2\times10^{-2}$, $10^{-2}$, $5\times10^{-3}$, $10^{-3}$ & {\bf 0.824 0.824, 0.823, 0.820} & $10^{-2}$ \\
Weight decay & all & $10^{-2}$, $10^{-3}$, $10^{-4}$ & {\bf 0.819, 0.823, 0.823} & $10^{-4}$ \\
Hidden dimension    & all & 32, 64 & {\bf 0.829 (both)} & 32 \\
GAT attention heads & GAT & 4, 8   & {\bf 0.829 (both)} & 4 \\
\bottomrule
\end{tabular}
    \caption{Hyperparameter search space and adopted values for the 2D \texttt{froth}-aerate model. Parameters not listed are kept at their defaults. The learning rate and weight decay were selected using the single-layer models (GC, GAT and APPNP), {\bf with the metric reported for GC; the other single-layer models show the same insensitivity to both.} The hidden dimension and the number of attention heads were selected using GAT\,$\rightarrow$\,GC, each varied with the other fixed at its adopted value; where values perform equivalently, we adopt the smaller configuration for its lower memory cost. The adopted values are applied to all architectures.}
    \label{tab:hyperparameter_2d}
\end{table}
 
\section{Bubble segmentation example}
\begin{figure*}[ht]
    \centering
    \includegraphics[height=0.28\linewidth, trim={1.5cm 1cm 0 2cm}, clip]{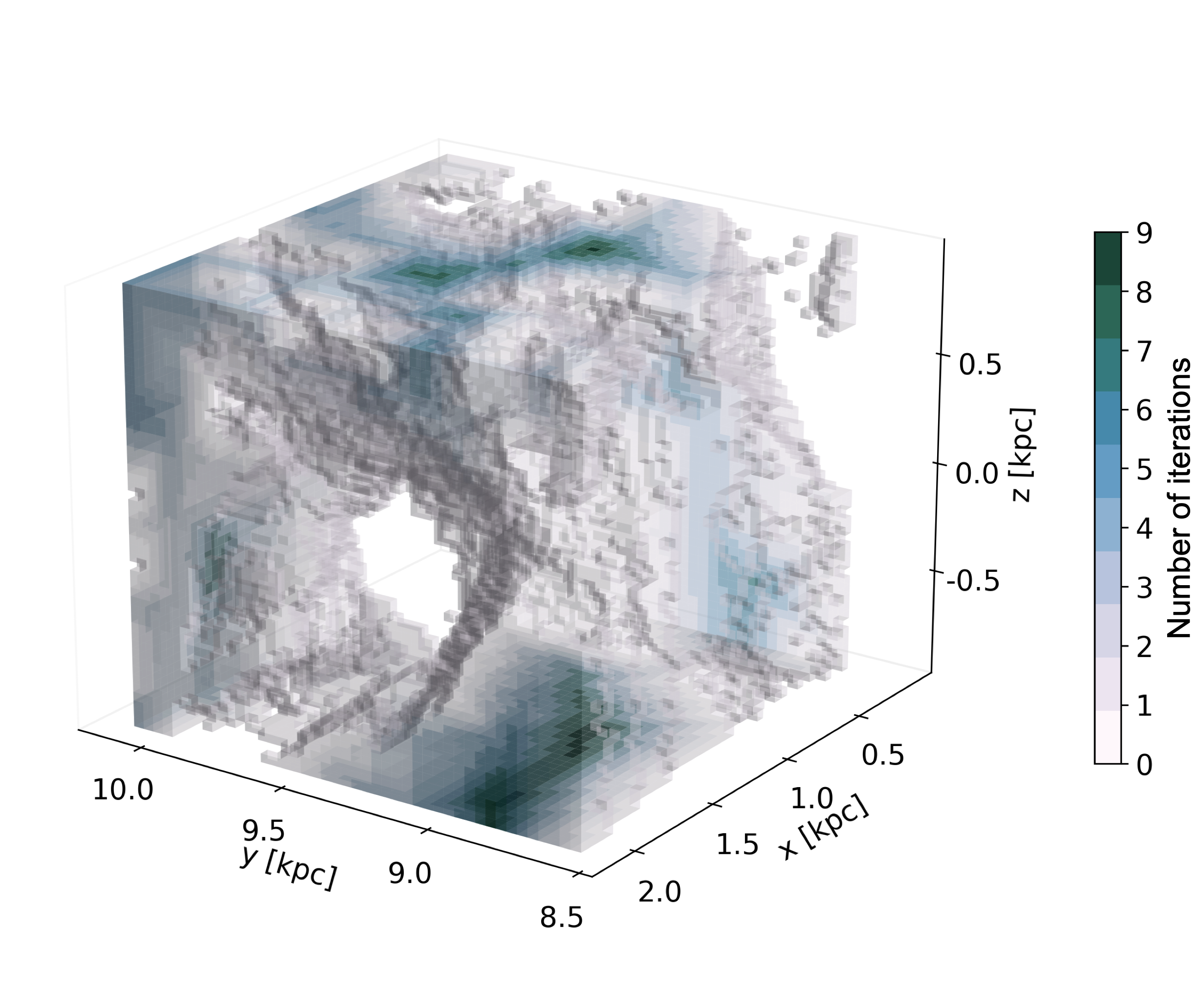}
    \includegraphics[height=0.28\linewidth, trim={2cm 2cm 0 2cm}, clip]{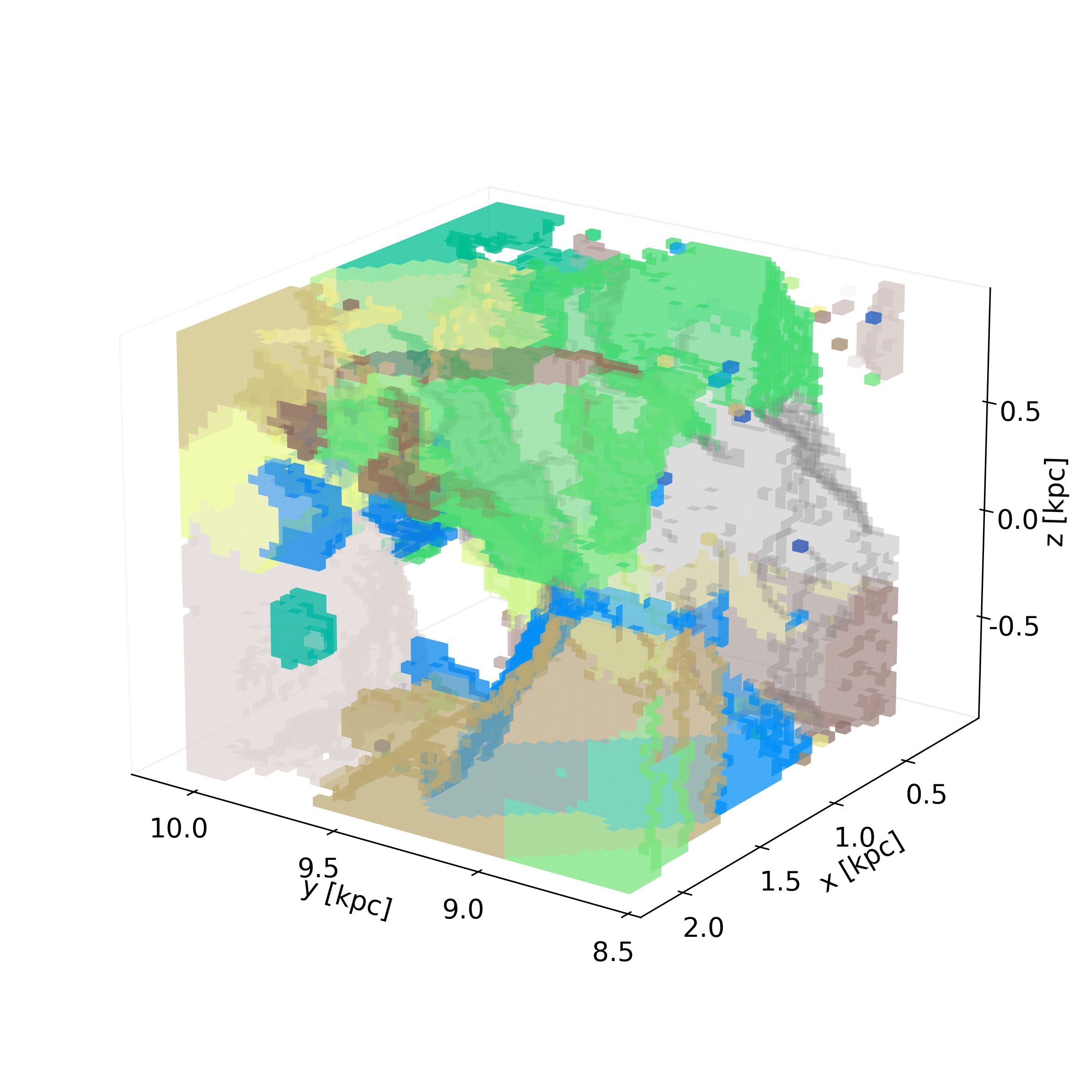}
    \includegraphics[height=0.28\linewidth, trim={2cm 2cm 0 2cm}, clip]{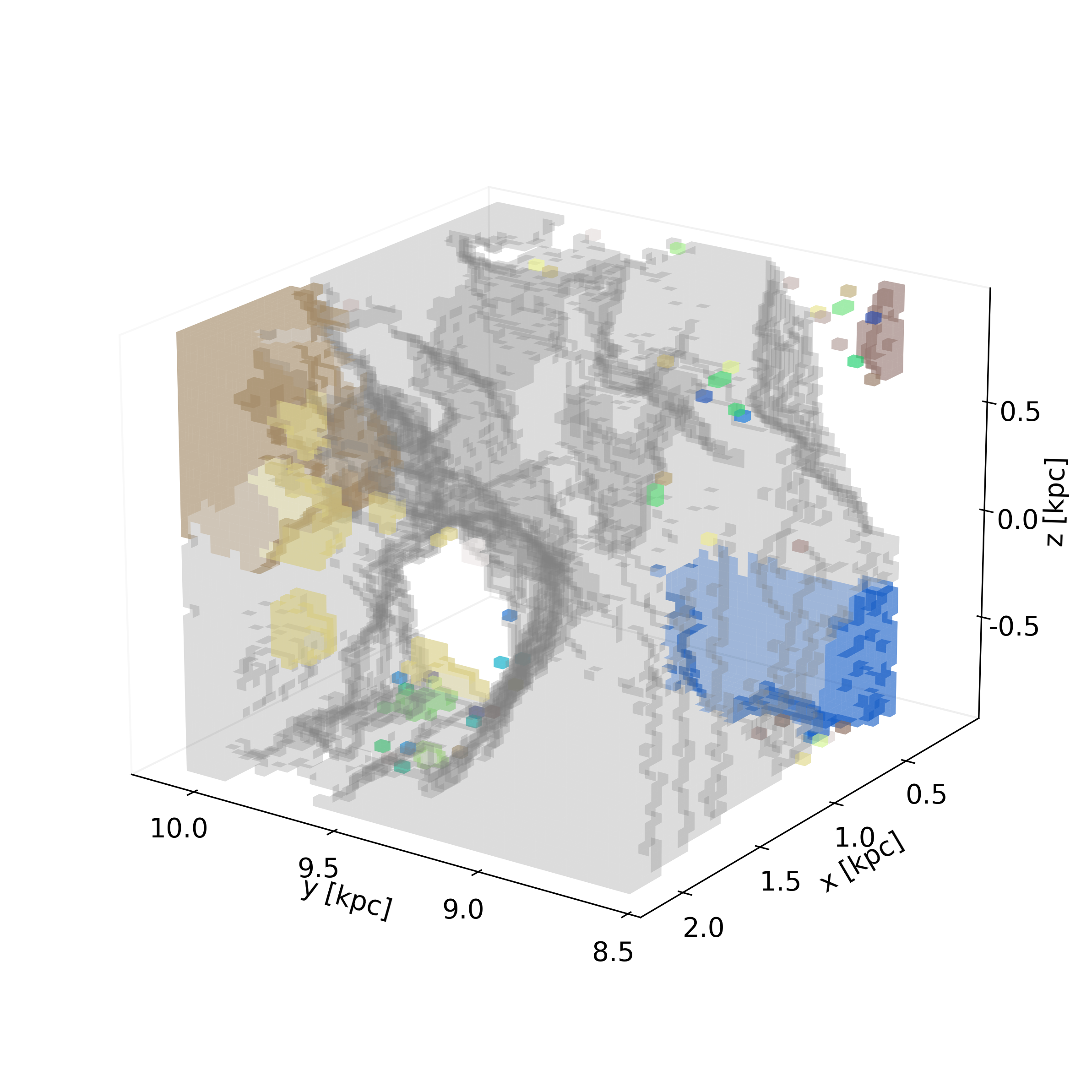}
    \caption{Excerpt of the training simulation snapshot demonstrating our bubble segmentation approach. The left panel shows the voxels after successive removal of reduced-connectivity nodes, with colours indicating iteration number after (darker colours correspond to later stages). The middle panel shows components reconstructed by iteratively expanding surviving structures from later to earlier iterations; each individual component is coloured differently. The right panel shows the final segmentation after merging those overlapping nearby structures by more than 20\% over five iterative steps.}
    \label{fig:segmentation} 
\end{figure*}

Figure~\ref{fig:segmentation} illustrates the bubble segmentation process described in Sec.~\ref{sec:seg}. For clarity, we show a representative region from the training simulation snapshot rendered as voxels rather than gas cells; in the framework, the procedure is applied on a cell-by-cell basis. The voxels correspond to the bubble interiors in the excerpted volume and have a linear scale of 30~pc. The segmentation proceeds iteratively by removing voxels of reduced connectivity, corresponding to those adjacent to the voxels removed in the preceding iteration, thereby isolating successive outer layers. The initial set of reduced-connectivity voxels is determined relative to the full simulation volume. The components that survive each iteration are then regrown and merged if they overlap by more than a chosen threshold.

{\bf We compare our segmentation, applied to the gas cells, with two alternatives, each followed by the same merging step. The first is a watershed on the gas density, which is seeded at local density minima (with the density taken relative to the mean at the same height) and floods outward, adding neighbouring cells in order of increasing density. The second is a watershed on a graph distance transform, in which a cell's distance to the nearest non-bubble cell is counted in Voronoi-neighbour steps. This distance equals the iteration at which a cell is removed in our procedure, but the watershed seeds a component at every local maximum of the distance and assigns cells in flooding order, without the lineage tracking and connectivity criteria of Sec.~\ref{sec:seg}.}

\begin{figure*}[ht]
    \centering
    \includegraphics[width=0.77\linewidth, trim={0 20 0 0}, clip]{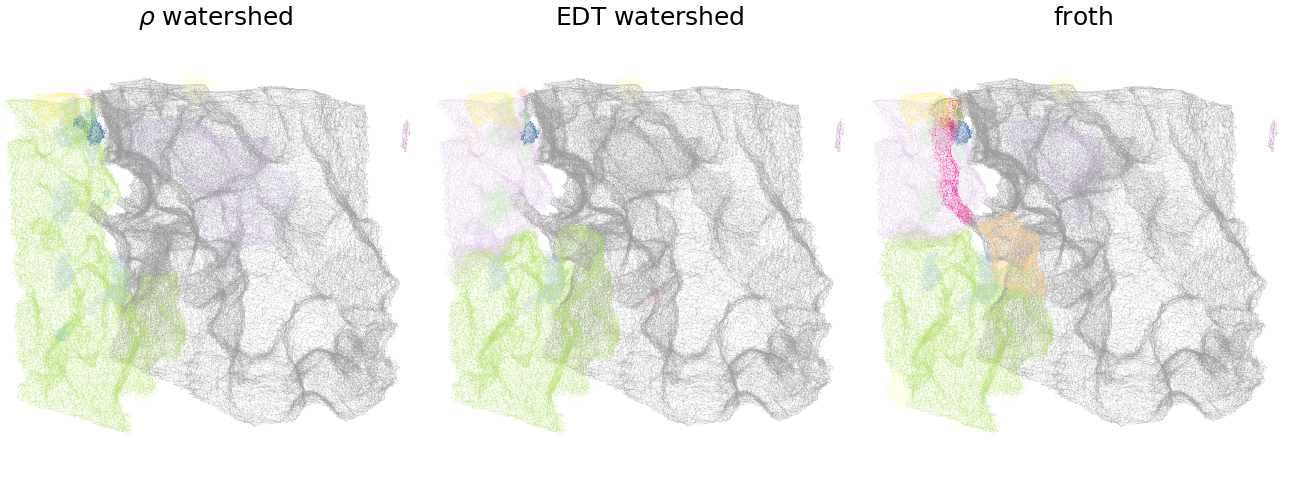}\\\hspace*{-1.8em}
    \includegraphics[width=0.79\linewidth, trim={0 5 0 5}, clip]{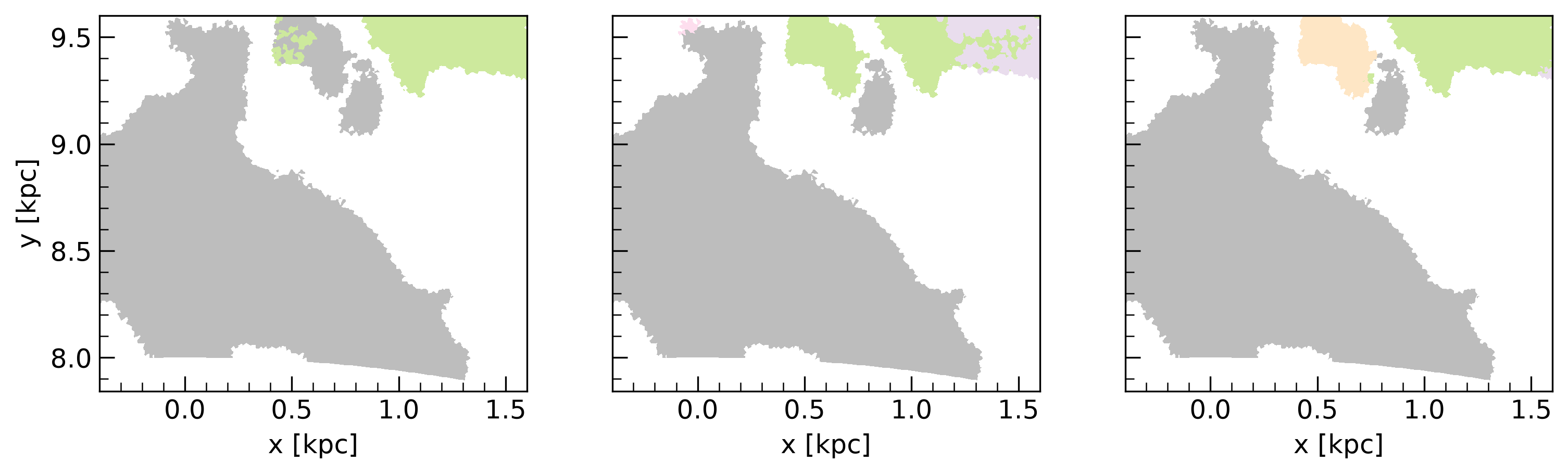}
    \caption{Bubble segmentations from three methods, applied to the bubble interiors identified by our model in the same volume as Fig.~\ref{fig:segmentation}. From left to right: watershed on the density ($\rho$ watershed), watershed on the graph Euclidean distance transform (EDT watershed), and \texttt{froth}. All three use the same merging step. The top panels show 3D meshes of the bubble interior boundaries and each bubble has its own colour. The bottom panels show a cut through the plane $z \approx 0.03$\,kpc, where each pixel is assigned to the bubble of its nearest cell.}    \label{fig:seg_diff} 
\end{figure*}

{\bf Figure~\ref{fig:seg_diff} shows the resulting components in the excerpt described above, as a 3D rendering of the outer surface of each component (upper panel) and in a slice at $z = 0.03$~kpc (lower panel). The density-based watershed, the distance-based watershed and our method return 16, 19 and 18 components, respectively. The density-based watershed, though physically motivated, divides the interiors along internal density variations, whereas the distance-based watershed cuts them at geometric necks, irrespective of the gas structure. Our aim is to separate morphologically distinct cavities, which our method achieves through its lineage tracking and connectivity criteria.}

\section{Resolution and shell sampling}
{\bf In the three simulations of Sec.~\ref{sec:resolution}, namely the training simulation ($3000\,{\rm M}_\odot$, $10^{4}\,{\rm pc}^3$) and those with higher ($200\,{\rm M}_\odot$, $10^{3}\,{\rm pc}^3$) and lower ($100\,{\rm M}_\odot$, $10^{5}\,{\rm pc}^3$) spatial resolution, the Sedov--Taylor phase is resolved for 79\%, 93\% and 79\% of SNe, respectively. For these SNe, the energy is injected thermally and produces hot, low-density interiors, which are the structures \texttt{froth}-aerate is trained to identify.}

\begin{figure*}
    \includegraphics[width=\linewidth]{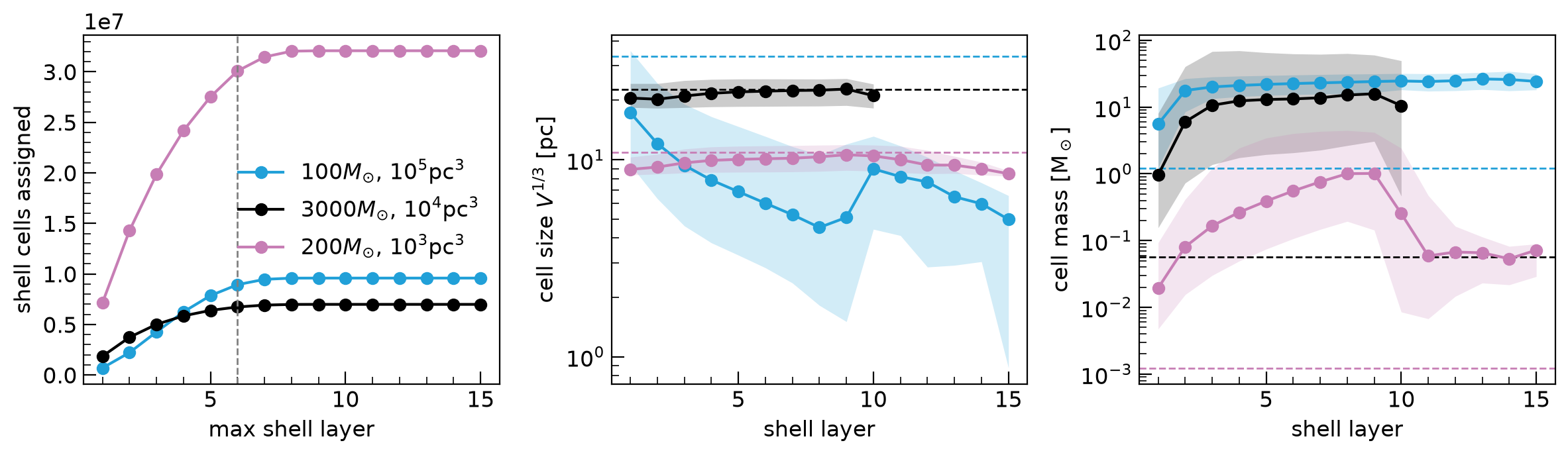}
    \caption{Shell growth for the training simulation and the lower- and higher-spatial-resolution simulations discussed in Sec.~\ref{sec:resolution}; the legend gives the mass and volume resolution of each simulation. The left panel shows the total number of cells incorporated into bubble shells as a function of the number of layers scanned; the vertical dashed line marks the default maximum number of shell layers. The middle and right panels show the mass and size of the shell cells as a function of shell layer, i.e.\ the number of Voronoi neighbour steps from the bubble interior. Solid lines show the median and shaded bands the 16th--84th percentiles; dashed lines show the median of the interior cells of each simulation.}
\label{fig:shell_res}
\end{figure*}

{\bf To assess the stability of the shell assignment and its dependence on resolution, we examine the three simulations (Fig.~\ref{fig:shell_res}). We vary the number of candidate layers while keeping the predicted interiors and their segmentation fixed. In all three simulations, the number of assigned shell cells converges by six layers (left panel), which sets the number of layers we use. However, the properties of the shell cells vary with resolution. In the training and $200\,{\rm M}_\odot$, $10^{3}\,{\rm pc}^3$ simulations, the shell cells are similar in size to the interior cells but more massive, reflecting the higher gas density in the shell. By contrast, in the $100\,{\rm M}_\odot$, $10^{5}\,{\rm pc}^3$ simulation, they are smaller (middle and right panels), and so share fewer faces with the assigned region. A stricter connectivity requirement would therefore reject genuine shell cells in this simulation, whereas the convergence shows that the low default requirement causes no runaway growth in the other two. We thus use the same default requirement in all simulations (Sec.~\ref{sec:resolution}), leaving the extent of the shell to the density criterion.}

\label{app:shell_res}

\begin{figure*}
    \centering
    \includegraphics[width=0.45\textwidth]{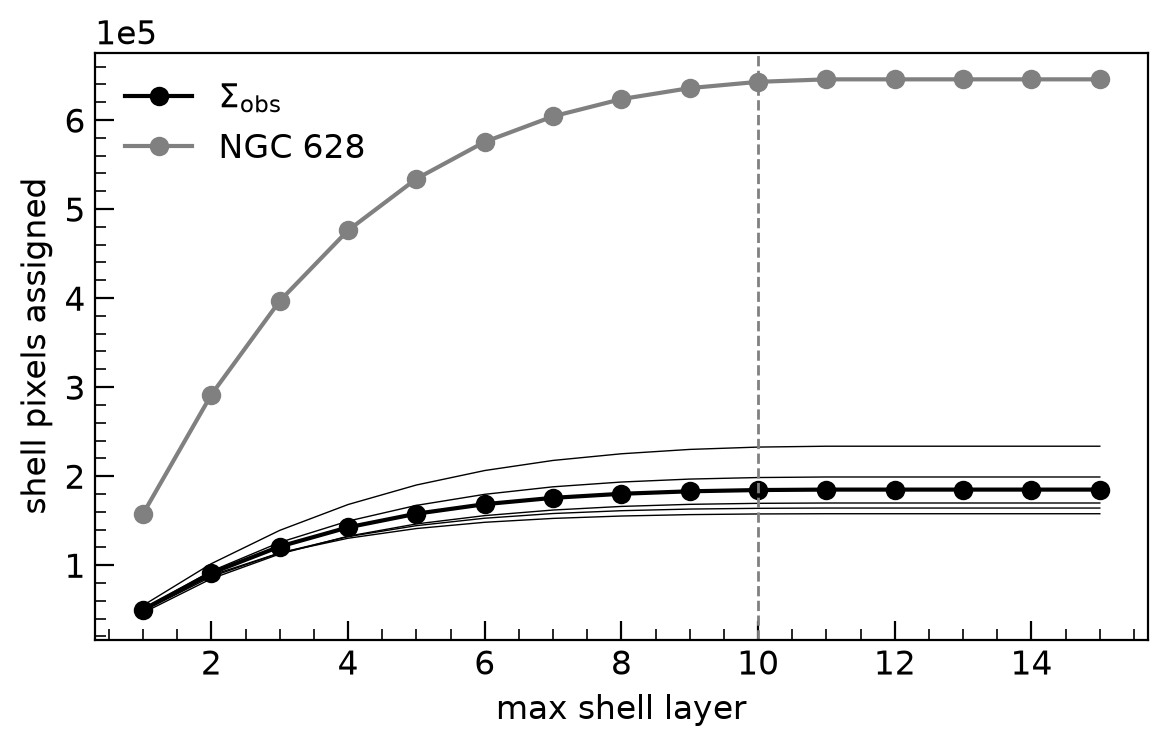}
    \caption{Total number of pixels incorporated into bubble shells as a function of the number of layers scanned, for the $\Sigma_{\rm obs}$ maps of the test set and the F770W image of NGC~628. The vertical dashed line marks the adopted maximum number of layers.}
    \label{fig:shell_2d}
\end{figure*}

{\bf We test the shell assignment for 2D images in the same way, varying the number of candidate layers from 1 to 15 for the $\Sigma_{\rm obs}$ maps in the test set (Sec.~\ref{sec:2d_model}) and the NGC~628 image (Sec.~\ref{sec:image}; Fig.~\ref{fig:shell_2d}), while keeping the predicted interiors and their segmentation fixed. In both, the shell content converges by about eight layers. We adopt ten layers, which lie on the plateau in both cases and allow for variation in the convergence between images.
}

\section{Reference surface-density map}
\label{app:cf_map}
\begin{figure}
    \centering
    \begin{minipage}[c]{0.25\linewidth}
        \centering
         \vspace*{30pt}
        \includegraphics[width=\linewidth, trim=20 90 150 0, clip]{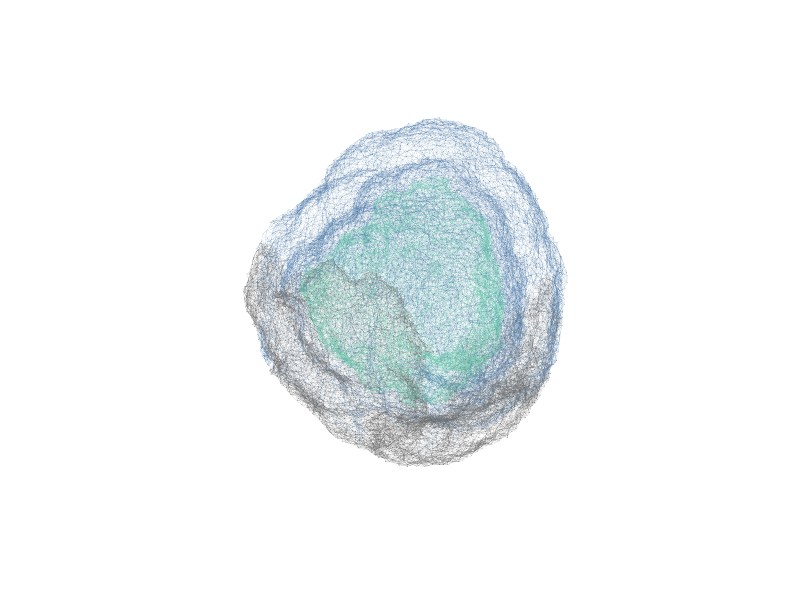}\\
        \includegraphics[width=\linewidth, trim=20 20 150 80, clip]{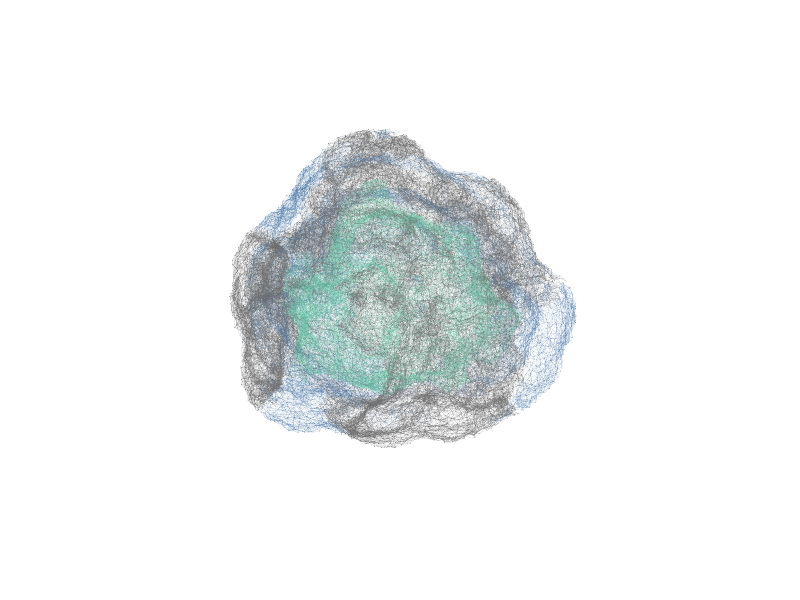}
    \end{minipage}
    \begin{minipage}[c]{0.34\linewidth}
        \centering
        \includegraphics[width=\linewidth]{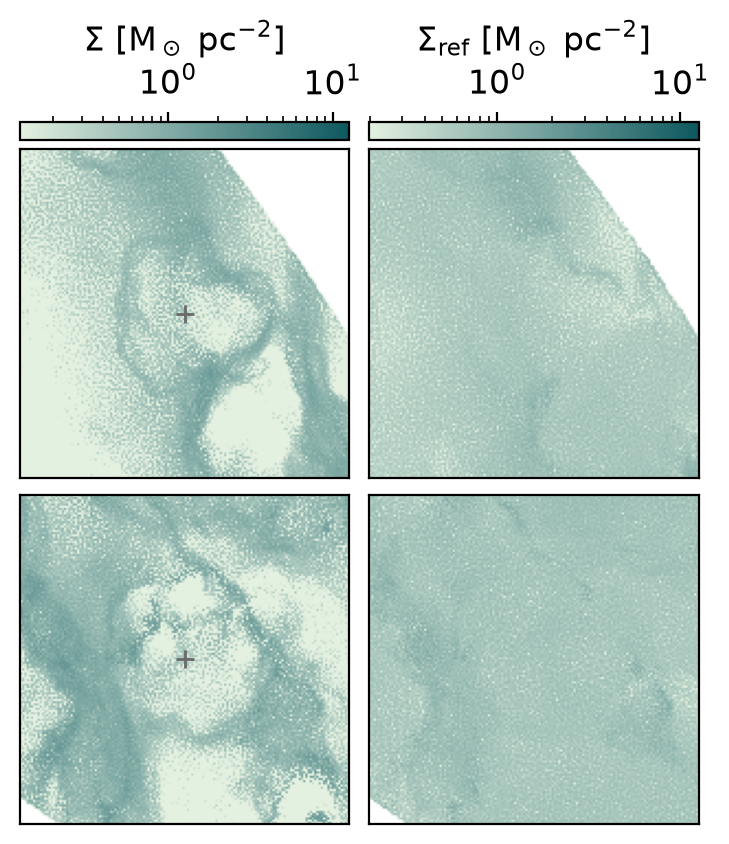}
    \end{minipage}
    \caption{{\bf Construction of the reference surface density map, illustrated for two example bubbles. The left panels show the selection of ambient gas: the green mesh outlines the outer boundary of the bubble shell, the blue mesh marks the region extending 50--200~pc beyond the shell, and the grey meshes indicate cells excluded because they belong to other bubbles. The right panels show the observed surface density maps $\Sigma_{\rm obs}$, with crosses marking the bubble centres, and the corresponding reference maps $\Sigma_{\rm ref}$, in which the interior and shell cells of all bubbles are replaced with gas at the volume-weighted mean ambient density.}}
    \label{fig:cf_map}
\end{figure}

{\bf To quantify the imprint of bubbles on the observed surface density, we require a reference map representing the gas distribution in the absence of bubbles. However, such a map cannot be obtained directly: bubbles have already swept gas from their interiors into their shells, while the surrounding ambient gas has also been shaped by the evolution of neighbouring bubbles. We therefore construct an approximate counterfactual reference map by replacing each bubble with gas representative of its local ambient environment, sampled from cells located 50--200~pc beyond its shell. This range is chosen to capture the local ambient medium while excluding the shocked gas immediately outside the shell. Cells belonging to other bubbles are also excluded. The ambient regions selected for two example bubbles are shown in the left panels of Fig.~\ref{fig:cf_map}. We then replace the gas cells inside each bubble and within its shell with a uniform density equal to the volume-weighted mean density of the selected ambient gas. The observed surface-density map and the resulting reference map are shown in the right panels of Fig.~\ref{fig:cf_map}. We note that the reference map does not conserve mass and is not a physical state of the gas; it serves only as a local baseline.}

\section{Spatial context in the 2D model}
\label{app:2d_model}
To test whether a larger spatial context improves the prediction of $f_{\rm 2D}$, we retain the GATv2Conv layer and replace the subsequent GraphConv layer with APPNP \citep{2018arXiv181005997G}. GraphConv aggregates information over a single graph step, which suffices in 3D, where a cell's own density and temperature already identify a bubble interior. In projection, a cavity is apparent only as a depression relative to its surroundings, so a wider context may be needed. Stacking message-passing layers to reach it would require roughly one layer per pixel of graph distance, increasing the number of parameters and promoting over-smoothing. APPNP instead decouples feature transformation from propagation: the learned transformation is applied once, and a parameter-free personalised PageRank operator then propagates its output through the graph. The teleport probability $\alpha$ sets the decay of contributions with graph distance $k$, with weights proportional to $\alpha(1-\alpha)^k$, giving a characteristic reach of $\sim 1/\alpha$ pixels; the number of propagation steps $K \simeq 1/\alpha$ truncates this expansion.

\begin{figure}
    \centering
    \includegraphics[width=0.49\linewidth]{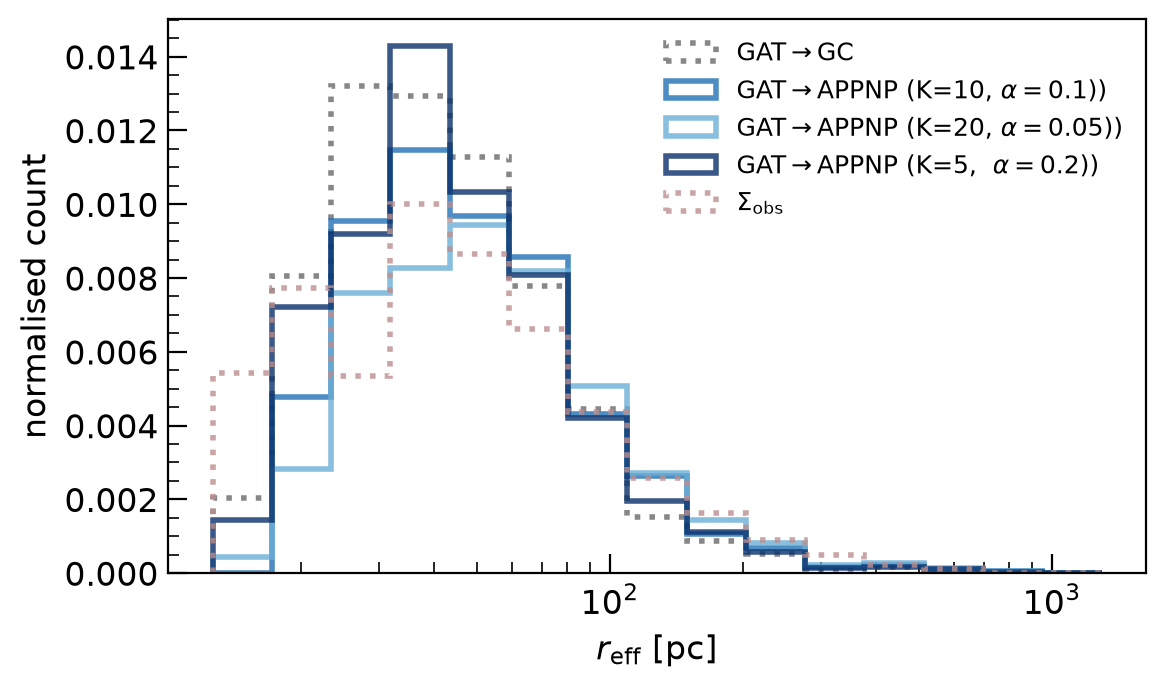}
    \hfill
    \includegraphics[width=0.49\linewidth]{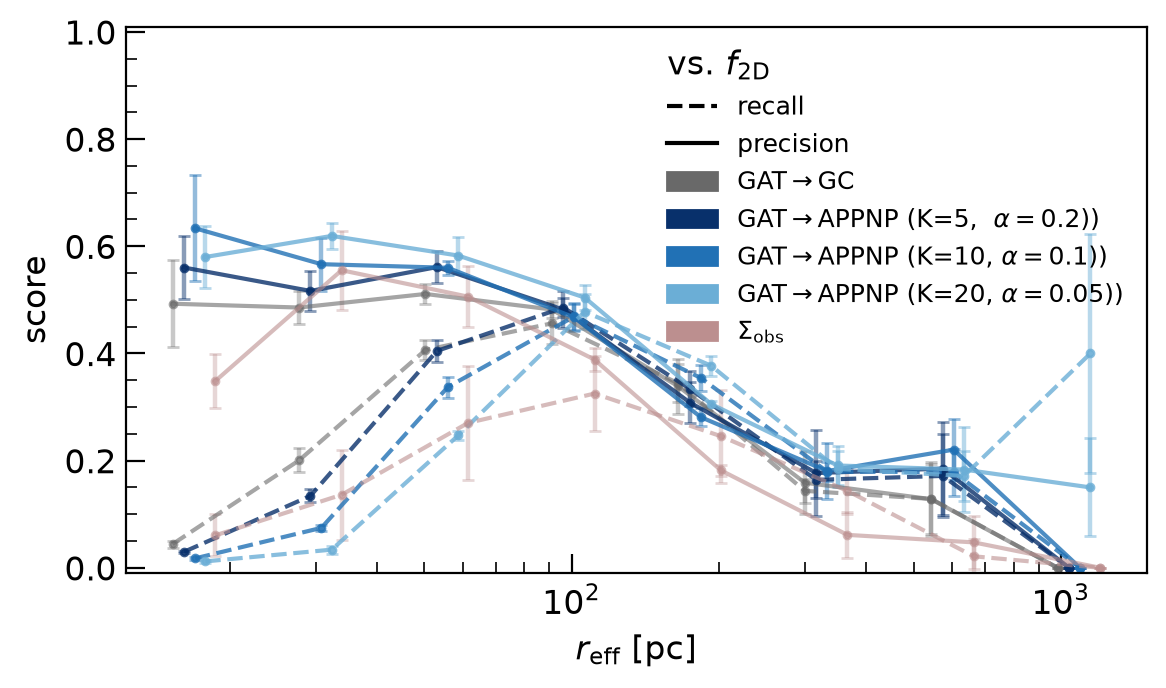}
    \caption{Comparison of GAT\,$\rightarrow$\,GC and GAT\,$\rightarrow$\,APPNP with different numbers of propagation steps $K$ and teleport probabilities $\alpha$ (Table~\ref{tab:appnp_metrics}). The left panel shows the size distributions for one test realisation, as in the upper panel of Fig.~\ref{fig:comp_model_den}, and the right panel shows the strict recall and precision as functions of size, as in the lower panel, with the mean and standard deviation over five test realisations.}
    \label{fig:appnp}
\end{figure}

We test three configurations, $(K, \alpha) = (5, 0.2)$, $(10, 0.1)$ and $(20, 0.05)$, corresponding to reaches of 50, 100 and 200~pc. The largest covers the sizes of 99\% of the bubbles in the catalogue of \citet{2023ApJ...944L..24W}. Table~\ref{tab:appnp_metrics} lists, for each model, the number of detections, the recall and precision for one-to-one matches only (strict), the same quantities when any match is counted (loose; Sec.~\ref{sec:2d_model}), {\bf averaged over five test realisations}, and the ranking accuracy on the validation set; Fig.~\ref{fig:appnp} shows the size distributions and the strict recall and precision as functions of size.

{\bf Increasing the reach makes the models more conservative. The number of detections falls from 862 for GAT\,$\rightarrow$\,GC to 515 for $K=20$. The recall falls with it, from 0.224 to 0.141 (strict) and from 0.629 to 0.462 (loose). The precision changes much less: the loose precision rises slightly from 0.902 to 0.958, and the strict precision stays between 0.454 and 0.479. Figure~\ref{fig:appnp} shows that the gain in precision comes from sizes below 100~pc, where models with a wider reach have higher precision but lower recall. All models outperform $\Sigma_{\rm obs}$ in precision in most size bins, and generally also in recall, except in the two smallest bins, where the recall of the models with $K=10$ and 20 falls below that of $\Sigma_{\rm obs}$. }

Overall, {\bf the choice of model involves a trade-off between recall and precision}. GAT\,$\rightarrow$\,GC achieves the highest strict and loose recall at a precision comparable to that of the APPNP models, and we retain it as the adopted model. Within the configurations tested, a larger receptive field does not improve the recovery of bubbles in projection, which is consistent with the contrast that defines a bubble interior being set largely by its immediate surroundings.

\begin{table}
    \centering
    \setlength{\tabcolsep}{4.5pt}
    \renewcommand{\arraystretch}{1.3}
    \begin{tabular}{l c c c c c c}
        \toprule
        \multirow{2}{*}{Model} & \multirow{2}{*}{$N_{\rm det}$} & \multicolumn{2}{c}{\textbf{Strict}} & \multicolumn{2}{c}{\textbf{Loose}} & \multirow{2}{*}{Ranking acc.} \\
        \cmidrule(lr){3-4}\cmidrule(lr){5-6}
        & & Recall & Precision & Recall & Precision & \\
        \midrule
        \rowcolor{gray!15}
        GAT\,$\rightarrow$\,GC                             & $862\pm58$ & $0.224\pm0.016$ & $0.454\pm0.018$ & $0.629\pm0.013$ & $0.902\pm0.018$ & 0.828 \\
GAT\,$\rightarrow$\,APPNP ($K=5$, $\alpha=0.2$)    & $750\pm16$ & $0.205\pm0.009$ & $0.476\pm0.016$ & $0.589\pm0.015$ & $0.917\pm0.006$ & 0.829 \\
GAT\,$\rightarrow$\,APPNP ($K=10$, $\alpha=0.1$)   & $631\pm23$ & $0.170\pm0.009$ & $0.470\pm0.015$ & $0.538\pm0.014$ & $0.937\pm0.013$ & 0.828 \\
GAT\,$\rightarrow$\,APPNP ($K=20$, $\alpha=0.05$)  & $515\pm17$ & $0.141\pm0.008$ & $0.479\pm0.015$ & $0.462\pm0.017$ & $0.958\pm0.007$ & 0.825 \\
        \midrule
$\Sigma_{\rm obs}$                                 & $780\pm306$ & $0.162\pm0.069$ & $0.359\pm0.021$ & $0.608\pm0.017$ & $0.896\pm0.040$ & --  \\
        \bottomrule
    \end{tabular}
    \caption{Detection metrics of the 2D models against the reference catalogue. $K$ and $\alpha$ are the APPNP propagation steps and teleport probability; $\Sigma_{\rm obs}$ denotes extraction applied directly to the observed surface density. Strict counts one-to-one matches only; loose counts any match. {\bf Values are means and standard deviations over five test realisations}, except the ranking accuracy, which is measured on the validation set. The shaded row marks the adopted model.}    \label{tab:appnp_metrics}
\end{table}

\section{Parameter and environment dependence in 2D}
\label{app:2d_dependence}
{\bf We examine how the results of Sec.~\ref{sec:2d_model} depend on the extraction parameters and on the environment of the reference bubbles. Varying each extraction parameter in turn, the prominence threshold by factors of 1.5 and 2, the opening fraction to 0.3 and 0.4, and both minimum sizes halved and doubled, changes the strict recall and precision of the model by at most 0.05, and both remain above those of $\Sigma_{\rm obs}$ in every case. The prominence threshold matters most for $\Sigma_{\rm obs}$: doubling it reduces the number of $\Sigma_{\rm obs}$ detections from 780 to 267 and their strict recall from 0.16 to 0.05, whereas the strict recall of the model falls only from 0.22 to 0.18.}

\begin{figure}
\centering
   \includegraphics[trim=5 5 5 5, clip, width=\linewidth]{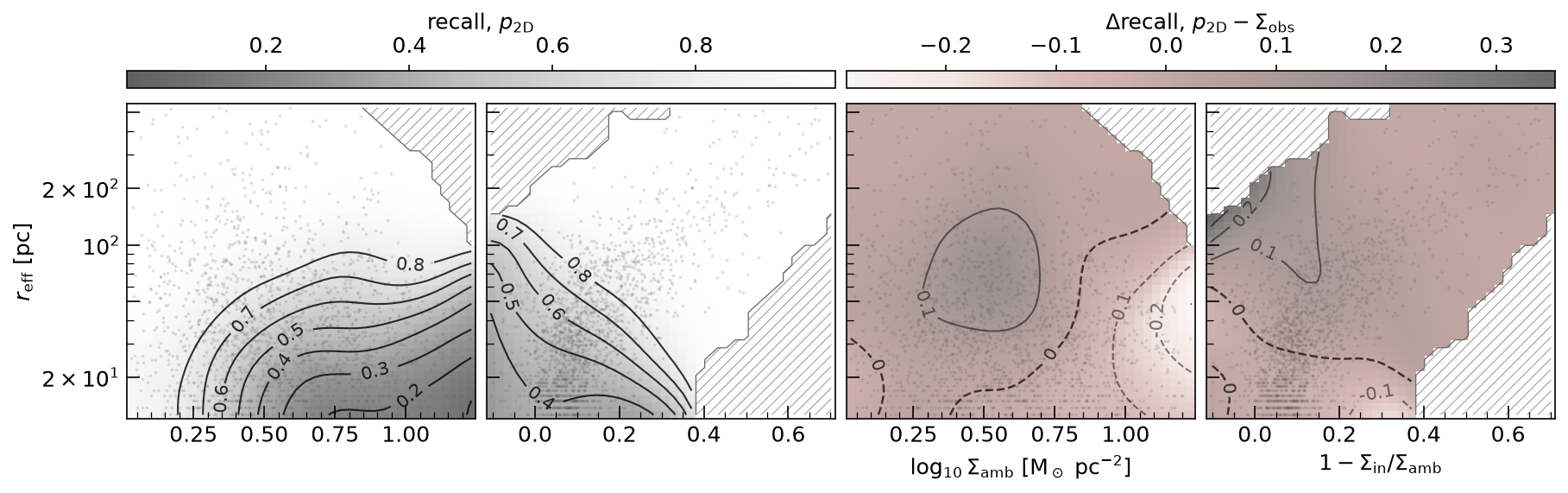}
   \caption{{\bf Recovery across environments. Loose recall of the reference objects, averaged over the five test realisations, as a function of effective radius and ambient environment. The first two panels show the recall of the model in the planes of $r_{\rm eff}$ and ambient surface density (first) and of $r_{\rm eff}$ and contrast (second). The last two panels show the difference in recall between the model and $\Sigma_{\rm obs}$ in the same planes, with the black dashed line marking equal recall. Points mark the individual reference objects, over which recall is smoothed with a Gaussian kernel; hatched regions contain fewer than about 10 objects. Negative contrast denotes an interior denser than its surroundings in projection.}}
    \label{fig:2d_model_examples} 
\end{figure}

{\bf To test whether the non-detections depend systematically on the environment, we characterise the surroundings of each reference object. We define the ambient region as the pixels within two pixels of the object's boundary, excluding the object itself, which corresponds to its two-hop neighbourhood on the 8-connected pixel graph; a wider region of five pixels yields very similar trends. Using $\Sigma_{\rm obs}$, we calculate the median ambient surface density, $\Sigma_{\rm amb}$, and the contrast $1 - \Sigma_{\rm in}/\Sigma_{\rm amb}$, where $\Sigma_{\rm in}$ is the median surface density within the object. The first two panels of Fig.~\ref{fig:2d_model_examples} show the loose recall of the model, averaged over the five realisations, as a function of $r_{\rm eff}$ and $\Sigma_{\rm amb}$ (first) and of $r_{\rm eff}$ and contrast (second). Loose recall approaches unity for large bubbles in low-density environments, but declines towards smaller sizes and higher ambient densities, where it depends primarily on size. Similarly, loose recall increases with bubble size and contrast, and is lowest for small, low-contrast objects. These trends indicate that small, low-contrast bubbles embedded in dense environments are the least completely recovered.}

{\bf Unmatched reference objects have a median $f_{\rm 2D}$ consistent with zero ($-0.008 \pm 0.009$), compared with $0.122 \pm 0.004$ for matched ones; the non-detections are thus structures with little or no deficit in surface density. The lower panels of Fig.~\ref{fig:2d_model_examples} show the difference in recall between the model and $\Sigma_{\rm obs}$. The model achieves higher loose recall for most sizes and environments, with the largest gains at intermediate ambient densities and for large, low-contrast bubbles. However, for the 71 objects with $r_{\rm eff} = 20$--100~pc at the highest ambient densities ($\Sigma_{\rm amb} > 10$~M$_\odot$~pc$^{-2}$), $\Sigma_{\rm obs}$ recovers $63 \pm 9$\%, compared with $43 \pm 1$\% for the model.}

\section{Usage}
\label{app:usage}
\texttt{froth} operates directly on simulation snapshots or observational images and identifies individual bubbles independently of data format. We provide pre-trained models for both 3D simulations and 2D projected maps or images, trained on the zoom-in of Rhea simulation (see Section \ref{sec:bubble_inner}). {\bf For 3D simulations, provide the snapshot number with a configuration file giving the data paths, or pass the gas data directly as a dictionary via \texttt{data}:}

\begin{lstlisting}[language=Python, upquote=true]
from froth import SnapData, SnapConfig, BubbleClassifier, BubbleExtractor

snap = SnapData(snap_num, config_file='config.yaml', data=snap_data)
classifier = BubbleClassifier(model_name='aerate_3d',
                              processing_config=SnapConfig())
classifier.aerate_snapshot(snap)

extractor = BubbleExtractor(snap, 
                            inner_params={'peel_iteration': 5, 
                                          'single_connect': 1, 
                                          'connect': 2, 
                                          'threshold': 0.2}, 
                            shell_params={'max_layer': 6, 
                                          'inner_connect': 1,
                                          'connect': 2, 
                                          'max_iter': 10})
extractor.knock_snapshot()
\end{lstlisting}
For 2D images:
\begin{lstlisting}[language=Python, upquote=true]
from froth import ImageData, ImageConfig, BubbleClassifier, BubbleExtractor

image = ImageData.from_file('path_to_image.fits')
classifier = BubbleClassifier(model_name='aerate_2d',
                              processing_config=ImageConfig())
classifier.aerate_image(image)

extractor = BubbleExtractor(image, 
                            inner_params={'threshold': 0.25, 
                                          'min_tree_size': 2, 
                                          'min_bubble_size': 4,
                                          'mode': 'sum', 
                                          'area_weight': True}, 
                            shell_params={'max_layer': 10,
                                          'inner_connect': 1,
                                          'connect': 2, 
                                          'max_iter': 10})
extractor.knock_image()
\end{lstlisting}
See the repository for parameter descriptions and detailed usage~\href{https://github.com/sytan177/froth}{%
  \raisebox{-0.1em}{\includegraphics[height=1em]{figures/GitHub_Invertocat_Black.png}}}. 

We benchmarked \texttt{froth} on a single Intel Ice Lake node (72 cores, 256~GB RAM). For an \textsc{Arepo} snapshot containing $2\times10^7$ gas cells, the full pipeline takes about 11~min of wall-clock time: 3.6~min for constructing the Voronoi tessellation with \texttt{scipy}, 2.9~min for data loading and network inference, which is limited by memory rather than by the number of cores, 0.4~min for I/O, and 3.9~min for segmentation and shell assignment. {\bf Tessellation, inference and segmentation} are parallelised using \texttt{joblib}. For observational data, a \emph{JWST} image with 2.4 million pixels is processed in 8.4~min.

\end{document}